\pdfoutput=1
\documentclass[aps,prl,twocolumn,superscriptaddress,a4paper,
    floatfix,nobibnotes,nofootinbib]{revtex4}
\usepackage[latin1]{inputenc}
\usepackage{graphicx}
\usepackage{amsmath,amssymb}
\usepackage{datetime}

\usepackage{xcolor}

\definecolor{linkblue}{RGB}{0,0,210}
\definecolor{linkred}{RGB}{128,0,0}

\usepackage[
    colorlinks=true,
    linkcolor=linkred,
    citecolor=linkblue,
    urlcolor=linkblue
]{hyperref}

\usepackage{xstring}

\AtBeginDocument{%
    \NewCommandCopy{\originalref}{\ref}
    \RenewDocumentCommand{\ref}{s m}{%
        \IfBeginWith{#2}{eq:}{%
            \begingroup
            \hypersetup{linkcolor=linkblue}%
            \IfBooleanTF{#1}
                {\originalref*{#2}}
                {\originalref{#2}}%
            \endgroup
        }{%
            \IfBooleanTF{#1}
                {\originalref*{#2}}
                {\originalref{#2}}%
        }%
    }%
}

\newcommand{\norm}[1]{\left\| #1 \right\|}

\begin{document}

%\title{A Digital Twin of Non-Equilibrium Flow in a Strongly Interacting Fermi Gas}
\title{A digital twin of non-equilibrium flow in a strongly interacting Fermi gas}

\author{Andrew Jreissaty}
\email[]{ajreissaty@phys.ethz.ch}
\affiliation{Institute for Theoretical Physics, ETH Z\"urich, 8093 Z\"urich, Switzerland}
\affiliation{Vector Institute, Toronto, Ontario, M5G 0C6, Canada}
\author{Tommaso Bonaccorsi}
\email[]{tbonaccorsi@phys.ethz.ch}
\affiliation{Institute for Quantum Electronics and Quantum Center, ETH Z\"urich, 8093 Z\"urich, Switzerland}
\author{Jannes Nys}
\affiliation{Institute for Theoretical Physics, ETH Z\"urich, 8093 Z\"urich, Switzerland}
\author{Yaakov Yudkin}
\affiliation{Institute for Quantum Electronics and Quantum Center, ETH Z\"urich, 8093 Z\"urich, Switzerland}
\author{Michael M\"uhlematter}
\affiliation{Institute for Quantum Electronics and Quantum Center, ETH Z\"urich, 8093 Z\"urich, Switzerland}

\author{Simon Wili}
\affiliation{Institute for Quantum Electronics and Quantum Center, ETH Z\"urich, 8093 Z\"urich, Switzerland}

\author{Meng-Zi Huang}
\affiliation{Institute for Quantum Electronics and Quantum Center, ETH Z\"urich, 8093 Z\"urich, Switzerland}
\affiliation{Institute of Quantum Science and Precision Measurement, East China Normal University, Shanghai 200062, China}

\author{Juan Carrasquilla}
\thanks{J.C. and T.E. jointly supervised this work.
Correspondence:
\href{mailto:jcarrasquill@ethz.ch}{jcarrasquill@ethz.ch} (J.C.) and
\href{mailto:esslinger@ethz.ch}{esslinger@ethz.ch} (T.E.).}
\affiliation{Institute for Theoretical Physics, ETH Z\"urich, 8093 Z\"urich, Switzerland}
\affiliation{Vector Institute, Toronto, Ontario, M5G 0C6, Canada}

\author{Tilman Esslinger}
\thanks{J.C. and T.E. jointly supervised this work.
Correspondence:
\href{mailto:jcarrasquill@ethz.ch}{jcarrasquill@ethz.ch} (J.C.) and
\href{mailto:esslinger@ethz.ch}{esslinger@ethz.ch} (T.E.).}
\affiliation{Institute for Quantum Electronics and Quantum Center, ETH Z\"urich, 8093 Z\"urich, Switzerland}

\date{\today}

\maketitle

{\bf
Describing the non-equilibrium dynamics of strongly interacting quantum matter is a fundamental challenge across many areas of modern physics \cite{Buzzi_quantum_materials_dynamics_2018,Zong_quantum_materials_2023,Ramasesha_electron_dynamics_2016,Li_realtime_electronic_structure_2020,Nys_abinitio_dynamics_2024,Berges_QCD_thermalization_2021}. The breakdown of the conventional quasiparticle picture makes it prohibitively complex to predict the dynamics of strongly correlated systems \cite{Lee_dopedMott_2006,Keimer_highTc_2015}, even with state-of-the-art numerical tools \cite{Daley_practical_quantum_advantage_2022}. A powerful alternative comes in the form of ultracold atomic quantum simulators, which provide a highly controlled environment for investigating quantum many-body systems \cite{Bloch_manybody_ultracold_2008,esslinger2010fermi,Bloch_quantum_gas_simulation_challenges_2012} and generating data at the boundaries of our current theoretical understanding \cite{Daley_practical_quantum_advantage_2022}. In this context, the unitary Fermi gas stands out as an intrinsically strongly correlated system with well-understood equilibrium properties \cite{Nascimbene_thermodynamics_2010,Ku2012LambdaTransition}, opening the door to capturing its non-equilibrium dynamics through a data-driven predictive approach that learns directly from experiment. Here, we train a digital twin on quantum simulation data of the transport dynamics of a strongly correlated unitary Fermi gas in a two-terminal setup, where two reservoirs are connected by a channel of tunable width. Our model reliably reproduces the observed dynamics including unusually fast entropy flow and exotic non-equilibrium steady states \cite{fabritius_mohan_entropy_2024}, while accurately predicting the behavior of previously unseen experiments. 
With the potential to extend to broader classes of channel geometries, disordered potentials, and experimental setups, this framework bridges analog quantum simulation and deep learning for the study and autonomous exploration of strongly correlated quantum matter.
}

Probing the dynamics of strongly-interacting fermions has long been a key goal of condensed matter research \cite{Giorgini_FermiGas_2008,Randeria_BCSBEC_2014}. At the heart of this interest is the inherent theoretical dichotomy brought forth by unitarity: while the divergence of the scattering length gives rise to universality that constrains the equilibrium properties of the unitary Fermi gas \cite{Nascimbene_thermodynamics_2010,Zwerger_stronglyinteracting_2016}, the strongly coupled system is intrinsically nonperturbative. More generally, strong correlations in fermionic matter can challenge traditional quasiparticle descriptions, posing a fundamental obstacle to developing a theoretical understanding of phenomena such as high-temperature superconductivity \cite{Lee_dopedMott_2006,Keimer_highTc_2015}.

\begin{figure*}
\includegraphics[
    scale=0.47,
    trim=0.3cm 0cm 0cm 0cm,
    clip
]{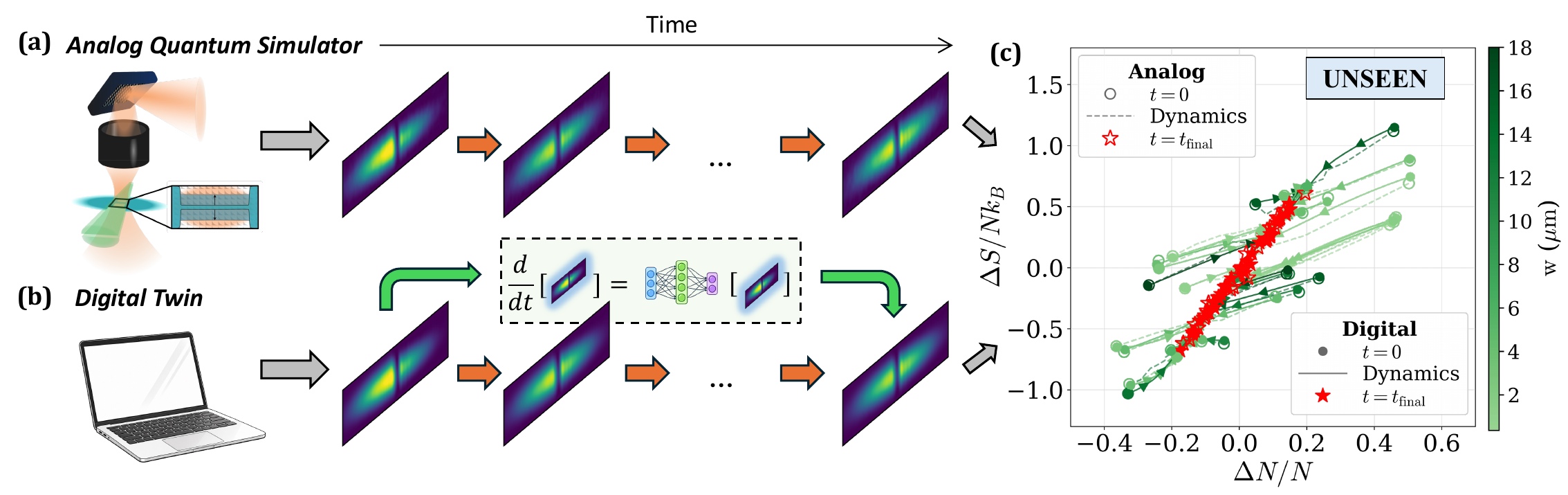}
\vspace{0pt}
\caption{\textbf{From analog quantum simulation to a predictive digital twin.} \textbf{(a)} The analog quantum simulator conducts transport experiments of strongly correlated fermions at unitarity via the $^6$Li platform described in the main text, producing a time series of images. The experimental setup illustration is adapted from Wili et al.~\cite{wili_huang_bonaccorsi_quantum_2026} (\href{https://creativecommons.org/licenses/by/4.0/}{CC BY 4.0}).
%The initial state exhibits an initial particle number imbalance between the two terminals. 
\textbf{(b)} The digital twin learns the time series and generates sequences of images for seen and unseen experiments. \textbf{(c)} The observable phase space trajectories $\{\mathbf{r}(t)\}$, depicting the normalized particle imbalance $\Delta N/N$ and entropy imbalance $\Delta S/Nk_B$, for 32 randomly chosen experiments unseen during the training of the digital twin, alongside the corresponding predictions of the digital simulator $\{\mathbf{r}^\text{(NN)}(t)\}$. The predicted trajectories closely track their experimental counterparts, with the final states forming a line of non-equilibrium steady states that cuts through the origin. For most experiments, $t_\text{final}\sim [0.7\text{ s},1.5\text{ s}]$. The colormap denotes the channel width $\mathrm{w}$ associated with each experiment.}
\label{fig:overview_figure_testSet_main_body}
\end{figure*}

In many regimes, numerical techniques have helped bridge the gap, producing state-of-the-art results for ground states of various interacting Fermi-Hubbard models \cite{LeBlanc_Hubbard_numerical_2015,GauvinNdiaye_Hubbard_NQS_2025,Lange_tJ_NQS_2025}. Real-time dynamics in the strongly correlated regime, however, presents added complications, particularly at finite temperature \cite{BorrelliGelin_FiniteTemperature_2021,Nys_neural_thermofields_2024}, as do the scaling toward the thermodynamic limit and the increasing number of spatial dimensions \cite{Church_RealTimeDynamics_2021,Banuls_TensorNetworks_dynamics_2023, SchollwockMPS_2011}. In particular, transport experiments are of interest due to their ability to probe the non-equilibrium response of strongly correlated matter. At experimentally relevant scales, such transport dynamics often lie beyond the reach of established numerical methods, motivating effective theoretical descriptions such as hydrodynamics, which provide physically interpretable models \cite{Enss_SpinTransport_hydrodynamics_2019,Malvania_hydrodynamics_2021,Kharkov2021_discovering_hydrodynamics}, but whose applicability in mesoscopic transport, where local equilibrium is not guaranteed, can be limited \cite{fabritius_mohan_entropy_2024}.

Analog quantum simulators offer another route $-$ by directly performing the many-body dynamics, they shine a light on the transport physics \cite{Georgescu_AnalogQuantumSimulation_2014,Krinner_AnalogQuantizedConductance_2015,Gross_AnalogQuantumSimulation_2017,wili_huang_bonaccorsi_quantum_2026}. Indeed, such experiments can access transport regimes for which a microscopic theoretical description remains elusive, as exemplified by recent measurements of non-equilibrium flow in a unitary Fermi gas \cite{fabritius_mohan_entropy_2024}. 

In parallel, deep learning has emerged as a powerful computational tool for tackling problems in quantum many-body physics, both in and out of equilibrium~\cite{Carleo_MachineLearning_PhysicalSciences_2019,Carrasquilla_MachineLearning_QuantumMatter_2020}. In particular, data-driven machine learning approaches have shown considerable promise in reconstructing quantum states and learning physical properties directly from experimental observations in challenging regimes~\cite{Torlai_NN_quantum_simulator_2019,Flurin_QuantumDynamics_2020,rem2019identifying,bohrdt2019classifying,casert2021optical,Moss_data_enhanced_VMC_2024,ChoKim_ML_quantum_experimental_2024,jaderberg2026learning}. Recent theoretical work indicates that the boundaries of classical learnability and simulability need not coincide: for certain tasks, classical models trained on measurement data can predict quantum many-body properties and dynamics beyond the reach of classical computation alone~\cite{huang2021power,huang2022provably,huang2023learning,gyurik2023exponential,molteni2024exponential}. Strongly interacting fermionic quantum simulators offer a compelling setting to experimentally probe whether their quantum dynamics are classically learnable, and to explore the extent to which experimental data can augment classical prediction beyond the limits imposed by available classical simulation.

In this work, we train a machine learning model on analog quantum simulation data of a unitary Fermi gas, and study the extent to which this digital model can ``take it from there'', predicting dynamics beyond the experimental training data. The model is a neural ordinary differential equation (ODE)~\cite{chen_neuralODE_2018,kidger_neuralControlledODE_2020,rubanova_latentODE_2019,kidger_neuralODE_thesis_2021}, which learns the non-equilibrium transport dynamics directly from experimental measurements. We make the resulting digital twin available through an interactive interface~\cite{fermionic_digital_twin_website} and open-source code~\cite{Jreissaty_digital_twin_code_2026}, so that researchers and AI agents~\cite{Miao_Paper2Agent_2026,LuQi_AgenticPublicationProtocol_2026} can explore the predicted dynamics without access to the physical apparatus (see Supplementary Section~\ref{appendix:interactive_digital_twin}).

We leverage the setup of Refs.~\cite{fabritius_mohan_entropy_2024} and~\cite{wili_huang_bonaccorsi_quantum_2026}, depicted here in Fig.~\ref{fig:overview_figure_testSet_main_body}(a) and Fig.~\ref{fig:setup_quantum_gas_simulator}, and described in detail in Supplementary Section~\ref{appendix:quantum_gas_simulator}. We prepare a harmonically trapped unitary Fermi gas by generating a mixture of the first- and third-lowest hyperfine  states of $^6$Li, and load them into two reservoirs connected by a mesoscopic channel with a tunable width. Transport dynamics are induced by preparing an imbalance in particle number, entropy, or both between the reservoirs, and the subsequent evolution of $\Delta N(t) \equiv N_L(t) - N_R(t)$ and $\Delta S(t) \equiv S_L(t) - S_R(t)$ is observed, with the subscripts denoting the left (L) and right (R) reservoirs in the two-terminal setup. The total atom number $N\equiv N_L + N_R$ is theoretically conserved during the time evolution but in practice, the measurements are destructive, necessitating multiple transport runs to probe the dynamics, which generates particle number noise. The tunable channel width regulates flow of particles and entropy. Remarkably, the transport realized in this system exhibits a highly non-intuitive feature: superfluidity strongly enhances irreversible entropy transport \cite{fabritius_mohan_entropy_2024}.

In total, our digital simulator learns from $705$ experiments, each of which consists of a series of images generated by the procedure described in the Methods section, as seen in Fig.~\ref{fig:overview_figure_testSet_main_body}(a) (see also Fig.~\ref{fig:experiments_original_four_rows} in Supplementary Section~\ref{appendix:dataset_and_preprocessing}). For each experiment, transport time amounts to $\sim1$ s, effectively simulating long-time dynamics. The observables are extracted from the images in such a way to respect the equation of state for unitary Fermi gases \cite{Ku2012LambdaTransition}. For our analysis, the imbalance observables are the properties we care most about. The experiments trace out trajectories in observable phase space, defined by a $(\Delta N /N, \Delta S/Nk_B)$ diagram. The collection of trajectories used to build our digital simulator is shown in Supplementary Section~\ref{appendix:dataset_and_preprocessing}.

The digital twin, illustrated in Fig.~\ref{fig:overview_figure_testSet_main_body}(b),  learns the dynamics of the experimental snapshots $\{\mathbf{x}(t)\}$, where $\mathbf{x}(t)$ denotes the vectorized image at time $t$ for a given experiment, and the braces $\{...\}$ collect trajectories across experiments. Schematically, we seek to model these dynamics through a neural ordinary differential equation (ODE),
\begin{equation} \label{eq:neural_ode_main_body_simple_form}
    \frac{\text{d}\mathbf{x}}{\text{d}t}=f_\text{NN}\left(\mathbf{x}, \mathrm{w}\right),
\end{equation}
where $\mathrm{w}$ is the channel width and $f_{\mathrm{NN}}$ represents the learned dynamics. In practice, we first compress the experimental snapshots into a lower-dimensional latent space using one of two compression techniques (see Supplementary Sections~\ref{subsec:PCA_compression} and~\ref{subsec:alternative_compression_method}). The neural ODE is then optimized in this compressed space using a weighted sum-of-squared-errors loss function (see Methods). A polynomial regression map connects latent space with observable phase space, allowing the model to predict observable trajectories for experimental conditions unseen during training. %\textbf{\textcolor{red}{(Should I mention r(t)) here.)}}

In Fig.~\ref{fig:overview_figure_testSet_main_body}(c), we showcase the generalization performance of the digital twin, namely its ability to predict the dynamics of experiments not included in the training set. We randomly select 32 experiments from the test set and depict their true phase space trajectories $\{\mathbf{r}(t)\}$, alongside the predictions of the digital twin $\{\mathbf{r}^\text{(NN)}(t)\}$, with $\mathbf{r}\equiv(\Delta N / N, \Delta S / N k_B)$. It is clear that those predictions closely track the measured dynamics from start to finish. Corresponding comparisons in latent and image space, showing similarly good agreement, are presented in Supplementary Section~\ref{subsec:results_generalization_appendix}.  Across the random train-test splits considered, the model performs strongly at inference time, for all trialed widths as indicated by the colormap. This ability to predict unseen experimental trajectories, rather than merely reproducing the data used for training, is what makes the learned model a useful simulator of the underlying transport dynamics.

\begin{figure}
\includegraphics[scale=0.40]{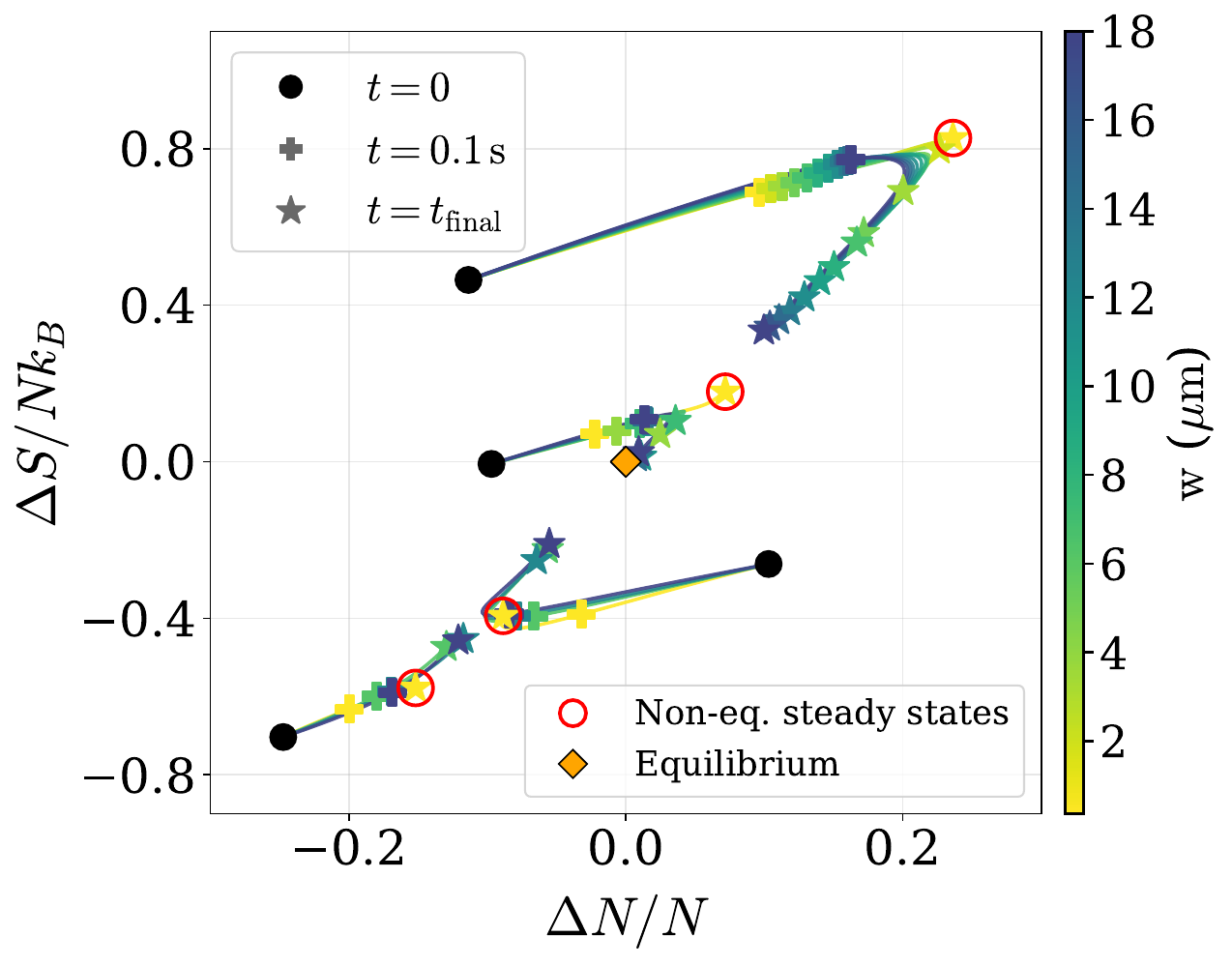}
\vspace{0pt}
\caption{\textbf{The digital twin captures the width-dependence of transport.}  In each of the four families of synthetic experiments depicted, all runs start from the same target initial state in phase space, while the channel width is progressively varied from $\mathrm{w}_\text{max}=18\,\mu \mathrm{m}$ to  $\mathrm{w}_\text{min}=0.36\text{ }\mu \mathrm{m}$, spanning the full range of widths used to train the simulator. The dynamics are performed in latent space and mapped back to observable trajectories (see Methods). We set $t_\text{final} = 1$ s throughout, except for the bottom-left family, where $t_\text{final}=0.4$ s for improved visibility. The non-equilibrium steady states associated with the narrowest width are highlighted (red circles), as are the intermediate states at $t=0.1$ s (colored crosses).}
\label{fig:varying_width_main_body}
\end{figure}

The final states predicted by our classical model collectively form a line of non-equilibrium steady states cutting through the origin, the point that marks the full thermodynamic equilibrium expected in the infinite-time limit. This suggests that the digital twin has learned the physics of varying channel width, a feature we now examine more closely. In practice, when the channel is narrow, we expect restricted flow on the part of the unitary Fermi gas even in the superfluid phase, coupled with a clear formation of non-equilibrium steady states far removed from complete equilibration \cite{fabritius_mohan_entropy_2024}. As the channel is widened, transport between the reservoirs becomes increasingly favorable, driving the system toward steady states that lie progressively closer to full thermodynamic equilibrium. This is what the analog simulator produces, buried in the dense phase space results of Fig.~\ref{fig:phase_diagram_all_exp} in Supplementary Section~\ref{appendix:dataset_and_preprocessing}. The channel width enters the neural ODE as an explicit control parameter (Methods), making such a dependence, in principle, accessible to the learned dynamics. To investigate this more systematically, we design a series of long-time synthetic experiments starting from the same set of four target initial states, while methodically opening the channel from narrow to wide for each. This allows us to isolate the effect of varying channel width and directly follow how the learned dynamics respond. As detailed in the Methods section, the dynamics are performed in latent space, and this requires forward and inverse maps connecting the observables to the latent vectors.

\begin{figure}
\includegraphics[scale=0.40]{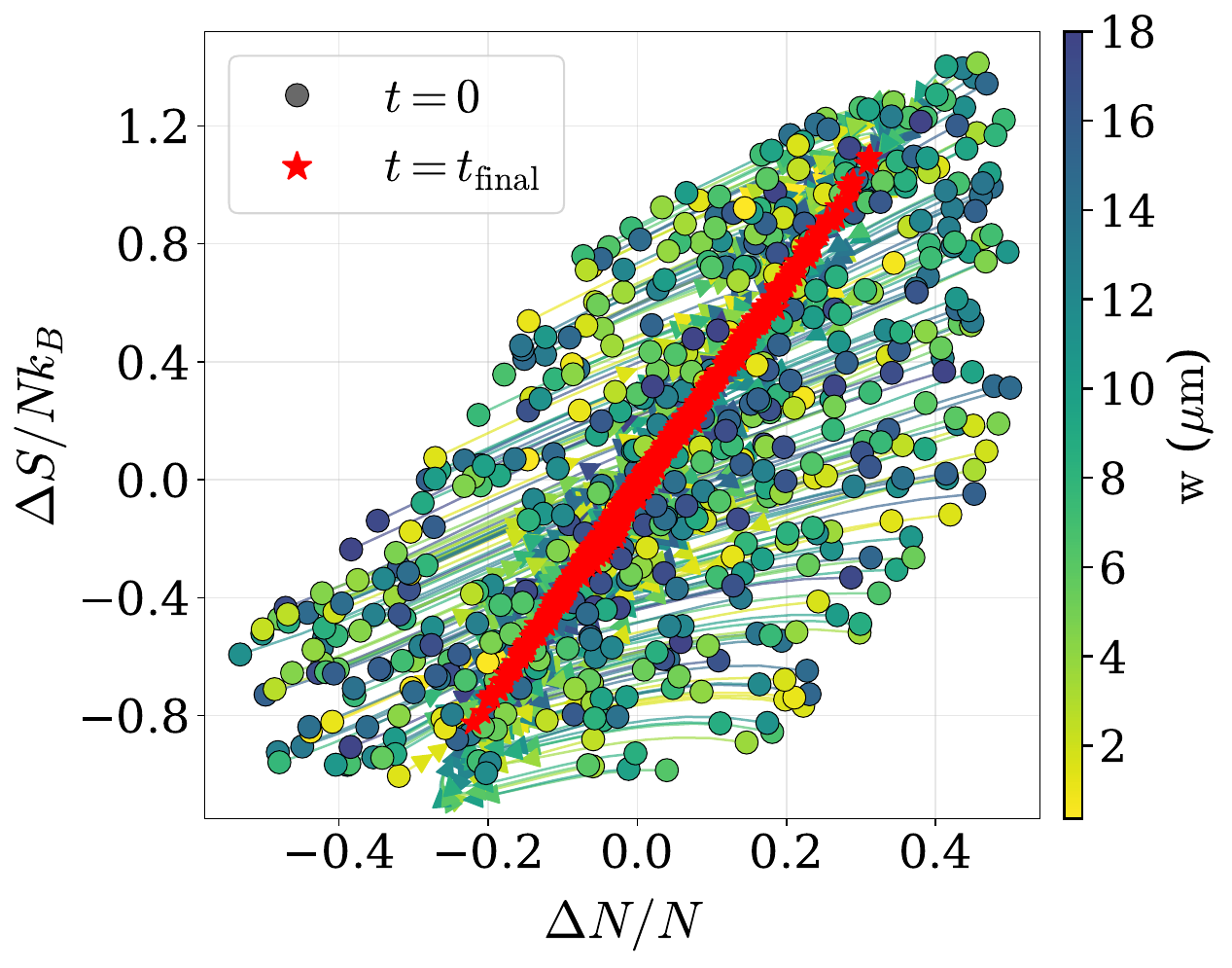}
\vspace{0pt}
\caption{\textbf{Synthetic experiments reveal a line of non-equilibrium steady states.} Observable phase space trajectories
$\{\mathbf{r}^\text{(NN)}(t)\}$ of 500 synthetic experiments performed by the digital twin are shown. Each experiment starts from a randomly chosen target initial state in phase space and is assigned a random width across the range used to train the simulator. The dynamics end at $t_\text{final}=1$ s. In forming the expected line of non-equilibrium steady states (red stars), the digital twin demonstrates that it has learned to emulate the physics of varying channel width. All 500 experiments were performed sequentially on an Apple M3 Pro CPU, requiring approximately two minutes in total.}
\label{fig:synthetic_experiments_nExp500}
\end{figure}

We display the results in Fig.~\ref{fig:varying_width_main_body}. Across all four initial states, the narrowest channels produce the expected restricted flow, while progressively increasing the width causes the trajectories to curve ever more strongly back toward the origin. In Supplementary Section~\ref{subsec:results_synthetic_experiments_appendix}, we explore a broader set of synthetic experiments. Interestingly, we find that a nonzero entropy imbalance alone is enough to induce fermionic transport, even when $\Delta N = 0$ in the initial state. This, coupled with the strong generalization results of Fig.~\ref{fig:overview_figure_testSet_main_body}, indicates that the transport learned by the digital twin retains the superfluid-enhanced character observed in the experiment \cite{fabritius_mohan_entropy_2024}.

In Fig.~\ref{fig:synthetic_experiments_nExp500}, we leverage the full power of the simulator by having it perform a massive number of synthetic experiments starting from randomly selected initial states in observable phase space, with randomly chosen widths. What would have taken the analog simulator weeks to do takes our digital model approximately two minutes, with all experiments run sequentially on a laptop CPU. The simulator's ability to distinguish between widths is on full display, emphasized by the clear formation of the expected line of non-equilibrium steady states, correctly oriented and cutting through the origin (see Fig.~\ref{fig:phase_diagram_all_exp}).

Crucially, these explorations need not be limited to the configurations we have chosen to display in Figs.~\ref{fig:varying_width_main_body} and~\ref{fig:synthetic_experiments_nExp500}. Through the interactive digital twin, it is now possible to perform synthetic experiments by selecting initial particle and entropy imbalances, channel widths, and evolution times, and observing the resulting trajectories and predicted experimental snapshots. The release of digital twins alongside publications thus offers a way of sharing experimental knowledge in a form closer to running the experiment itself, in line with broader efforts toward interactive and executable forms of scientific dissemination~\cite{GarveyGriffith_ScientificCommunication_1967,Brinckman_WholeTale_2019,Lasser_ExecutablePaper_2020,Qi_AgentificationScientificResearch_2026,LuQi_AgenticPublicationProtocol_2026,Miao_Paper2Agent_2026}.

To place these results in context, a phenomenological model for $\text{d}\Delta N/\text{d}t$, $\text{d}\Delta S/\text{d}t$, depending on interpretable advective and diffusive terms, has already been developed in Ref.~\cite{fabritius_mohan_entropy_2024} to explain the observed superfluid-enhanced transport. The model provides an elegant and physically interpretable description of the measured transport dynamics. Its applicability, however, is intricately linked to the physical assumptions upon which it is based, and is not guaranteed to extend to a different transport geometry or fermionic platform. The digital twin takes a complementary route: rather than prescribing an interpretable form for the dynamics, it learns them directly from the experimental images, while incorporating the noise of the underlying analog simulator.

Although fitting a neural ODE model directly to the particle and entropy imbalances might suffice to reproduce the transport trajectories in observable phase space, we have deliberately chosen to learn the dynamics of the experimental snapshots. The latter constitute the primary measurement data, whereas the observables we study are extracted from them through a particular analysis procedure fraught with assumptions. By learning the dynamics of the images themselves, albeit through a compressed representation, our digital twin is not restricted from the outset to the specific observables considered here. Should other quantities of physical interest become accessible through a different analysis of the images, the same learned dynamics could, in principle, be used to predict their evolution, without requiring a new series of expensive experiments. In this sense, the digital twin is more than just a model of the transport observables $-$ instead, it offers a more flexible representation of the accessible observables in the experimental dynamics.

An important capability of digital twins is their ability to characterize the global structure of the dynamics from a finite collection of experimental trajectories. Here, the recovery of the line of non-equilibrium steady states, previously described by the phenomenological model of Ref.~\cite{fabritius_mohan_entropy_2024}, provides a test of this capability (see Fig.~\ref{fig:phase_diagram_all_exp}). Through the generation of large ensembles of synthetic experiments, the digital twin enables a systematic exploration of the learned dynamical landscape without presupposing its phenomenological structure, a capability that could be particularly valuable in cases where fewer experimental trajectories are available.

Looking forward, a single digital twin could be trained on data spanning a broader family of configurations, including channels with controlled disorder~\cite{Brantut_Conduction_2012,Krinner_SuperfluidityDisorder_2013,Krinner_Fragmented_2015}. The approach is not restricted to fermionic systems and could also be applied to other quantum many-body platforms where time-resolved imaging is available. In parallel, generative models could describe experimentally accessible states as probability distributions conditioned on key experimental or thermodynamic variables. As a first step, we introduce a conditional generative model that samples snapshots consistent with given particle and entropy imbalances (Supplementary Section~\ref{subsec:generative_model_initial_states}); coupled to the learned dynamics, it allows for the generation of ensembles of synthetic trajectories associated with the same macroscopic conditions.

The digital twin presented here already generalizes beyond its training data. The open question is how far this generalization can reach, and at what cost in data, as the target moves from unseen trajectories to unseen physical regimes. In large language models, performance improves as predictable power laws in model size, dataset size and compute~\cite{kaplan2020scaling,hoffmann2022training}, and new capabilities have been reported to emerge with scale~\cite{wei2022emergent}. Whether such scaling laws survive for data generated by quantum hardware will determine the experimental effort needed to reach new regimes and emergent capabilities.

More broadly, our results show concretely how the combination of experimental data and machine learning can complement first-principles approaches to quantum many-body dynamics. Protein structure prediction offers an optimistic precedent: decades of computational effort culminated in a breakthrough once powerful machine learning models met openly shared experimental data~\cite{berman2000protein,senior2020improved,jumper2021highly}. We hypothesize that quantum dynamics could follow a similar path, given scalable learning architectures coupled with physical principles and a shared data infrastructure that draws on analog quantum simulators in the near term, and potentially quantum materials and quantum computers down the line. We envision quantum experiments and classical learning working in concert to extend prediction well beyond the reach of our current capabilities.

\section{Methods}

\subsection{Experimental Setup}

The transport experiment that our digital twin reproduces is based on the setup described in detail in Ref. \cite{fabritius_mohan_entropy_2024}, and showcased in Fig.~\ref{fig:setup_quantum_gas_simulator} in Supplementary Section~\ref{appendix:quantum_gas_simulator}. It consists in preparing a specific balance of $^6$Li fermions at unitarity and trapping them harmonically to form two reservoirs connected by a mesoscopic channel. The total particle number $N=N_L + N_R$ and total energy $U=U_L + U_R$, summing the contributions of the left (L) and right (R) reservoirs, are effectively conserved during the dynamics up to experimental noise. Transport is induced by first generating imbalances in the atom number $\Delta N(t) = N_L(t) - N_R(t)$ and entropy $\Delta S(t) = S_L(t) - S_R(t)$, and then by ramping down the laser beams used to constrict the channel. While full thermodynamic equilibrium ($(\Delta N,\Delta S)=(0,0)$) is expected to be reached in the limit of infinite time, non-equilibrium steady states that survive at long time can be generated by varying the channel width $\mathrm{w}$, with wider channels allowing for two-dimensional effects in the transport through the QPC. In Ref.~\cite{fabritius_mohan_entropy_2024}, a dual advective-diffusive transport model was proposed to explain the observed dynamics, with advection believed to become non-trivial in the 2D limit. It was also shown in Ref.~\cite{fabritius_mohan_entropy_2024} that preparing the fermions in the superfluid phase counterintuitively enhances entropy transport. In another recent experiment \cite{wili_huang_bonaccorsi_quantum_2026}, the dissipative phenomena inherent in the transport were characterized in terms of phase slips and vortices in the 1D and 2D channel regimes respectively.

\subsection{Experiments}

Our digital simulator is trained on 705 transport experiments, spanning a range of initial conditions in the $(\Delta N, \Delta S)$ phase space and channel widths between $0.36$ $\mu \mathrm{m}$ and $18$ $\mu \mathrm{m}$. Once transport is induced, imaging is performed at selected evolution times, up to approximately $1.0$--$1.5$ seconds of total transport time, representing the approximate measurement limit of the simulator. Because the imaging process destroys the experiment, each data point requires a separate transport run to be collected. Four representative experiments corresponding to wide and narrow channel geometries are depicted in Fig.~\ref{fig:experiments_original_four_rows} in Supplementary Section \ref{appendix:dataset_and_preprocessing}, where the effect of varying the channel width on the flow of fermions over time is made visually clear.

\subsection{Data Collection}
Data is collected by the imaging procedure described in Ref.~\cite{fabritius_mohan_entropy_2024}. Particle number and entropy are extracted from the images in such a way to satisfy the universal pressure equation of state for unitary Fermi gases \cite{Ku2012LambdaTransition} (see Supplementary Section~\ref{appendix:quantum_gas_simulator}), and as such, it is the images, and not the physical observables $(\Delta N, \Delta S)$, that represent the ``ground truth'' for the experiment. The trajectories $\{\mathbf{r} (t)\equiv(\Delta N(t)/N, \Delta S(t)/Nk_B)\}$ resulting from this process are shown for all 705 experiments in Fig.~\ref{fig:phase_diagram_all_exp} in Supplementary Section \ref{appendix:dataset_and_preprocessing}.

In Ref.~\cite{fabritius_mohan_entropy_2024}, the authors propose a phenomenological model for the particle and entropy currents $\text{d}\Delta N / \text{d}t$, $\text{d}\Delta S /\text{d}t$ with advective and diffusive terms that are optimized and tuned to fit the phase space trajectories $\{\mathbf{r}(t)\}$ for the conducted experiments. However, there is as of yet no theoretical guarantee that these equations are universally applicable to superfluid fermions in the unitary regime, beyond the data under consideration. Hence, here we take the approach to build a model that learns the transport dynamics of the images themselves, specifically of their pixel representations $\{\mathbf{x}(t)\}$ via compressed, low-dimensional representations $\{\mathbf{z}(t)\}$  of the data (see Supplementary Sections~\ref{appendix:compression_and_regression} and~\ref{appendix:neural_ODE}), rather than those of the physical observables directly. In machine learning, such encoded representations $\{\mathbf{z}(t)\}$ are commonly said to inhabit a latent space \cite{kingma_autoencoding_latent_space_2014,rezende_stochastic_latent_space_2014,chen_neuralODE_2018}; accordingly, we often refer to them as latent representations in the article as a whole.

\subsection{Data Compression \& Neural ODE}

We consider a deterministic approach for learning the ground truth dynamics. First, we take the $N_\mathbf{x}$-dimensional data points $\{\mathbf{x}(t)\}$ and compress them to a lower-dimensional, latent representation of dimensionality $N_\mathbf{z}$, producing the set $\{\mathbf{z}(t)\}$. We create the compression map $g_{\mathbf{x}\rightarrow\mathbf{z}}$ and its inverse $g_{\mathbf{z}\rightarrow\mathbf{x}}$, such that we move from full pixel space to latent space and back as follows:
\begin{align} \label{eq:compression_map}
    \{\mathbf{z}(t)\} &= g_{\mathbf{x}\rightarrow\mathbf{z}}\big(\{\mathbf{x}(t)\}\big), \\ \label{eq:compression_map_inverse}
    \{\mathbf{x}(t)\} &= g_{\mathbf{z}\rightarrow\mathbf{x}}\big(\{\mathbf{z}(t)\}\big).
\end{align}
We focus on principal component analysis (PCA) \cite{pearson_PCA_1901,hotelling_PCA_1933,jolliffe_PCA_2002,shlens_pca_2014} as our primary compression technique, while we also consider a separate neural compression method as an alternative. All details of the compression are laid out in Supplementary Section \ref{appendix:compression_and_regression}. As part of the PCA, we tune $N_\text{PCA}$, the dimensionality of the latent space, retaining $N_\text{PCA}=15$ components for the final model. Next, we define an ODE of the form

\begin{equation} \label{eq:neural_ode_general_form}
    \frac{\text{d}\mathbf{z}}{\text{d}t}=f_\text{NN}\left(\mathbf{z}, \mathrm{w};\boldsymbol{\theta}\right),
\end{equation}
where $f_\text{NN}$ is a neural network (NN), $\boldsymbol{\theta}$ are the NN parameters \cite{chen_neuralODE_2018} and $\mathrm{w}$ is the channel width. We choose to omit any explicit time-dependence from the right-hand side, yielding an autonomous neural ODE whose dynamics are Markovian by construction. This choice is consistent with the time-independent phenomenological transport model proposed in Ref.~\cite{fabritius_mohan_entropy_2024}. Physically, we expect the transport dynamics to approach thermodynamic equilibrium at sufficiently long times for the experimentally accessible initial conditions, although this asymptotic behavior is not explicitly enforced by our model. The neural ODE is trained to produce trajectories $\{\mathbf{z}^\text{(NN)}(t)\}$ that minimize a weighted sum-of-squared-errors (WSSE) loss function
\begin{equation}
\label{eq:SSE_loss_function}
\begin{aligned}
\mathcal{L}\bigg(\big\{&\mathbf{z}^\text{(NN)}(t)\big\}_S,
\big\{\mathbf{z}(t)\big\}_S\bigg)
=
\frac{1}{N_\text{exp}^{(S)}}\sum_{i=1}^{N_\text{exp}^{(S)}}
\frac{1}{N_\mathbf{z}}\frac{1}{T_i}\cdot\\
&\sum_{j=1}^{T_i}\sum_{k=1}^{N_\mathbf{z}}
\frac{\big[\mathrm{z}_k^{\text{(NN)}\text{ }(i)}(t_j)
-\mathrm{z}_k^{\text{ }(i)}(t_j)\big]^2}{\sigma_k^2},
\end{aligned}
\end{equation}
where $\mathrm{z}_k^{\text{(NN)}\text{ }(i)}(t_j)$ is the $k^\text{th}$ element of the neural ODE prediction for the compressed latent vector $\mathbf{z}(t_j)$ of experiment $i$ in the training subset $S$, $\mathrm{z}_k^{\text{ }(i)}(t_j)$ is the true experimental analogue, $T_i$ is the length of the $i^\text{th}$ time series, $N_\mathbf{z}$ is the compressed vector length and $N_\text{exp}^{(S)}$ is the total number of experiments in $S$. Each term in the sum is weighted by a factor $1/\sigma_k^2$ where $\sigma_k$ is the standard deviation of component $k$ across all compressed vectors in the training set. The weighting is done to ensure that all $k$ components contribute equally to the loss, and in the case of PCA, seems to result in physically reasonable synthetic trajectories in phase space across a wider range of widths compared to the analogous unweighted loss. We note that the WSSE comprises an average over the set of latent vector elements, the time points per experiment and the full set of experiments themselves. We use Eqs. \ref{eq:compression_map} and \ref{eq:compression_map_inverse} to map between pixel and PCA space as and when needed.

We note that we vary the subset $S$ of experiments used to evaluate and optimize the loss function in Eq.~\ref{eq:SSE_loss_function} depending on the task at hand. For example, when updating the neural network weights, we define a training set $S_\text{training}$ as a fraction of the full dataset, and use a different random subset $S\subset S_\text{training}$ at each training step for gradient evaluation, corresponding to standard mini-batch stochastic optimization~\cite{bottou2018_optimization_minibatching,goodfellow2016deep_mlp}. When it comes to the neural network architecture and the tuning of its complexity, we define a validation set $S_\text{validation}$ used to randomly generate subsets that test the ability of our simulator to generalize during training. We showcase the tuning of this complexity in Fig.~\ref{fig:loss_complexity_steps} in Supplementary Section~\ref{appendix:neural_ODE} via the average training and validation losses $\overline{\mathcal{L}_\text{training}}$ and $\overline{\mathcal{L}_\text{validation}}$ to be defined more specifically later in that very section.

Examples of the NN predictions for the PCA-compressed experimental trajectories can be found in Fig.~\ref{fig:PCA_train_test_NNfit_plot} in Supplementary Section~\ref{appendix:results_appendix}. We note that a number of recent studies on Neural ODEs and their applications to unprocessed and latent time series data in machine learning have emerged in recent years to provide the theoretical foundation for our method of choice \cite{chen_neuralODE_2018,rubanova_latentODE_2019,kidger_neuralControlledODE_2020,kidger_neuralODE_thesis_2021}. Neural ODEs have also recently been applied to learning two-particle reduced density matrix dynamics from classically generated data for a six-site Fermi-Hubbard model \cite{egenlauf2026capturing_neuralODE_fermions}. 

The neural ODE simulations were implemented using JAX \cite{jax2018github}, Equinox \cite{kidger2021equinox}, Diffrax \cite{kidger_neuralODE_thesis_2021}, and Optax \cite{deepmind2020jax}.

\subsection{Regression Map \& Synthetic Experiments}

Ultimately, we wish to perform a large number of synthetic digital experiments in as short a time as possible by selecting initial states $\left\{\mathbf{r}(t=0) \equiv (\Delta N_0/N, \Delta S_0/Nk_B)\right\}$ and evolving them in time in observable phase space for a set of channel widths $\{\mathrm{w}\}$. For this, we require a map between the ground truth images and their corresponding $\mathbf{r}=(\Delta N/N, \Delta S/Nk_B)$ vectors, one that relies on the assumption that the extraction process for the latter is relatively error-free. In Supplementary Section~\ref{subsec:regression_map}, we present the polynomial regression map
\begin{equation} \label{eq:polreg_map_LDrep_to_physical_data}
    \{\mathbf{r}\} = h^\text{pol-reg-3}_{\mathbf{z}\rightarrow\mathbf{r}}\left(\{\mathbf{z}\}\right)
\end{equation}
built between the low-dimensional representations of the data $\{\mathbf{z}\}$ and the set of $\{\mathbf{r}\}$. We note that we also build and store the inverse map $h^\text{pol-reg-3}_{\mathbf{r}\rightarrow\mathbf{z}}$, the details of which are discussed in the same section.

The target initial states $\{\mathbf{r}(t=0)\}$ are selected according to the criterion described in Supplementary Section~\ref{subsubsec:results_synthetic_experiments_init_state_appendix}. Once they are chosen, they are mapped back to latent space via $h^\text{pol-reg-3}_{\mathbf{r}\rightarrow\mathbf{z}}$, and the time evolution is performed on the compressed images by the trained simulator. Eq.~\ref{eq:polreg_map_LDrep_to_physical_data} is then used to extract the trajectories $\{\mathbf{r}(t)\}$. A number of synthetic experiments are shown in observable phase space in Figs.~\ref{fig:varying_width_main_body} and~\ref{fig:synthetic_experiments_nExp500} shown earlier, as well as Fig.~\ref{fig:synthetic_experiments_3x3} in Supplementary Section~\ref{subsubsec:results_synthetic_experiments_plots_appendix}, where further details of the overall procedure are presented. An alternative approach to initializing synthetic experiments, based on conditional generative modeling, is explored in Supplementary Section~\ref{subsec:generative_model_initial_states}.

We note that all of the connections between data representations discussed above are depicted in Fig.~\ref{fig:summary_figure_s1} in Supplementary Section~\ref{appendix:introduction_supplementary_info}.

\subsection{Train-Test Split}

We first implement an 80-20 train-test split of the dataset to test the simulator's ability to generalize after training on 80\% of the data. We present various generalization results in Fig.~\ref{fig:overview_figure_testSet_main_body} in the main body, and Figs.~\ref{fig:PCA_train_test_NNfit_plot},~\ref{fig:PCA_train_test_NNfit_average_error_plot},~\ref{fig:PCA_train_test_NNfit_images},~\ref{fig:phase_diagrams_train_test} and ~\ref{fig:phase_diagrams_train_test_with_width} in Supplementary Section~\ref{appendix:results_appendix}. The final simulator is trained on the full dataset, and we showcase a selection of the synthetic experiments it performs in Figs.~\ref{fig:varying_width_main_body} and~\ref{fig:synthetic_experiments_nExp500}, as well as Fig.~\ref{fig:synthetic_experiments_3x3}, as discussed above.

\section{Data Availability}

The experimental imaging data and associated particle and entropy imbalance trajectories used to train and validate the digital twin are publicly available at \url{https://github.com/andrewjreissaty91/fermionic-digital-twin}.

\section{Code Availability}

The code for training the neural ODE and running the digital twin, together with the trained model and fitted transformations, is available at \url{https://github.com/andrewjreissaty91/fermionic-digital-twin}. The interactive digital twin is freely accessible at \url{https://digitaltwin.phys.ethz.ch}, allowing readers to perform synthetic transport experiments and explore the predicted dynamics of the quantum gas simulator.

\section{Acknowledgements}

We are grateful to Adri\'an P\'erez-Salinas for important discussions. T.E. acknowledges an encouraging discussion with Matthias Troyer. We thank A. Frank for his contributions to the electronics of the experiment. We also thank Mark Coatsworth, Daniel Oltianu and the entire computing team at the Vector Institute for their generous guidance on the numerics front.

\section{Funding}

We acknowledge the Swiss National Science Foundation (grant nos. 212168, UeM019-5.1, 51AU-0\_229299 and 232775) for financial support. Resources used in preparing this research were provided, in part, by the Province of Ontario, the Government of Canada through CIFAR, and companies sponsoring the Vector Institute \url{www.vectorinstitute.ai/#partners}. Y.Y. acknowledges support from the Council for Higher Education of Israel. Open access funding provided by Swiss Federal Institute of Technology Zurich.

\section{Author Contributions}
A.J. and J.N. developed the computational methodology. A.J. implemented the digital twin, performed the numerical analysis, and developed the interactive website, with day-to-day guidance and supervision from J.N\@. T.B., Y.Y., and M.M. led the experimental work, with initial contributions from M.-Z.H. and S.W\@. A.J., J.N., T.B., Y.Y., and M.-Z.H. developed the scientific narrative of the work. A.J. wrote the initial manuscript, with T.B. contributing Supplementary Section~\ref{appendix:quantum_gas_simulator} on the quantum gas simulator, and J.N. contributing subsections of the Supplementary Information on the alternative compression technique (\ref{subsec:alternative_compression_method}) and generative modeling of initial states (\ref{subsec:generative_model_initial_states}). J.C. and T.E. conceived the project and jointly supervised the research, overseeing the computational and experimental aspects, respectively. All authors discussed the results and contributed to revising the manuscript.

\section{Competing Interests}

The authors declare no competing interests.

\bibliographystyle{naturemag-doi}
\bibliography{references}

\clearpage
\onecolumngrid

\section*{SUPPLEMENTARY INFORMATION}

\setcounter{section}{0}
\renewcommand{\thesection}{S\arabic{section}}
\renewcommand{\theHsection}{S\arabic{section}}

% Number subsections as A, B, ...
\setcounter{subsection}{0}
\renewcommand{\thesubsection}{\Alph{subsection}}

% Supplementary figures, tables, equations
\setcounter{figure}{0}
\renewcommand{\thefigure}{S\arabic{figure}}
\renewcommand{\theHfigure}{S\arabic{figure}}

\setcounter{table}{0}
\renewcommand{\thetable}{S\arabic{table}}
\renewcommand{\theHtable}{S\arabic{table}}

\setcounter{equation}{0}
\renewcommand{\theequation}{S\arabic{equation}}
\renewcommand{\theHequation}{S\arabic{equation}}

\setcounter{secnumdepth}{3}

\section{Overview}
\label{appendix:introduction_supplementary_info}

\begin{figure*}[tbh]
\includegraphics[scale=0.60]{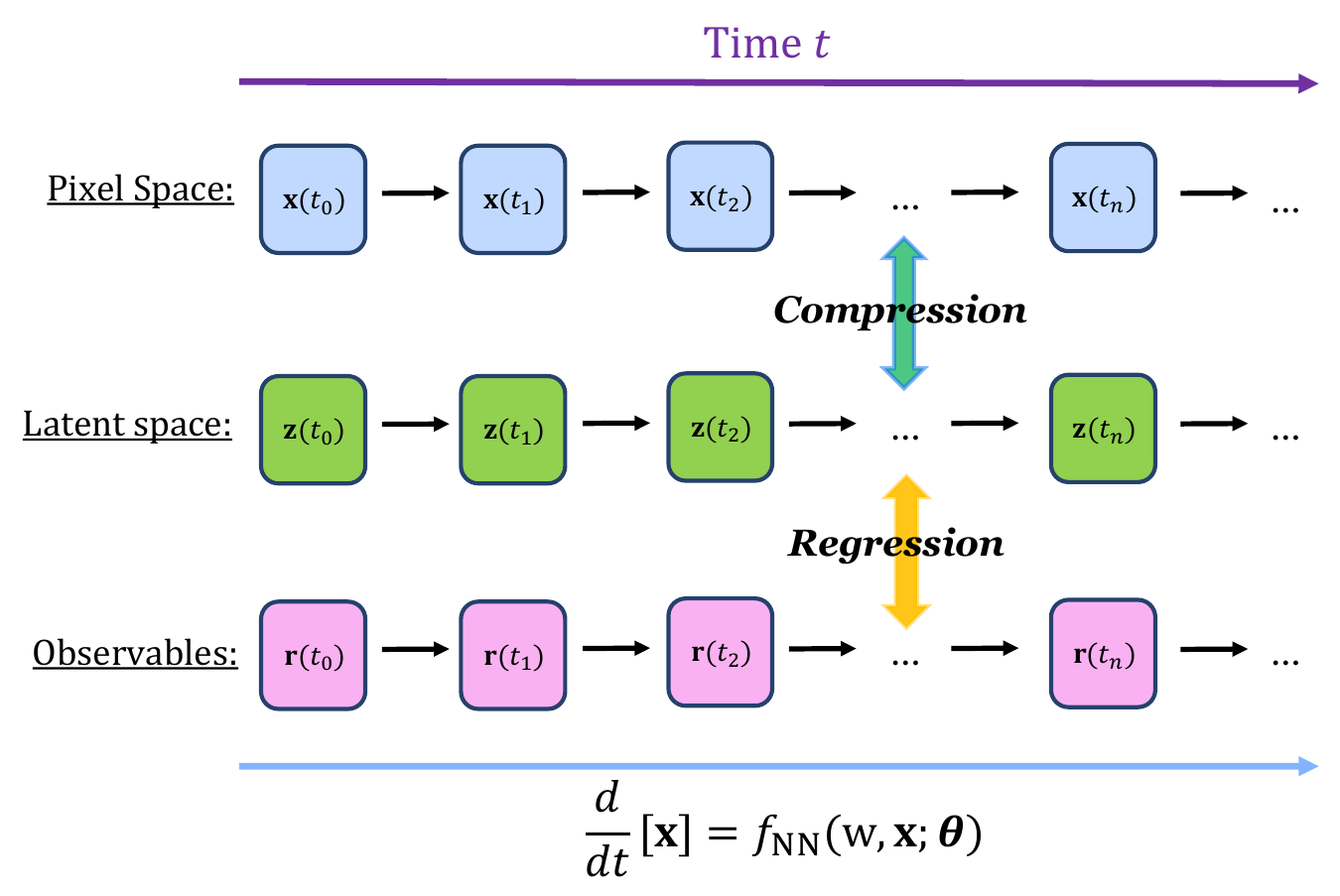}
\vspace{0pt}
\caption{\textbf{Data representations and transformations underlying the digital twin}. The various representations of the data at our disposal, and the tools used to connect them and build the digital simulator, are illustrated. The experimental snapshots (blue boxes, see Supplementary Section~\ref{appendix:dataset_and_preprocessing}) correspond to the dynamical trajectories $\{\mathbf{x}(t)\}$, while the lower-dimensional representation (green boxes) of the experiments $\{\mathbf{z}(t)\}$ is produced by a compression technique, as discussed in Supplementary Section~\ref{appendix:compression_and_regression}. The observables, such as particle imbalance, are given by the phase space trajectories $\{\mathbf{r}(t)\}$.
Phase space predictions can be obtained using regression, from the latent representation $\mathbf{z}$ (see Supplementary Section~\ref{subsec:regression_map}). The dynamics are learned by optimizing a neural ODE, as described in Supplementary Section~\ref{appendix:neural_ODE}. The predictions of the model and its generalization performance are presented in Supplementary Section~\ref{appendix:results_appendix}. While we build a digital twin for the images $\{\mathbf{x}\}$, we primarily proceed by modeling the dynamics in latent space $\{\mathbf{z}(t)\}$ (see Eq.~\ref{eq:neural_ode_general_form}), and we then map back to the higher-dimensional images $\{\mathbf{x}(t)\}$.}
\label{fig:summary_figure_s1}
\end{figure*}

The goal of the Supplementary Information is to elucidate the details behind the building blocks of the digital simulator that we construct for the unitary fermionic quantum gas experiment under consideration. In Fig.~\ref{fig:summary_figure_s1}, we display a high-level summary of those building blocks. The figure depicts the different types of trajectories that define the experimental dynamics:
\begin{enumerate}
    \item \textbf{Pixel space:} These are the spin-resolved experimental snapshots of a single spin component, given by the dynamical trajectories $\{\mathbf{x}(t)\}$.
    \item \textbf{Latent space:} The images are compressed into lower-dimensional representations $\{\mathbf{z}(t)\}$.
    \item \textbf{Observables:} From the experimental images, a set of physical observables comprising the particle and entropy imbalances $\Delta N$ and $\Delta S$, as well as the global thermodynamic observables $N$, $S$ and $T$, are extracted using the experimental analysis procedure based on the equation of state of the unitary Fermi gas \cite{Ku2012LambdaTransition}. We focus on the particle and entropy imbalances that generate the dynamics, and define $\big\{\mathbf{r}(t)\equiv\big(\Delta N (t)/N, \Delta S(t) / Nk_B\big)\big\}$.
\end{enumerate}

The figure also depicts the various tools we leverage to connect the various layers.
\begin{itemize}
    \item \textbf{Compression:} This is used to go from pixel space (i.e.\ images) to the lower-dimensional representation. We focus primarily on principal component analysis (PCA) in Supplementary Section~\ref{subsec:PCA_compression}, while we consider a neural network alternative more briefly in Supplementary Section~\ref{subsec:alternative_compression_method}. The reduction in dimensionality significantly increases the efficiency of the neural ODE optimization process without losing relevant information, and in the case of PCA, allows for a clear interpretation of the remaining dimensions as the directions of greatest data variation.
    \item \textbf{Regression:} While the dynamics to be learned are those of the images, we construct polynomial regression maps between their latent representations $\{\mathbf z\}$ and the experimentally extracted phase space observables $\{\mathbf r\}$. These maps allow us not only to express the predicted dynamics in observable phase space, but also to initialize synthetic experiments from prescribed target initial particle and entropy imbalances (see Supplementary Section~\ref{subsubsec:results_synthetic_experiments_init_state_appendix}). The details of the maps are presented in Supplementary Section~\ref{subsec:regression_map}.
\end{itemize}

Finally, the figure showcases the primary tool used to learn the dynamics:
\begin{itemize}
    \item \textbf{Neural ODE:} Here, we have a differential equation with a neural network $f_{\mathrm{NN}}$ on the right-hand side to learn the experimental dynamics of the images $\{\mathbf{x}(t)\}$. In practice, the neural ODE operates on their compressed representations $\{\mathbf{z}(t)\}$, with the channel width $\mathrm{w}$ entering as an additional input. We present the details of this analysis in Supplementary Section~\ref{appendix:neural_ODE}.
\end{itemize}

In Supplementary Section~\ref{subsec:results_generalization_appendix}, we present results detailing the generalization performance of our simulator. Ultimately, the digital twin performs new experiments by generating synthetic image dynamics, using the slew of tools presented above in the process. We display the results from a series of synthetic experiments in Figs.~\ref{fig:varying_width_main_body} and~\ref{fig:synthetic_experiments_nExp500} in the main body, as well as Fig.~\ref{fig:synthetic_experiments_3x3} in Supplementary Section~\ref{subsubsec:results_synthetic_experiments_plots_appendix}. Finally, in Supplementary Section~\ref{subsec:generative_model_initial_states}, we discuss an alternative approach to generating initial states using a conditional generative model. The interactive digital twin is presented in Supplementary Section~\ref{appendix:interactive_digital_twin}.

\section{The Quantum Gas Simulator}
\label{appendix:quantum_gas_simulator}

\begin{figure}
\includegraphics[scale=0.12]{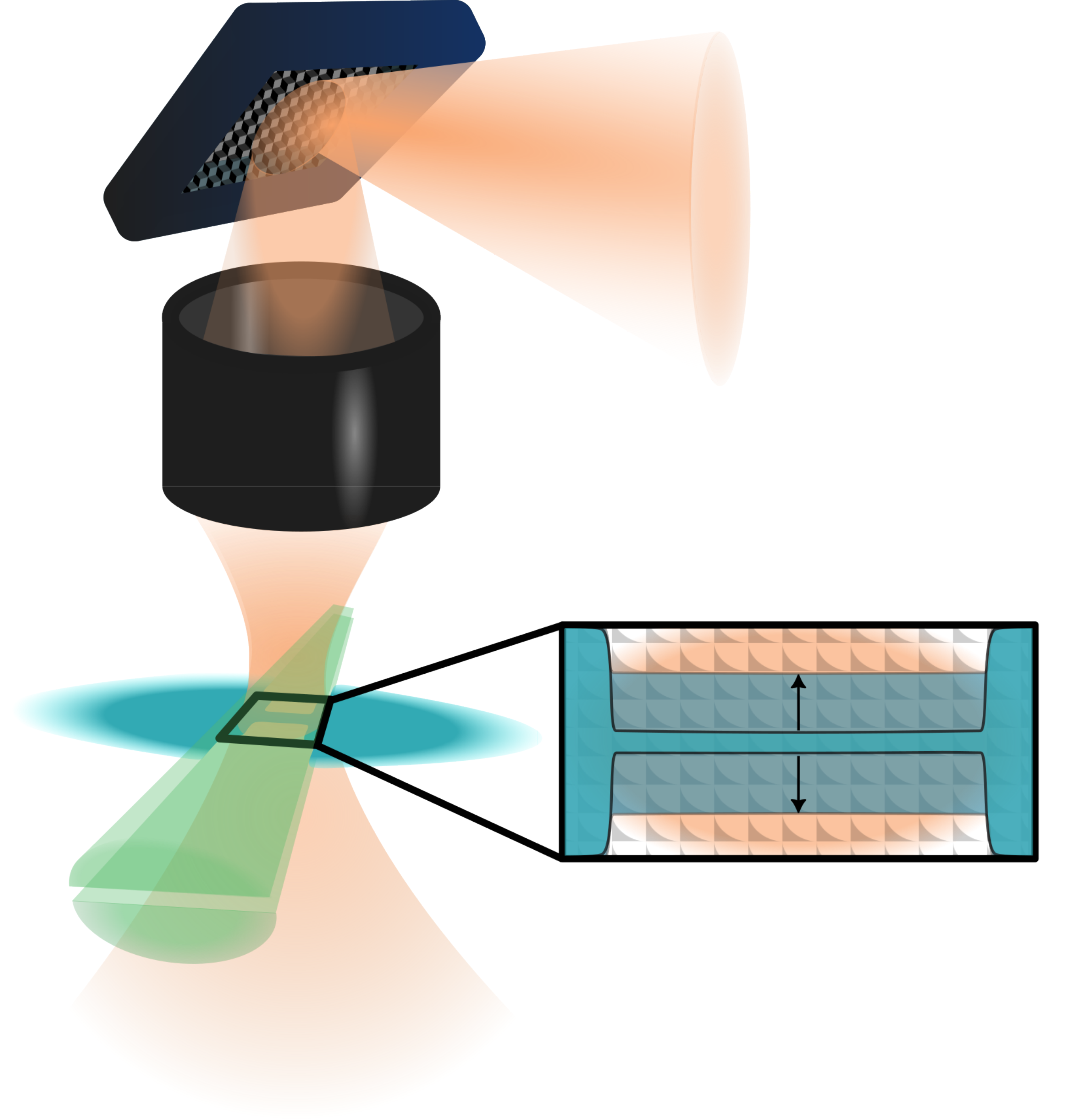}
\vspace{0pt}
\caption{\textbf{Experimental setup of the quantum gas simulator.} Two reservoirs of a spin-balanced, superfluid $^6$Li gas at unitarity are connected by a mesoscopic transport channel. Repulsive optical potentials provide transverse confinement, with a digital micromirror device controlling the programmed channel width $\mathrm{w}$. Particle and entropy imbalances between the reservoirs drive transport when a separating wall potential is removed. After a variable evolution time, the wall is restored and the reservoirs are measured by spin-resolved absorption imaging. These images provide the input to the digital twin and allow extraction of the reservoir particle numbers and entropies. Illustration adapted from Wili et al.~\cite{wili_huang_bonaccorsi_quantum_2026} (\href{https://creativecommons.org/licenses/by/4.0/}{CC BY 4.0}).} 
\label{fig:setup_quantum_gas_simulator}
\end{figure}

The analog quantum gas simulator and the experimental setup are depicted in
Fig.~\ref{fig:setup_quantum_gas_simulator}. We prepare a balanced mixture of the lowest and third-lowest hyperfine states of $^{6}\mathrm{Li}$ at the broad Feshbach resonance near $690\,\mathrm{G}$ and evaporatively cool it into the superfluid regime in a hybrid optical-magnetic trap. A repulsive lightsheet creates two reservoirs connected through a tightly confined transport region. A second repulsive beam, shaped by a digital micromirror device, defines the transverse channel width, while an attractive gate beam controls the local density. The programmed channel width (w) spans from 0.36 to 18 $\mu\mathrm{m}$ in the dataset considered here.

Initial particle and entropy imbalances are controlled by displacing the magnetic trap relative to the separating optical potentials during reservoir preparation and evaporation. Unequal compression of the reservoirs changes their evaporation efficiencies and hence their entropies. A repulsive wall beam isolates the reservoirs during preparation. Transport is initiated by removing this wall and stopped after a variable evolution time by restoring it.

Before readout, the channel and gate potentials are adiabatically removed while the wall maintains reservoir separation. The resulting approximately half-harmonic clouds are measured by sequential in situ absorption imaging of the two spin components. Reservoir atom numbers are extracted from the column densities, while temperatures and entropies are inferred using the universal equation of state of the unitary Fermi gas~\cite{Ku2012LambdaTransition}. Thermometry uses the first spin image because the first imaging pulse perturbs the density distribution recorded in the second image. The images used by the digital twin represent a single spin component. Because imaging is destructive, every sampled evolution time requires a new preparation and transport sequence.

\section{Dataset and Preprocessing}
\label{appendix:dataset_and_preprocessing}

\begin{figure*}
\includegraphics[scale=0.54]{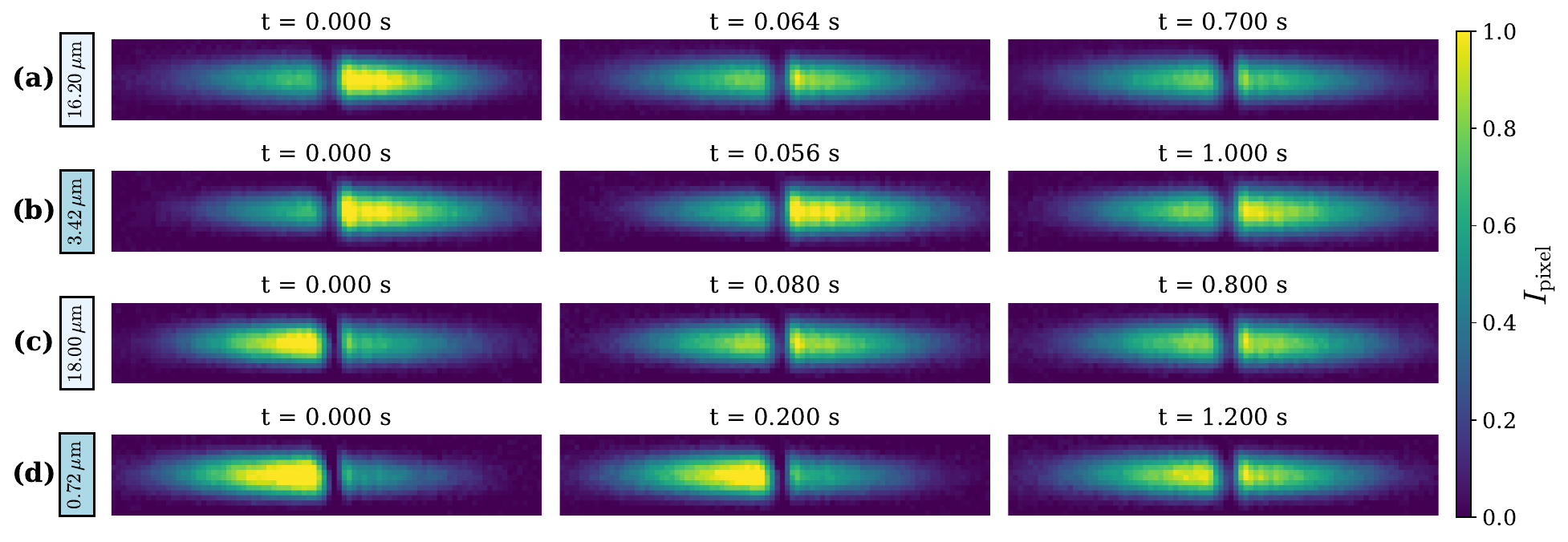}
\vspace{0pt}
\caption{\textbf{Experimental snapshots of fermionic transport at varying channel widths.}
We show the uncompressed experimental images
$\{\mathbf{x}(t)\}$ obtained from the quantum gas simulator described in Supplementary Section
\ref{appendix:quantum_gas_simulator}. The four rows depict the time evolution of experiments initialized in different states and conducted at different channel widths. Rows (a) and (b) depict two experiments with relatively wide $(\mathrm{w}=16.20 \,\mu \mathrm{m})$ and narrow $(\mathrm{w}=3.42\,\mu \mathrm{m})$ channel widths respectively in the $\Delta N(t=0)<0$ initial state regime, while experiments (c) and (d) analogously encode wide $(\mathrm{w}=18\,\mu \mathrm{m})$ and narrow $(\mathrm{w}=0.72\,\mu \mathrm{m})$ channel geometries respectively with initial states in the $\Delta N(t=0)>0$ regime. For all four experiments, images corresponding to the initial state, an intermediate state at short time, and the final state at relatively long time are shown. The colors correspond to normalized RGB values and the selected colormap is chosen to highlight differences in pixel intensity $I_\text{pixel}$. All images shown correspond to one of the two spin states of the gas, obtained using spin-resolved imaging as per the discussion in Supplementary Section~\ref{appendix:quantum_gas_simulator}. We note that the images shown have already been cropped and vertically adjusted according to the preprocessing procedure described in Supplementary Section \ref{appendix:dataset_and_preprocessing}.} 
\label{fig:experiments_original_four_rows}
\end{figure*}

The dataset generated by the experiments is organized as follows. Each experiment consists of a trajectory of images $\{\mathbf{x}(t)\}$ measured at various times $t$
that describe the dynamics of the flowing fermions. Each image
\begin{equation} \label{eq:image_pixel_definition}
    \mathbf{x}(t) \equiv \left(\mathrm{x}_1(t),\mathrm{x}_2(t),\dots,\mathrm{x}_{N_\mathbf{x}}(t)\right) \in \mathbb{R}^{N_\mathbf{x}},
\end{equation}
is itself a collection of pixel values (intensities) $\{\mathrm{x}_i\}$. We note that we will use the notation $I_{\text{pixel}}$ to refer to these intensities in many of our figures. From these images, one can extract quantities such as temperature $T$, particle number $N$, and entropy $S$.  The dynamics of four representative experiments, two with relatively wide channel widths $\mathrm{w} \sim 16$--$18\, \mu \mathrm{m}$ and two with relatively small widths $\mathrm{w} \lesssim 3.50 \, \mu \mathrm{m}$, are shown in the four rows of Fig.~\ref{fig:experiments_original_four_rows}. With pixel intensity correlated with fermion density, it is clear that increasing channel width seems to increase the flow of particles and heat. For narrow channels, the analog simulator appears to produce non-equilibrium steady states $-$ characterized by  $\mathbf{r}(t)\equiv(\Delta N (t)/N, \Delta S(t)/Nk_B) \neq 0$ $-$ that survive at long times $t\gg 0$.

\begin{figure}
\includegraphics[scale=0.65]{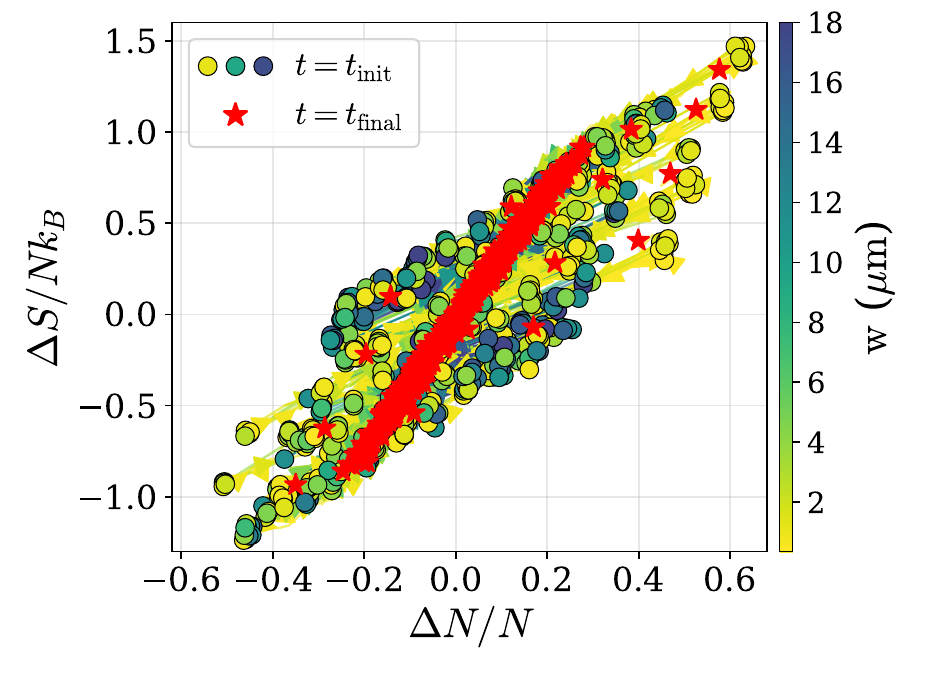}
\vspace{0pt}
\caption{\textbf{Experimental transport trajectories in observable phase space.} The trajectories $\mathbf{r}(t)=(\Delta N (t)/N, \Delta S(t)/Nk_B)$ are extracted from ground truth image dynamics for all 705 experiments in the dataset, using the technique described in Supplementary Section~\ref{appendix:quantum_gas_simulator}. Initial states (filled circles) and final states (red stars) are highlighted for effect, with the color of the curves denoting the width $\mathrm{w}$ associated with each experiment. The arrows indicate the direction of the time evolution for each curve. The final states ($\sim 0.7$--$1.5$ s) for most experiments combine to form a line of non-equilibrium steady states that approximately cuts through the origin.} 
\label{fig:phase_diagram_all_exp}
\end{figure}

In Fig.~\ref{fig:phase_diagram_all_exp}, the true experimental trajectories $\mathbf{r}(t)$ for all $705$ experiments in $(\Delta N, \Delta S)$ phase space are shown, with their initial and final states highlighted, alongside the channel widths controlling the flow for each. The final states are such that they appear to form a line of non-equilibrium steady states that cuts through the origin, regardless of the initial state locations and chosen widths. A small number of final states lie away from this line, corresponding to experiments in which the channel is sufficiently narrow to suppress transport. We note that while the final states are all imaged at times considered long for unitary Fermi gases \cite{Massignan_unitaryFermiGas_2005,Bruun_unitaryFermiGas_2007,Giorgini_FermiGas_2008,Zwerger_unitaryFermiGas_2012,Randeria_BCSBEC_2014}, in the limit $t \rightarrow \infty$ the curves are all expected to terminate at the origin, corresponding to full thermodynamic equilibrium.

We perform a series of preprocessing steps on the raw experimental snapshots. First, we crop the images on all sides to ensure that the reservoirs and their constituent fermions dominate the field of view. This results in a dimensionality of $N_\mathbf{x}=86\times16=1376$ pixels per image, having started from an initial $240\times 76=18240$ pixels. Next, we vertically adjust the position of the reservoirs such that the center of mass of all images aligns vertically. Finally, we normalize the pixel values to the range $[0,1]$~\cite{Singh_dataNormalizationML_2020,Mishkov_dataNormalizationML_2022,deAmorim_dataNormalizationML_2023}.

It is important to note that we first test the digital simulator's ability to generalize by having it train on a set of images that consists of only 80\% of the experiments, randomly selected for this purpose. This means that, at the generalization testing stage, every building block of the simulator, including the compression and neural ODE blocks, is built off of the training set only. This applies to all results discussed in Supplementary Sections~\ref{appendix:dataset_and_preprocessing},~\ref{appendix:compression_and_regression},~\ref{appendix:neural_ODE} and the generalization results in Section~\ref{subsec:results_generalization_appendix}. However, the actual final digital simulator that performs the synthetic experiments (discussed in Section ~\ref{subsec:results_synthetic_experiments_appendix}) is trained on the full dataset.

\begin{figure*}
\includegraphics[scale=0.395]{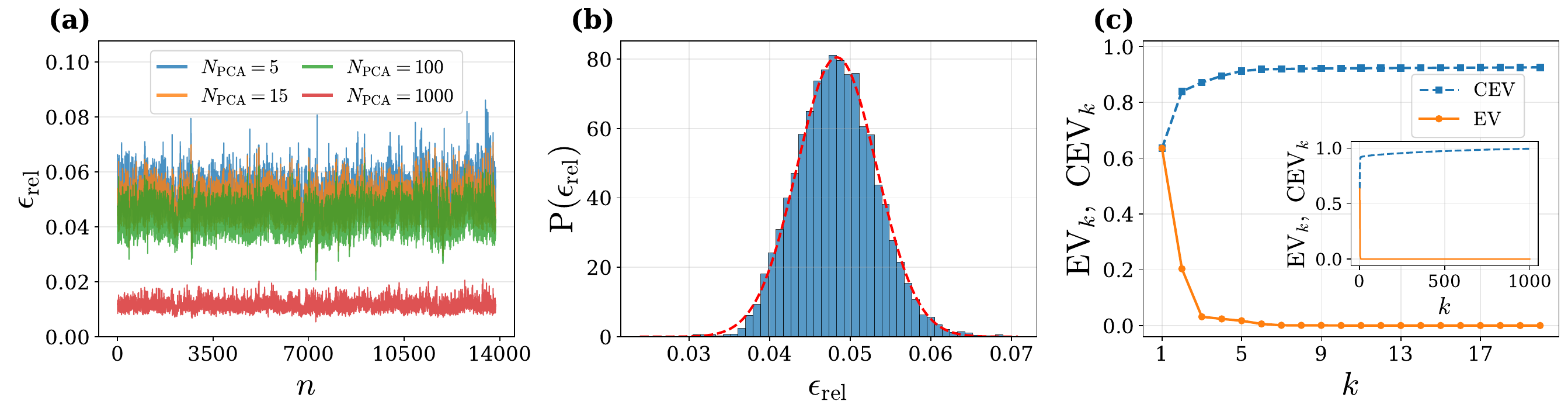}
\vspace{0pt}
\caption{\textbf{Reconstruction accuracy of principal component analysis.} \textbf{(a)} Reconstruction error $\epsilon_\mathrm{rel}$ (see Eq.~\ref{eq:reconstruction_error}) as a function of image index $n$ corresponding to four different PCA truncations for all 13847 images in the dataset, including both the training and test sets. Beyond $N_\text{PCA}= 5$, $\epsilon_\mathrm{rel}$ decreases very slowly as $N_\text{PCA}$ continues to increase to its maximum value of $1376$. \textbf{(b)} Probability distribution $\mathrm{P}(\epsilon_\mathrm{rel})$ over the set of $\epsilon_\mathrm{rel}$ values corresponding to the $N_\text{PCA}=15$ compression in panel \textbf{(a)}. The dashed red curve corresponds to the normal distribution $\mathcal{N}\left(\mu_{\epsilon_\mathrm{rel}},\sigma_{\epsilon_\mathrm{rel}}\right)$ with $\mu_{\epsilon_\mathrm{rel}}$ and $\sigma_{\epsilon_\mathrm{rel}}$ respectively the mean and standard deviation of the set $\{\epsilon_\mathrm{rel}\}$. \textbf{(c)} Explained and cumulative explained variance ratios $\mathrm{EV}_k$ and $\mathrm{CEV}_k$ respectively (see Eqs.~\ref{eq:explained_variance} and~\ref{eq:cumulative_explained_variance}) as a function of PCA component index $k$ ($\mathbf{v}_k$), up to $k=20$. In the inset, the same quantities are plotted up to $k=1000$ for effect, showcasing that beyond the first few components, the remaining majority play only a small role in explaining the variance in the data. 
} 
\label{fig:three_plot_multiplot}
\end{figure*}

\section{Compression \& Regression}
\label{appendix:compression_and_regression}

\subsection{Latent Space: Principal Component Analysis}
\label{subsec:PCA_compression}

Once the images are preprocessed, they are ready to be used further downstream. In our version of the simulator, we focus on compressing the images to a lower-dimensional (latent) representation. We begin with principal component analysis (PCA) \cite{pearson_PCA_1901,hotelling_PCA_1933,jolliffe_PCA_2002,shlens_pca_2014}, which appears to be highly effective for the current dataset, without losing relevant information in the images. In PCA, the coordinate frame in image space (of dimension $N_\mathbf{x}$) is rotated such that the main axis lies along the direction describing the largest variance in the data, with all other axes orthogonal and ordered according to their contributions to the variation. The directions (components) with the lowest contributions are discarded to remove uncorrelated noise, as we will see below.

We use the covariance method \cite{shlens_pca_2014} to execute the transformation. First, we build the covariance matrix $\{\mathbf{P}_{ij}\}$, whereby
\begin{equation} \label{eq:covariance_ij_definition}
    \mathbf{P}_{ij} \equiv \mathbb{E}\left[\left(\mathrm{x}_i-\mathbb{E}\left[\mathrm{x}_i\right]\right) \left(\mathrm{x}_j-\mathbb{E}\left[\mathrm{x}_j\right]\right)\right] \equiv \langle \mathrm{x}_i \mathrm{x}_j\rangle_c
\end{equation}
represents the connected correlation function between pixels $i$ and $j$. Here it will also be useful to define the mean vector
\begin{equation}
    \boldsymbol{\mu}\equiv \mathbb{E}[\mathbf{x}].
\end{equation}
It can be shown that diagonalizing $\mathbf{P}$ as per 
%produces orthonormal eigenvectors $\{\mathbf{v}_k\}$ that form a new basis for $\mathcal{H}$ and that point in the directions along which the data variation is the greatest. 
\begin{equation} \label{eq:PCA_eigenvalue_equation}
    \mathbf{P}\mathbf{v}_k = \lambda_k \mathbf{v}_k
\end{equation}
produces orthonormal eigenvectors $\{\mathbf{v}_k\}$ (with $\mathbf{v}_k \in \mathbb{R}^{N_\mathbf{x}}$) that form a new basis for the image space. The corresponding eigenvalues $\{\lambda_k\}$ measure the strength of the variation via the explained variance ratio $\mathrm{EV}$, defined by
\begin{equation} \label{eq:explained_variance}
    \mathrm{EV}_k \equiv \frac{\lambda_k}{\sum_{k'} \lambda_{k'}}
\end{equation}
where the index $k$ specifies the eigenvector under consideration. The full  matrix of eigenvectors $\mathbf{V} \in \mathbb{R}^{N_\mathbf{x}\times N_\mathbf{x}}$ satisfies $\mathbf{V}\mathbf{V}^\mathrm{T}=\mathbb{I}$, and defines the transformation of an image $\mathbf{x}$ from the original representation to the rotated basis $\{\mathbf{v}\}$, as per
\begin{align}
    \mathbf{x}\rightarrow \mathbf{V}\mathbf{V}^\mathrm{T} (\mathbf{x}-\boldsymbol{\mu}) &=\left(\sum_k \mathbf{v}_k \mathbf{v}_k^\mathrm{T}\right)(\mathbf{x}-\boldsymbol{\mu}) \nonumber\\
    &= \sum_k\left[\mathbf{v}_k^\mathrm{T}(\mathbf{x}-\boldsymbol{\mu})\right]\mathbf{v}_k \nonumber\\
    &\equiv \sum_k c_k \mathbf{v}_k,\nonumber
\end{align}
where the vector of coefficients $\mathbf{x}_\text{rot}\equiv (c_1,c_2,...,c_{N_\mathbf{x}})$ represents the image expressed in the rotated basis.

The idea behind the PCA compression scheme is that most of the coefficients $c_k$ are associated with directions that have a very low explained variance $\mathrm{EV}_k$ and correspond to random experimental noise. We therefore choose to retain a number $N_\text{PCA}$ of $(c_k,\mathbf{v}_k)$ pairs, such that $N_\text{PCA} \ll N_\mathbf{x}$. Formally, we define the compressed vector as
\begin{equation} \label{eq:x_PCA_definition}
    \mathbf{z} \equiv \left(c_1,c_2,...,c_{N_\text{PCA}}\right).
\end{equation}
and $\mathbf{V}'\in \mathbb{R}^{N_\mathbf{x}\times N_\text{PCA}}$ is the matrix of retained eigenvectors. The latter forms a linear map to the lower-dimensional space. Indeed, any vector $\mathbf{x}$ has a latent PCA-space representation $\mathbf{z}$, given by
\begin{equation} \label{eq:latent_vector_definition}
    \mathbf{z} = (\mathbf{V'})^T(\mathbf{x}-\boldsymbol{\mu}),
\end{equation}
leading to
\begin{align}  \label{eq:image_reconstruction}
    \mathbf{x}\xrightarrow{\text{PCA}} \boldsymbol{\mu}+\mathbf{V'}\left(\mathbf{V'}\right)^\mathrm{T} (\mathbf{x}-\boldsymbol{\mu}) &\equiv \boldsymbol{\mu}+\left(\sum_{k=1}^{N_\text{PCA}} \mathbf{v}_k\mathbf{v}_k^\mathrm{T}\right) (\mathbf{x}-\boldsymbol{\mu})\\ \label{eq:image_in_PCA_basis_after_discarding}
    &=\boldsymbol{\mu}+\sum_{k=1}^{N_\text{PCA}} c_k\mathbf{v}_k
\end{align}
where $\boldsymbol{\mu}+\mathbf{V'}\left(\mathbf{V'}\right)^\mathrm{T} (\mathbf{x}-\boldsymbol{\mu})$ is called the PCA-based image reconstruction (itself $N_{\mathbf{x}}$-dimensional). Once $N_\text{PCA}$ is selected, all experimental trajectories in pixel space are transformed as follows:
\begin{equation} \label{eq:xI_to_xPCA_transformation_equation}
    \{\mathbf{x}(t) \}\xrightarrow{\text{PCA}}\{\mathbf{z}(t)\}
\end{equation}

\begin{figure*}
\centering
\includegraphics[scale=0.54]{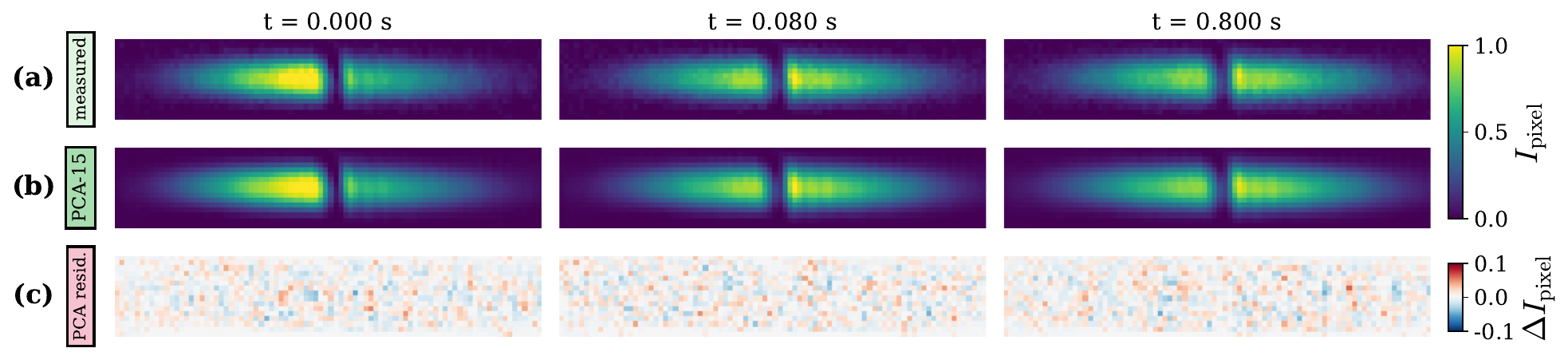}
\vspace{0pt}
\caption{\textbf{PCA faithfully reconstructs experimental image sequences.} \textbf{(a)} Uncompressed images $\{\mathbf{x}(t)\}$ corresponding to the dynamics experiment shown in row (c) of Fig.~\ref{fig:experiments_original_four_rows}. \textbf{(b)} PCA-based reconstruction of the experiment, $\{\boldsymbol{\mu}+\mathbf{V'}\left(\mathbf{V'}\right)^\mathrm{T} (\mathbf{x}(t)-\boldsymbol{\mu})\}$ as per Eq.~\ref{eq:image_reconstruction}, using $N_\text{PCA}=15$ components. \textbf{(c)} PCA reconstruction residuals, given by the difference in pixel intensity $\Delta \boldsymbol{I}_\text{pixel}$ between the measured experimental images in \textbf{(a)} and their PCA reconstructions in \textbf{(b)}. The differences are clearly very small, with the noise depicted in \textbf{(c)} effectively constituting Gaussian noise as depicted in Fig.~\ref{fig:three_plot_multiplot}(b).}
\label{fig:experiment_reconstruction_diff}
\end{figure*}

\begin{figure*}
\includegraphics[scale=0.50]{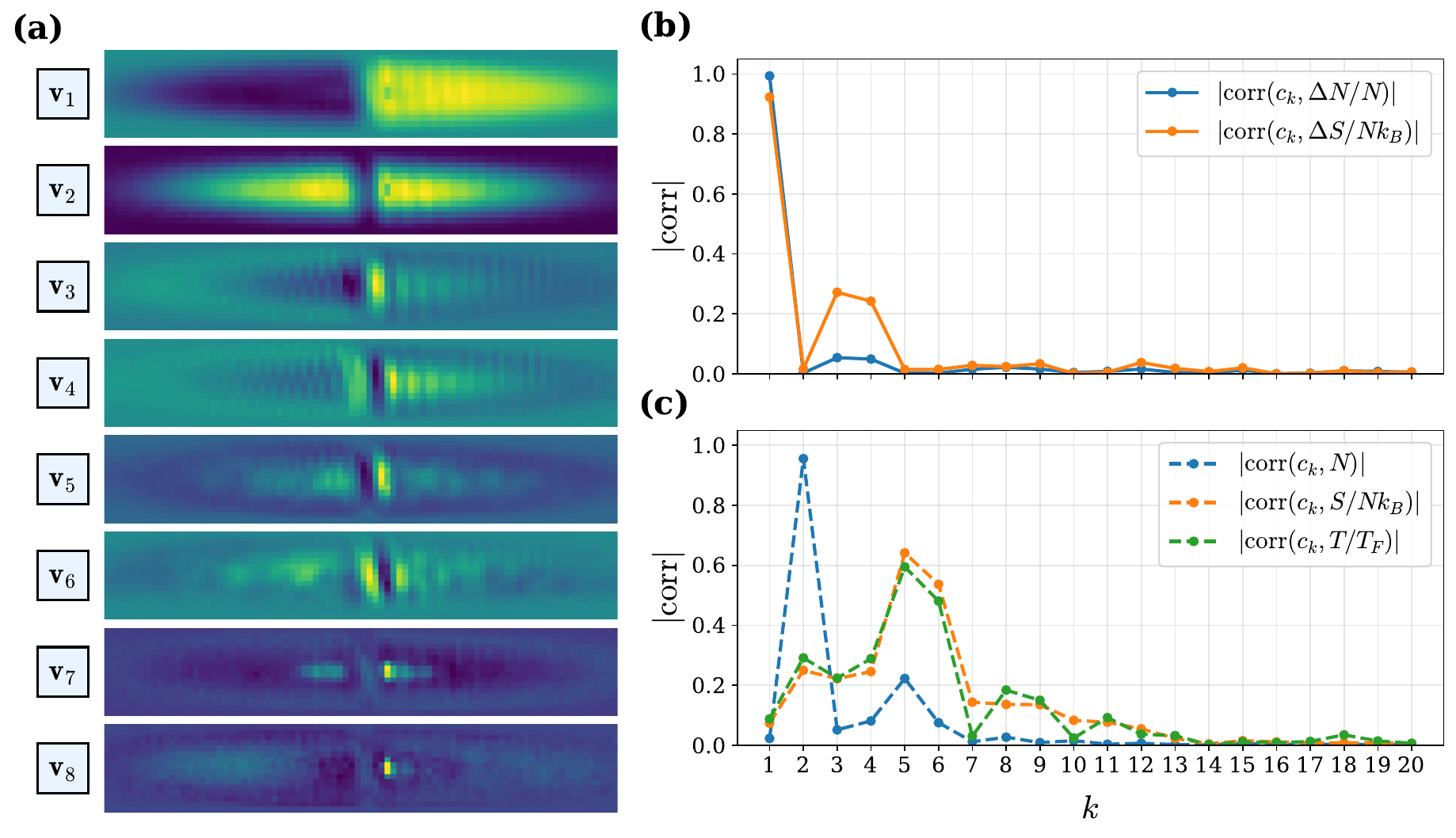}
\vspace{0pt}
\caption{\textbf{Leading principal components and their correlations with transport observables.} \textbf{(a)} Visual representation of the 8 components $\{\mathbf{v}_k\ \forall k\in [1,8]\}$ with the largest explained variance ratio $\mathrm{EV}_k$ as produced by the PCA coordinate transformation discussed in Supplementary Section \ref{subsec:PCA_compression} (see Eq.~\ref{eq:PCA_eigenvalue_equation} and connected discussion). Among others, $\mathbf{v}_1$ and $\mathbf{v}_2$ are relatively easy to interpret. \textbf{(b)}, \textbf{(c)} Pearson correlation coefficient (Eq.~\ref{eq:pearson_corr_coeff}) depicting correlations between the coefficients $\{c_k\}$ corresponding to the first $20$ components (see Eqs.~\ref{eq:x_PCA_definition} and~\ref{eq:image_in_PCA_basis_after_discarding}) and \textbf{(b)} the imbalance observables $\Delta N/N$ and $\Delta S / N k_B$, as well as \textbf{(c)} the global thermodynamic observables $S$, $N$ and temperature $T/T_F$ (here $T_F$ is the Fermi temperature). All three panels are built off the training set only. The first component coefficient $c_1$ is clearly intimately correlated with both $\Delta N$ and $\Delta S$, while $c_3$ and $c_4$ appear to have non-trivial correlations with the entropy imbalance specifically. At the same time, $\mathbf{v}_2$ appears to be strongly representative of the global fermion number $N$. Beyond $k\approx 13$, the correlations appear trivial, providing further justification for our choice to discard all components beyond $k=15$.} 
\label{fig:PCAcomponents_correlations}
\end{figure*}

Ultimately, our choice of $N_\text{PCA}$ is underpinned by the results in Figs.~\ref{fig:three_plot_multiplot},~\ref{fig:experiment_reconstruction_diff} and~\ref{fig:PCAcomponents_correlations}. In Fig.~\ref{fig:three_plot_multiplot}(a), we plot the reconstruction error

\begin{equation} \label{eq:reconstruction_error}
    \epsilon_\text{rel}(\mathbf{x}) = \frac{\sum_i\big|\mathrm{x}_i-[\boldsymbol{\mu}+\mathbf{V'}\left(\mathbf{V'}\right)^\mathrm{T}
    (\mathbf{x}-\boldsymbol{\mu})]_i\big|}{\sum_j \mathrm{x}_j}
\end{equation}
as a function of image index $n$ for four values of $N_\text{PCA}$, with the index $i$ specifying pixels in Eq.~\ref{eq:reconstruction_error}. What is clear is that jumping from $N_\text{PCA}=15$ to $100$ only changes $\epsilon_\text{rel}$ incrementally. Fig.~\ref{fig:three_plot_multiplot}(b) shows that in the case $N_\text{PCA}=15$, the distribution $P(\epsilon_\text{rel})$ across the dataset is nearly a perfect Gaussian, validating our choice of error metric \cite{fischer_history_CLT_2011}.
Finally, Fig.~\ref{fig:three_plot_multiplot}(c) depicts the explained variance ratio $\mathrm{EV}_k$ and its cumulative counterpart 
\begin{equation} \label{eq:cumulative_explained_variance}
    \mathrm{CEV}_k=\sum\limits_{k'=1}^k \mathrm{EV}_{k'},
\end{equation}
where $\mathrm{EV}_k$ is arranged in descending order. Beyond the first few values of $k$, all the remaining components appear to play an exponentially decreasing role in explaining the data variation.

Next, in Fig.~\ref{fig:experiment_reconstruction_diff}, we showcase the PCA-based reconstruction of the experiment in Fig.~\ref{fig:experiments_original_four_rows}(c), alongside the PCA reconstruction residuals $\Delta \boldsymbol{I}_\text{pixel}\equiv\mathbf{x}-\left[\boldsymbol{\mu}+\mathbf{V'}\left(\mathbf{V'}\right)^\mathrm{T} (\mathbf{x}-\boldsymbol{\mu})\right]$, with $N_\text{PCA}$ set to $15$. The minor pixel differences highlight the quality of the reconstruction with only a small number of components. In Fig.~\ref{fig:PCAcomponents_correlations}(a), we visualize the first eight components $\mathbf{v}_1, \mathbf{v}_2, \dots, \mathbf{v}_8$, and then in Figs.~\ref{fig:PCAcomponents_correlations}(b) and (c), we plot the Pearson correlation coefficient (with $\sigma$ indicating standard deviations)~\cite{pearson_regression_1895} 
\begin{equation} \label{eq:pearson_corr_coeff}
    \text{corr}(c_k,X)=\frac{\langle c_k X\rangle_c}{\sigma_{c_k}\sigma_X}
\end{equation}
between the PCA coefficients $\{c_k\}$ corresponding to the set $\{\mathbf{v}_k\}$ and a number of physical observables $\{X\}$, including the imbalance observables $\Delta N / N$ and $\Delta S/Nk_B$ that generate the dynamics, and the global thermodynamic observables $N$, $S$ and $T$. The first observation to note is that given how strongly correlated $c_1$ is to both $\Delta N$ and $\Delta S$, as well as how large $\text{corr}(c_2,N)$ is, $\mathbf{v}_1$ and $\mathbf{v}_2$ can be said to strongly represent the imbalances and the global fermion number respectively. However, $c_3$ and $c_4$ also appear to have non-trivial correlations with the entropy imbalance, lending $\mathbf{v}_3$ and $\mathbf{v}_4$ interesting entropic interpretations, especially considering their equally strong correlations with both $S$ and $T$ as shown in panel (c). The remaining correlations between the coefficients and the global thermodynamic observables seem to decay around $k=13$, and as such, the evidence from the PCA compression is clear: setting $N_\text{PCA}=15$ and discarding the remaining components seems a reasonable choice, and this is the choice we make for our version of the simulator of the quantum gas experiment at hand.

We note that the appearance of $\mathbf{v}_2$ as the second most important component from the perspective of data variation is logical given how each data point in each experiment requires a new transport run, for which a new initial state is prepared with the global fermion number only controllable up to experimental error \cite{fabritius_mohan_entropy_2024}. Thus, the true time series for each experiment contains a flicker in overall pixel intensity.

\subsection{Other Compression Technique}
\label{subsec:alternative_compression_method}

\begin{figure}[tbh]
    \centering
    \includegraphics[width=0.5\linewidth]{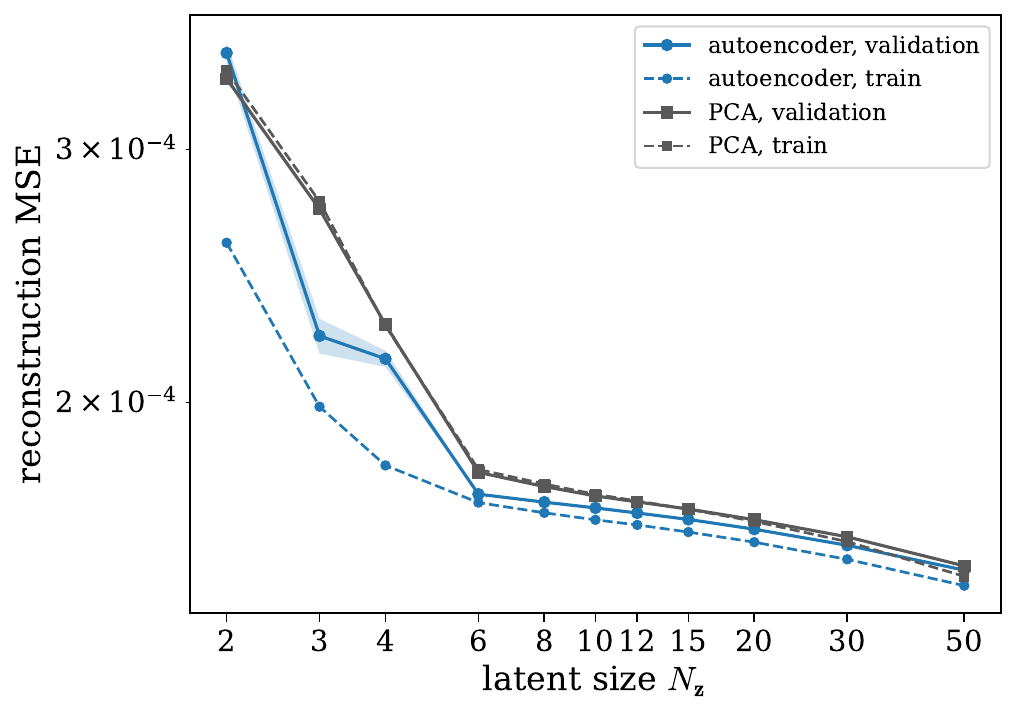}
    \caption{\textbf{Comparison of PCA and autoencoder reconstruction errors.} Mean squared reconstruction error on the training (dashed) and validation (solid) sets as a function of the latent dimension $N_{\mathbf{z}}$, for the neural autoencoder (circles) and for PCA with the same number of components (squares). The shaded band spans two training runs with different random initializations, illustrating the stability of the results.}
    \label{fig:ae_vs_pca_loss}
\end{figure}

We consider other compression techniques that use nonlinear transformations explicitly. A nonlinear compression method might in principle capture the relevant signals in the data with fewer components, or simply capture relevant nonlinear variations that PCA does not capture. To test whether this is true for our experimental snapshots, we compare PCA with a neural compression technique, a neural autoencoder (AE) \cite{hinton2006reducing}. Since PCA is already highly effective, we design a neural network that clearly contains PCA as a special case, thereby guaranteeing we can at least reproduce the PCA results. We also train the autoencoder on a loss function that PCA happens to  minimize, such that any difference between the two methods is attributable to the nonlinearity alone. As discussed below, we consistently find that PCA performs very similarly to nonlinear methods, and therefore use it as our default latent-space method in subsequent sections.

The model is optimized to minimize the mean squared reconstruction error over the training images, for which PCA with $N_\mathbf{z}$ components is the optimal linear solution.  Each image $\mathbf{x}\in\mathbb{R}^{N_{\mathbf{x}}}$ is again first centered and scaled, $(\mathbf{x}-\boldsymbol{\mu})/\sigma_{\mathbf{x}}$, with $\boldsymbol{\mu}$ the mean training image and $\sigma_{\mathbf{x}}$ the standard deviation of the centered training pixels. 

After preprocessing, the latent representation is obtained via the encoder
\begin{align}
  \mathbf{h}^{(1)} &= \mathbf{W}^{(1)} \mathbf{x}, \\
  \mathbf{h}^{(2)} &= f_{\mathrm{act}}\bigl(\mathbf{h}^{(1)} + \mathbf{b}^{(2)}\bigr), \\
  \mathbf{z} &= \mathbf{W}^{(3,A)} \mathbf{h}^{(1)} + \mathbf{W}^{(3,B)} \mathbf{h}^{(2)} + \mathbf{b}^{(3)},
\end{align}
and a decoder that reconstructs an approximation of the input image,
\begin{align}
  \mathbf{h}^{(4)} &= f_{\mathrm{act}}\bigl(\mathbf{W}^{(4)} \mathbf{z} + \mathbf{b}^{(4)}\bigr), \\
  \mathbf{h}^{(5)} &= \mathbf{W}^{(5,A)} \mathbf{z} + \mathbf{W}^{(5,B)} \mathbf{h}^{(4)}, \\
  \hat{\mathbf{x}} &= \mathbf{W}^{(1)\top} \mathbf{h}^{(5)} + \mathbf{b}^{(6)}. \label{eq:decoder_last_layer}
\end{align}
Here, $\mathbf{x}, \hat{\mathbf{x}}\in\mathbb{R}^{N_{\mathbf{x}}}$, $\mathbf{z}\in\mathbb{R}^{N_{\mathbf{z}}}$ and all hidden vectors $\mathbf{h}^{(k)}\in\mathbb{R}^{N_\mathbf{h}^\mathrm{(AE)}}$, so that $\mathbf{W}^{(1)}\in\mathbb{R}^{N_\mathbf{h}^\mathrm{(AE)}\times N_{\mathbf{x}}}$, $\mathbf{W}^{(3,A)},\,\mathbf{W}^{(3,B)}\in\mathbb{R}^{N_{\mathbf{z}}\times N_\mathbf{h}^\mathrm{(AE)}}$, $\mathbf{W}^{(4)},\,\mathbf{W}^{(5,A)}\in\mathbb{R}^{N_{\mathbf{h}}\times N_{\mathbf{z}}}$ and $\mathbf{W}^{(5,B)}\in\mathbb{R}^{N_\mathbf{h}^\mathrm{(AE)}\times N_\mathbf{h}^\mathrm{(AE)}}$. The bias vectors satisfy $\mathbf b^{(2)},\mathbf b^{(4)}\in\mathbb R^{N_\mathbf{h}^\mathrm{(AE)}}$, $\mathbf b^{(3)}\in\mathbb R^{N_z}$, and $\mathbf b^{(6)}\in\mathbb R^{N_\mathbf{x}}$. Furthermore, $f_{\mathrm{act}}$ is the rectified linear unit (ReLU) activation function (see Eq.~\ref{eq:relu_activation_function_definition}), and we use $N_\mathbf{h}^\mathrm{(AE)} = 64$. The encoder's first matrix $\mathbf{W}^{(1)}$ is reused, transposed in the last decoder layer as per Eq.~\ref{eq:decoder_last_layer}, as in PCA. 

The linear paths via $\mathbf{W}^{(3,A)}$ and $\mathbf{W}^{(5,A)}$ make the linear PCA transformation directly available to the model, and the nonlinear branches alongside them, which act like the projection shortcuts of residual networks~\cite{he2016deep}, only need to learn corrections to that linear map. Without these paths the model struggles to reproduce the performance of PCA. Setting $\mathbf{W}^{(3,B)} = \mathbf{W}^{(5,B)} = \mathbf{0}$ and all biases to zero, taking the first $N_{\mathbf{z}}$ rows of $\mathbf{W}^{(1)}$ to be the leading principal components $\mathbf{V}'^{\top}$, and choosing $\mathbf{W}^{(3,A)} = [\,\mathbf{I}\;\;\mathbf{0}\,]$ and $\mathbf{W}^{(5,A)} = \mathbf{W}^{(3,A)\top}$ so that those rows are selected reduces the model to PCA~\cite{baldi1989neural}, i.e. $\hat{\mathbf{x}} = \mathbf{V}'\mathbf{V}'^{\top}\mathbf{x}$. This ensures that any improvement over PCA is due to the nonlinearity of $f_\text{act}$. We initialize $\mathbf{W}^{(5,A)}$, $\mathbf{W}^{(5,B)}$ and $\mathbf{b}^{(6)}$ to zero, so the untrained model yields $\hat{\mathbf{x}} = \mathbf{0}$ in preprocessed coordinates, corresponding to the mean image $\boldsymbol{\mu}$ in the original unprocessed pixel space.

\begin{figure}[tbh]
    \centering
    \includegraphics[width=0.9\linewidth]{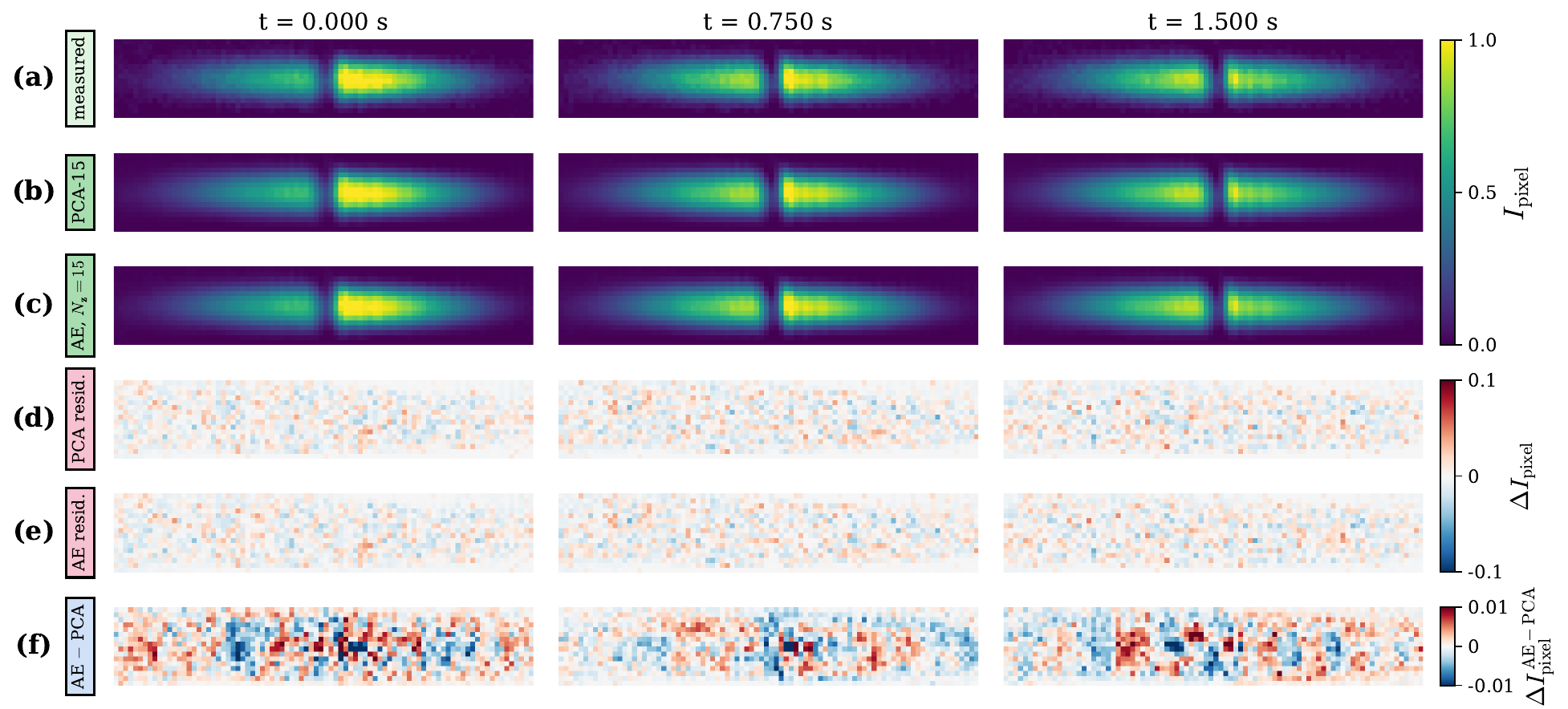}
    \caption{\textbf{Comparison of PCA and autoencoder image reconstructions.} Reconstructed images at $N_{\mathbf{z}} = 15$ for a typical validation experiment are shown at three times. \textbf{(a)} Measured image, \textbf{(b)} PCA reconstruction with 15 components, \textbf{(c)} autoencoder (AE) reconstruction. \textbf{(d)}, \textbf{(e)} Residuals, i.e.\ the measured image minus the reconstruction, for PCA and the autoencoder: $\Delta I_\text{pixel} = I_\text{pixel} - \hat{I}_\text{pixel}$, with $\hat{I}_\text{pixel}$ the reconstructed value. Neither approach shows visible structure in its reconstruction error. \textbf{(f)} Amplified difference between the two residuals (d, e), i.e.\ $\Delta I_\text{pixel}^{\text{AE}-\text{PCA}} = \hat{I}_\text{pixel}^{\text{AE}} - \hat{I}_\text{pixel}^{\text{PCA}}$.}
    \label{fig:ae_reconstruction}
\end{figure}

We compare the performance of the nonlinear neural compression technique with PCA in Fig.~\ref{fig:ae_vs_pca_loss}. We observe that we obtain losses very similar to those obtained with PCA for $N_{\mathbf{z}} \geq 6$. Furthermore, we show the reconstructed images and remaining reconstruction errors of both methods in Fig.~\ref{fig:ae_reconstruction} and observe that both have a similar remaining uncorrelated noise after reconstruction. The differences between both methods are minimal, which validates the use of PCA for further analysis.

\subsection{Observable Regression Map}
\label{subsec:regression_map}

\begin{figure*}
\includegraphics[scale=0.54]{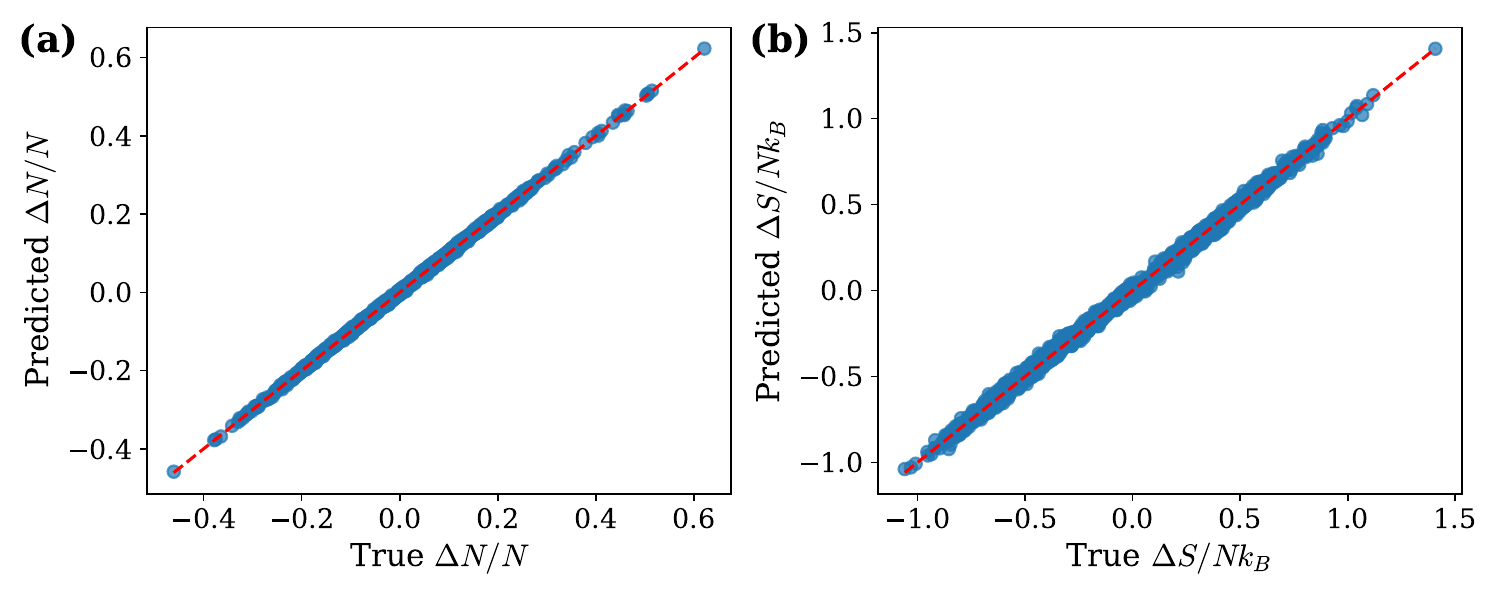}
\vspace{0pt}
\caption{\textbf{Polynomial regression accurately maps latent states to physical observables.} Shown here are predictions of the polynomial regression model in Eq.~\ref{eq:polreg_forward_map} for the set of $\{\mathbf{r}\}=\big\{(\Delta N/N,\Delta S / Nk_B)\big\}$ values in the test set after optimizing a sum-of-squared errors loss, as a function of the true $\{\mathbf{r}\}$ values associated with each image in the set. The optimization is performed on the training set only. The statistical fit is described by coefficients of determination \cite{Hastie_statistics_2009} of $R^2\approx 0.99944131$ for the particle imbalance in panel $\textbf{(a)}$, and $R^2\approx 0.99794841$ for the entropy imbalance in panel $\textbf{(b)}$, showing that the model's ability to generalize is strong.}
\label{fig:regression_plots}
\end{figure*}

We now connect the PCA-reduced latent representations of the images $\{\mathbf{z}(t)\}$ to the observable phase space trajectories $\{\mathbf{r}(t)\}$. The observables are already obtained from the experimental snapshots through the procedure described in Supplementary Section~\ref{appendix:quantum_gas_simulator}. Here, we construct regression maps that reproduce these observables from the latent representations and, conversely, allow us to generate initial latent states from preselected particle and entropy imbalances in order to run synthetic experiments in the compressed space, as described in Supplementary Section  ~\ref{subsubsec:results_synthetic_experiments_init_state_appendix}. Since linear models are too restrictive for these maps, we choose a polynomial regression model of third degree $h^\text{pol-reg-3}_{\mathbf{z}\rightarrow\mathbf{r}}$, defined as:
\begin{equation}
\begin{split} \label{eq:polreg_forward_map}
    \mathbf{r} &= h^\text{pol-reg-3}_{\mathbf{z}\rightarrow\mathbf{r}}(\mathbf{z}),\\
    \big(\Delta N / N\big)(\{c_m\})
    &= b^{(N)} + \sum_{i=1}^{N_\text{PCA}} A_i^{(N)} c_i
    + \sum_{i \leq j} B_{ij}^{(N)} c_i c_j
    + \sum_{i \leq j \leq k} C_{ijk}^{(N)} c_i c_j c_k,\\
    \big(\Delta S / Nk_B\big)(\{c_m\})
    &= b^{(S)} + \sum_{i=1}^{N_\text{PCA}} A_{i}^{(S)} c_i
    + \sum_{i \leq j} B_{ij}^{(S)} c_i c_j
    + \sum_{i \leq j \leq k} C_{ijk}^{(S)} c_i c_j c_k.
\end{split}
\end{equation}
Here, the coefficients $\left(b_N,b_S,\{A_{i}^{(N)}\},\{A_{i}^{(S)}\},\{B_{ij}^{(N)}\},\{B_{ij}^{(S)}\},\{C_{ijk}^{(N)}\},\{C_{ijk}^{(S)}\}\right)$ are determined by minimizing the mean-squared-error (MSE) loss function defined on the training set. For numerical stability, the polynomial regression is performed in double precision using a truncated singular value decomposition (SVD) least-squares fit, thereby suppressing poorly constrained singular directions. In Fig.~\ref{fig:regression_plots}, we plot the predicted set of $\mathbf{r}$ values as a function of the true values for the test set only, and produce excellent generalization of the regression model, with coefficients of determination \cite{Hastie_statistics_2009} $R^2\sim0.999$ and $R^2\sim0.998$ describing the statistical fit for $\Delta N$ and $\Delta S$, respectively. We do not show the equivalent plot for the training set, which also produces a near-perfect fit. In the context of polynomial regression, we find that a degree of $3$ is the best choice in terms of combining test set generalization quality and reasonable training efficiency for the model. Ultimately, the goal is to be able to perform the dynamics for synthetic initial states in latent space, and then to map back to physical phase space using the regression model at hand.

We note that we also build the inverse map defined by
\begin{equation} \label{eq:polreg_inverse_map}
   \mathbf{z}  = h^\text{pol-reg-3}_{\mathbf{r}\rightarrow\mathbf{z}}(\mathbf{r}),
\end{equation}
following the spirit of Eq.~\ref{eq:polreg_forward_map}. This does not involve literally inverting the map in Eq.~\ref{eq:polreg_forward_map}, but rather building a new polynomial regression model of third degree in the opposite direction, using the same truncated-SVD least-squares procedure described above. We use this map to go from desired physical initial states to their corresponding image representations, whereby the dynamics are subsequently performed by the digital simulator and then physical phase space trajectories are extracted using the forward map.

\section{Neural Ordinary Differential Equations}
\label{appendix:neural_ODE}

\begin{figure*}
\includegraphics[scale=0.37]{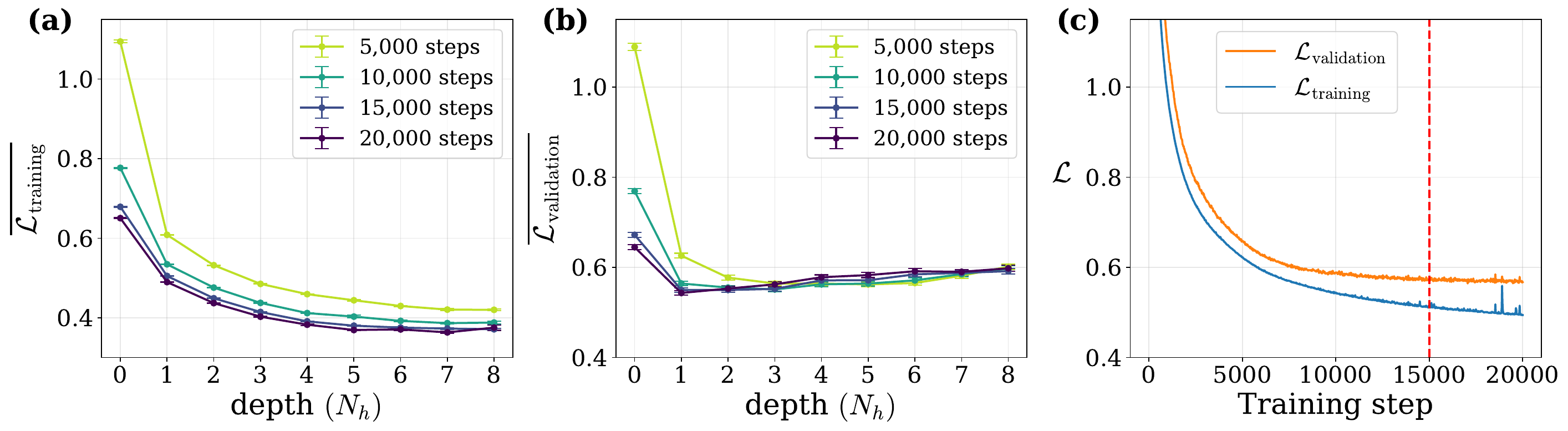}
\vspace{0pt}
\caption{\textbf{Neural ODE training and validation losses across network depths.} \textbf{(a)} Average training loss $\overline{\mathcal{L}_\text{training}}$ and \textbf{(b)} average validation loss $\overline{\mathcal{L}_\text{validation}}$ as a function of the MLP depth $N_h$, calculated across 50 random 70-10-20 train-validate-test splits of the experiments in the dataset. The losses are evaluated using a mini-batch stochastic optimization \cite{bottou2018_optimization_minibatching} protocol in which the subset $S$ in Eq.~\ref{eq:SSE_loss_function} is fixed to a size of $|S|=32$. The various colors reflect four different cutoff points in the optimization. After a long enough time, it is clear that a depth $N_h=1$ is sufficient to minimize the average validation loss of our model. In panel \textbf{(c)}, we showcase the training and validation losses associated with an MLP of depth $N_h=1$ as a function of training step for a single random split of the dataset, with the red dashed line indicating our chosen cutoff time for the final simulator as well as for the models used to test generalization performance in subsequent plots. For all results in this figure, the hidden layer width is fixed to $W_h=64$.}
\label{fig:loss_complexity_steps}
\end{figure*}

With the compression complete, we now have access to the lower dimensional trajectories $\{\mathbf{z}(t)\}$ for all experiments. We consider the neural ODE in Eq.~\ref{eq:neural_ode_general_form}, and label it clearly to emphasize that the solution is a prediction of the neural network:
\begin{align}
\label{eq:neural_ode_NN}
    \frac{\text{d}\mathbf{z}^\text{(NN)}(t)}{\text{d}t}&=f_\text{NN}\left(\mathbf{z}^\text{(NN)}(t), \mathrm{w};\boldsymbol{\theta}\right),\\ \label{eq:neural_ode_NN_initial_condition} \mathbf{z}^\text{(NN)}(t_0) &= \mathbf{z}(t_0).
\end{align}
Eq.~\ref{eq:neural_ode_NN_initial_condition} is our choice for the initial condition $-$ we fix the NN prediction for the initial latent state ($t=t_0$) to the latent representation of the measured initial experimental snapshot, $\mathbf{z}(t_0)$, for all experiments. Notice also that we model the dynamics to be Markovian: $f_{\text{NN}}$ does not depend explicitly on the current time $t$, in agreement with the experiment.

We choose to define $f_\text{NN}$ as a multi-layer perceptron (MLP) \cite{bishop2006pattern_mlp,goodfellow2016deep_mlp,rosenblatt1958perceptron_mlp,rumelhart1986learning_mlp,cybenko1989approximation_mlp,hornik1989multilayer_mlp} parameterized by the set of parameters $\{\boldsymbol{\theta}\}$. Our MLP consists of an input layer that takes all $N_\text{PCA}=15$ elements of the PCA-space vectors as inputs, along with the channel width $\mathrm{w}$ for the given experiment, a variable number of hidden layers $N_h$ to be determined shortly, and a final layer that outputs the gradients $\frac{\text{d}\mathbf{z}^\text{(NN)}(t)}{\text{d}t} \in \mathbb{R}^{N_\text{PCA}}$. In other words, 
\begin{align}
f_{\mathrm{NN}}:\mathbb{R}^{N_{\mathrm{PCA}}+1}\rightarrow\mathbb{R}^{N_{\mathrm{PCA}}},
\end{align}
while all hidden layers have a tunable width $W_h$. The function $f_\text{NN}$ transforms the inputs $(\mathrm{w},\mathbf{z})$ as follows:
\begin{equation} 
\begin{split}\label{eq:f_NN_overarching_transformation}
    y_j^{(1)} &= f_\text{act}\left(w^{(1)}_{j,0}\mathrm{\widetilde{w}}+\sum_{i=1}^{N_\text{PCA}}w^{(1)}_{j,i}\mathrm{z}_i+b_j^{(1)}\right),\forall j=1,2,...,W_h,\\
    y_j^{(2)}&= f_\text{act}\left(\sum_{i=1}^{W_h}w^{(2)}_{j,i}y^{(1)}_i+b_j^{(2)}\right), \forall j=1,2,...,W_h, \\
    \dots\\
    y_j^{(N_h)}&= f_\text{act}\left(\sum_{i=1}^{W_h}w^{(N_h)}_{j,i}y^{(N_h-1)}_i+b_j^{(N_h)}\right), \forall j=1,2,...,W_h,\\
    \frac{\text{d}\mathrm{z}^\text{(NN)}_j(t)}{\text{d}t}&=\sum_{i=1}^{W_h}w^{(N_h+1)}_{j,i}y^{(N_h)}_i+b_j^{(N_h+1)},\forall j=1,2,...,N_\text{PCA},
\end{split}
\end{equation}
where $f_\text{act}$ is the rectified linear unit (ReLU) activation function,
\begin{equation} \label{eq:relu_activation_function_definition}
    f_\text{act}(x) =
    \begin{cases}
    x, & x > 0,\\
    0, & x \leq 0,
    \end{cases}
\end{equation}
chosen for its simple nonlinear functional form, its favorable optimization properties, and its widespread use in deep learning \cite{nair2010rectified,goodfellow2016deep_mlp}. The parameters $\boldsymbol{\theta}\equiv\left(\{w_{j,i}^{(k)}\},\{b_j^{(k)}\}\right)$ are the trainable weights, while the width that is actually input into the network is the rescaled width $\widetilde{\mathrm{w}}\equiv \left(\mathrm{w}-\mathbb{E}[\mathrm{w}]\right)/\sigma_\mathrm{w}$, with $\mathbb{E}[\mathrm{w}]$ and $\sigma_\mathrm{w}$ defined over the set of widths occurring in the training set. The channel width is included as an input to satisfy our goal of having a simulator that takes the channel physics into account, which forms a control parameter that alters the dynamics. Setting $N_h=0$ generates a single-layer MLP with no hidden representation.
Hence, in accordance with Eq.~\ref{eq:f_NN_overarching_transformation}, this would produce a linear ODE.

\begin{figure*}
\includegraphics[scale=0.38]{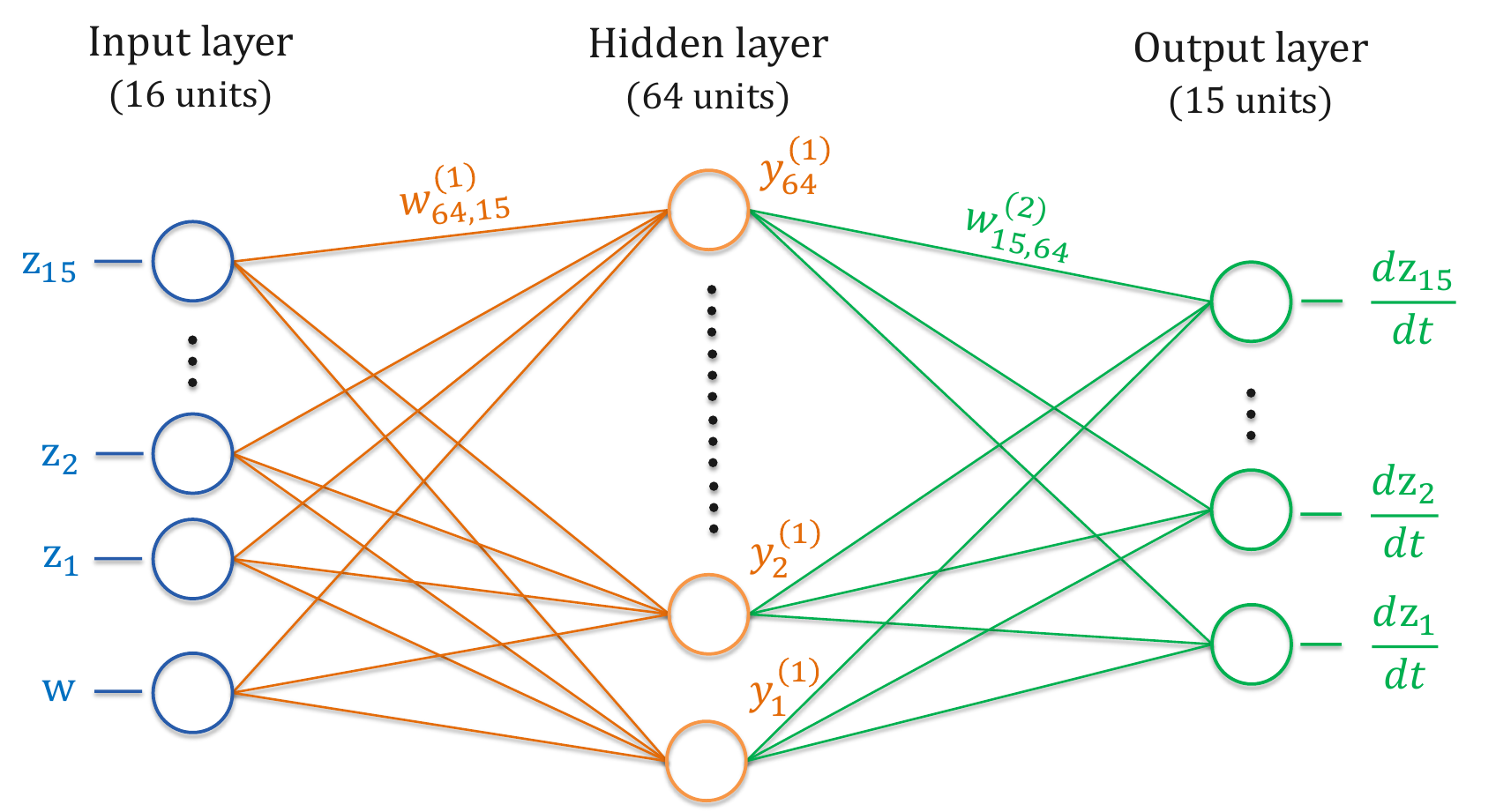}
\vspace{0pt}
\caption{\textbf{Architecture of the neural ODE's multilayer perceptron.} The diagram illustrates the network used in the final digital simulator, which consists of a single hidden layer of width $W_h=64$ and defines the right-hand side of Eqs.~\ref{eq:neural_ode_general_form} and~\ref{eq:neural_ode_NN}. Eq.~\ref{eq:f_NN_overarching_transformation} describes the forward propagation of the inputs through the various layers of the network, while a more detailed discussion of the model complexity is presented in Supplementary Section~\ref{appendix:neural_ODE}. We note that the width $\widetilde{\mathrm{w}}$ that is actually input into the network is rescaled, as per the discussion in Supplementary Section~\ref{appendix:neural_ODE}, but we choose to depict $\mathrm{w}$ as an input here for simplicity.}
\label{fig:FFNN}
\end{figure*}

To choose the complexity of our model (i.e. $N_h$), we calculate the average training and validation losses $\overline{\mathcal{L}_\text{training}}$ and $\overline{\mathcal{L}_\text{validation}}$ as per Eq.~\ref{eq:SSE_loss_function} as a function of network depth, for $N_h =0,1,...,8$. We do this as follows. First, we produce a random 80-20 train-test split of the dataset, and then we further randomly subdivide the training set into a training subset and a validation set, with the latter comprising 12.5\% of the original training set, or in other words 10\% of the full dataset. After fixing $W_h$ to a sufficiently large value $-$ we choose $W_h=64$ $-$ we select a depth $N_h$ and then optimize the loss on this training subset only, while simultaneously evaluating it on the validation set throughout training to test for generalizability of the neural ODE solution. At each value of $N_h$, we repeat this procedure for 50 random 70-10-20 train-validate-test splits, and then calculate the averages $\overline{\mathcal{L}_\text{training}}$ and $\overline{\mathcal{L}_\text{validation}}$ across those random splits, a technique known as Monte Carlo cross validation \cite{xu2001_Monte_Carlo_cross_validation,simon2007_Monte_Carlo_cross_validation}. We note that in this effort to tune the complexity, the compression building block never includes the validation set, with the PCA fit to the training subset only. Importantly, during the neural ODE optimization, we never actually evaluate $\mathcal{L}$ on the full training subset or validation set, but instead do so on random subsets $S\subset S_\text{training}$ and $S\subset S_\text{validation}$ of size $|S|=32$. This applies to all steps of the forward and backpropagation, including gradient evaluation and validation testing.

At each step in the optimization, we numerically integrate the neural ODE using the explicit Tsitouras 5(4) Runge- Kutta method \cite{tsitouras2011_Runge_Kutta}, with a time step $\mathrm{d}t=10^{-3}$ s. We train the model using the Adam optimizer \cite{kingma2015adam} and a learning rate of $10^{-3}$, with the parameters initialized using the standard Xavier-Glorot scheme \cite{glorot2010}. 

In Figs.~\ref{fig:loss_complexity_steps}(a) and (b), we respectively plot $\overline{\mathcal{L}_\text{training}}$ and $\overline{\mathcal{L}_\text{validation}}$ as a function of network depth, for four different cutoff points in the optimization. On average, the training loss continues to decrease with increasing depth, but the validation loss is clearly minimized at a finite depth. Specifically, for training times of 15,000 or 20,000 steps, the minimum occurs at $N_h=1$, indicating that after a long training time, a complexity of a single hidden layer is enough to produce the best generalization performance. The behavior at higher $N_h$ is characteristic of overfitting, whereby increasing model complexity improves training performance while degrading generalization \cite{goodfellow2016deep_mlp}. All in all, this evidence underpins our design choices for the MLP block of the final digital simulator, shown in Fig.~\ref{fig:FFNN}: it will have $N_h=1$ and $W_h=64$, and will be trained for 15,000 steps, a training time long enough to produce a minimum in the validation loss while avoiding overfitting associated with prolonged training. 

\section{Results}
\label{appendix:results_appendix}

\subsection{Generalization}
\label{subsec:results_generalization_appendix}

\begin{figure*}
\includegraphics[scale=0.43]{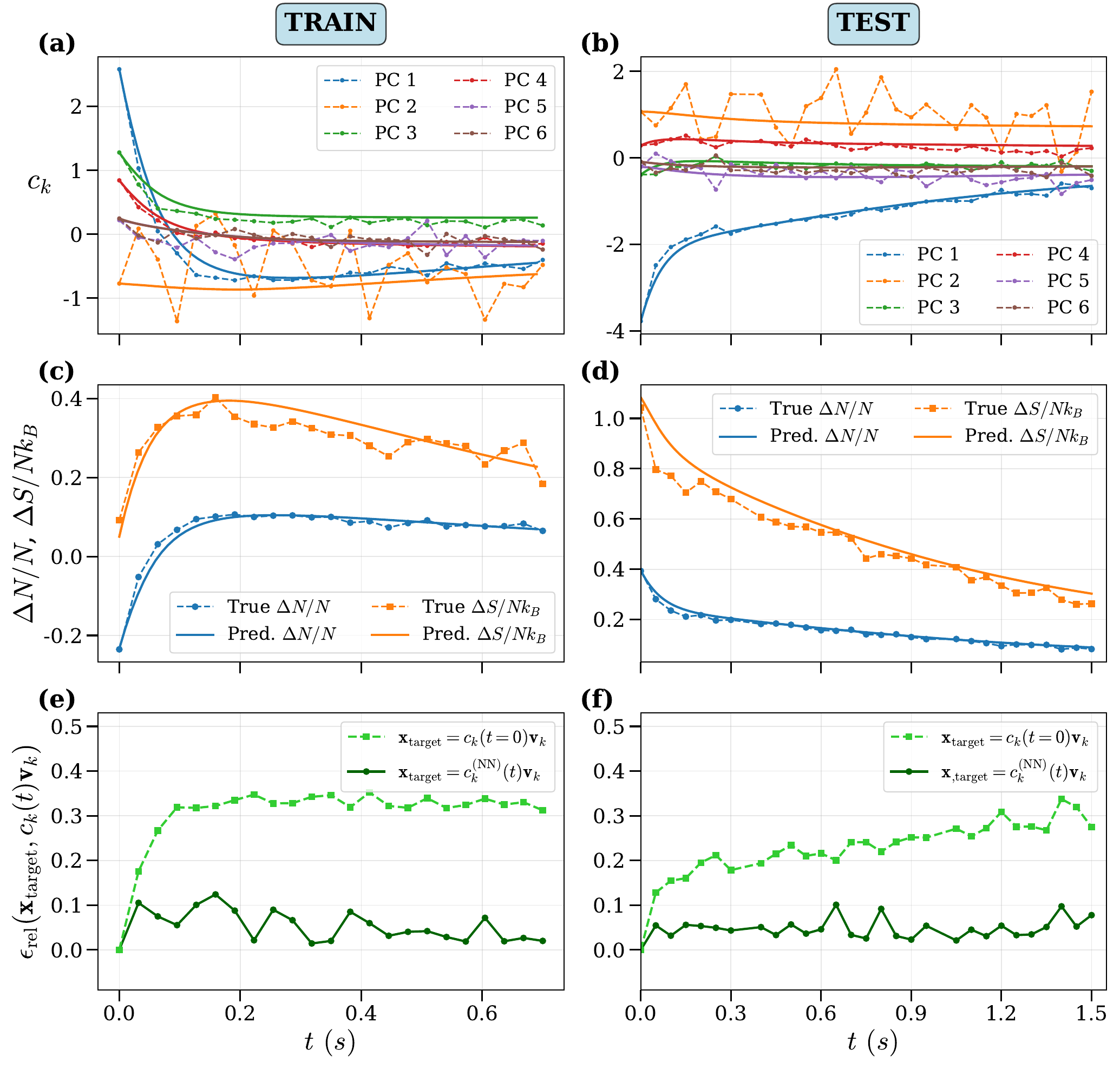}
\vspace{0pt}
\caption{\textbf{Neural ODE predictions of training and test experiment dynamics.} The figure compares the digital twin's predictions with
experimental data for one randomly chosen training set
experiment (left column) and one randomly chosen test
set experiment (right column). In panels \textbf{(a)} and \textbf{(b)}, the neural ODE fits (solid lines) to the true PCA-space dynamics (dashed lines and data points) $c_k(t)$ for $k=1,2,\dots,6$ are shown, while the mapping to observable phase space as per Eq.~\ref{eq:zNN_to_rNN_dynamics_map} is shown for the observable dynamics in panels \textbf{(c)} and \textbf{(d)}. Panels \textbf{(e)} and \textbf{(f)} showcase the time evolution of the normalized relative error of Eq.~\ref{eq:relative_error} between the true PCA-based reconstruction of the image dynamics $\boldsymbol{\mu}+\sum_{k=1}^{N_\text{PCA}} c_k (t) \mathbf{v}_k$ and two target PCA-based reconstructions: the initial state $\boldsymbol{\mu}+\sum_{k=1}^{N_\text{PCA}} c_k (t=0) \mathbf{v}_k$ and the predicted dynamics $\boldsymbol{\mu}+\sum_{k=1}^{N_\text{PCA}} c_k^\text{(NN)} (t) \mathbf{v}_k$. The former acts as a reference for the latter. We note that Einstein summation $\left(\sum_{k=1}^{N_\text{PCA}}\right)$ is assumed for all labels and legends in subplots \textbf{(e)} and \textbf{(f)}. For notational simplicity, when labeling PCA-reconstructed images in the legends, we have suppressed the additive mean image $\boldsymbol{\mu}$, which is understood to be included as defined in Eqs.~\ref{eq:image_reconstruction} and~\ref{eq:image_in_PCA_basis_after_discarding}. As discussed in Supplementary Section~\ref{subsec:results_generalization_appendix}, the results display the generalization power of our digital twin.}
\label{fig:PCA_train_test_NNfit_plot}
\end{figure*}

To test the generalization performance of our specially designed simulator, we revert to a single 80-20 random train-test split to train our neural ODE. Next, recalling our definition of $\mathbf{z}\equiv(c_1,c_2,\dots,c_{N_\text{PCA}})$ as per Eq.~\ref{eq:x_PCA_definition}, in Figs.~\ref{fig:PCA_train_test_NNfit_plot}(a) and (b), we respectively select a single randomly chosen experiment from both the training and test sets. For each, we plot the neural ODE predictions for the dynamics $c_k (t)$ of the first six principal components $\mathbf{v}_k$ (i.e. $k=1,2,\dots,6$), computed by forward-integrating the optimized form of Eq.~\ref{eq:neural_ode_NN} with $\mathrm{d}t=10^{-3}$ s, with the initial condition as laid out in Eq.~\ref{eq:neural_ode_NN_initial_condition}. We compare the predictions for $\{\mathbf{z}(t)\}$ to the latent-space-projected noisy experimental data. The neural ODE simulator appears to perform well. For the two experiments shown, it does a good job ``conserving'' $c_2$ throughout the dynamics $-$ recall that $c_2$ is strongly correlated with the global fermion number N as seen previously in Fig.~\ref{fig:PCAcomponents_correlations}(c) $-$ to a large extent mimicking the ideal operating conditions of an isolated system. Notice, however, that deviations between the experimental data and the simulated predictions are to be expected. For one, the initial state for our prediction comes from a noisy experimental snapshot. Secondly, later snapshots also contain experimental noise and are obtained through destructive measurements. Since each snapshot requires a separate transport run, the actual initial conditions of the runs measured at later times may differ from those of the run that produced the initial snapshot used for the predictions. Overall, the simulator generally produces a high-quality, low-error fit to most coefficient trajectories, and avoids overfitting to the component noise, validating our architectural choices for the model.

\begin{figure*}
\includegraphics[scale=0.43]{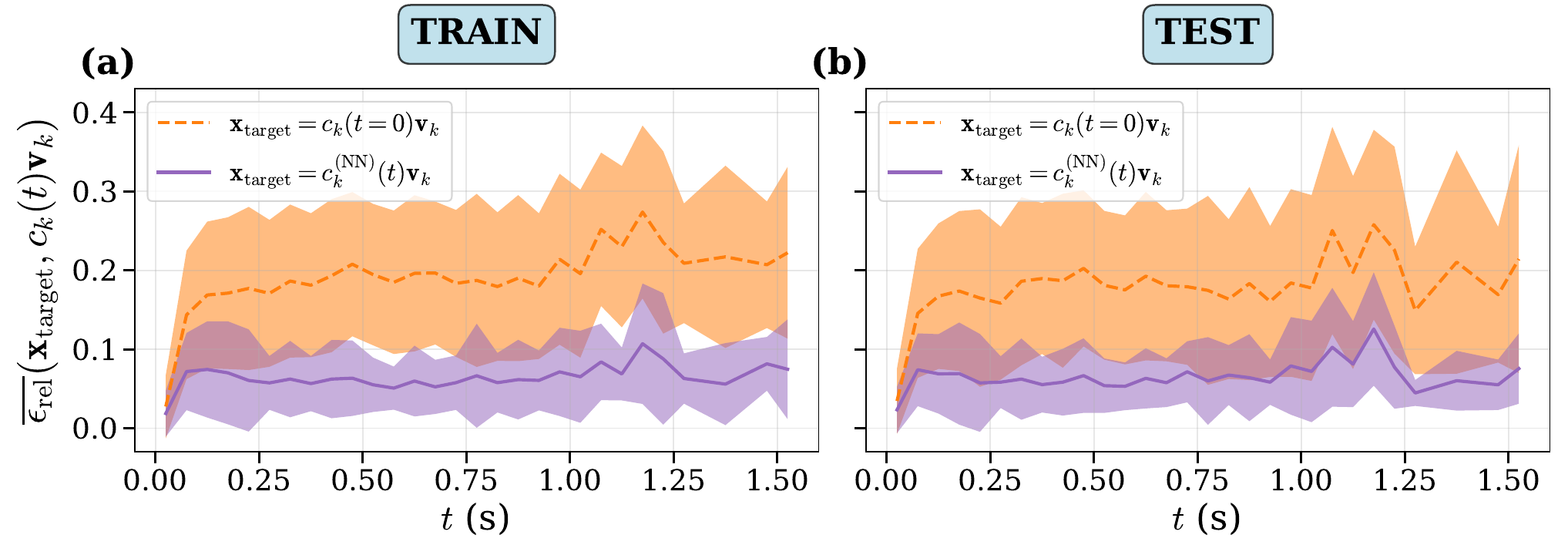}
\vspace{0pt}
\caption{\textbf{Neural ODE predictions outperform frozen-initial-state dynamics.} Dynamics of normalized relative error of Eq.~\ref{eq:relative_error} between the same chosen states as in Figs.~\ref{fig:PCA_train_test_NNfit_plot}\textbf{(e)} and \textbf{(f)} are shown, but this time averaged over the entire set of experiments in \textbf{(a)} the training set and \textbf{(b)} the test set. The results showcase the ability of our simulator to predict dynamics (purple solid curve) that show substantial improvement on the reference dynamics of a frozen initial state (orange dashed curve), including for the experiments in the test set. The corresponding shaded areas represent the error bars associated with one standard deviation. The averages and errors are computed by defining bins of width $0.05$ seconds and averaging over the predictions corresponding to all data points within each bin. Once again, Einstein summation $\left(\sum_{k=1}^{N_\text{PCA}}\right)$ is assumed for all labels and legends in both panels. As in Fig.~\ref{fig:PCA_train_test_NNfit_plot}, for notational simplicity, when labeling PCA-reconstructed images in the legends of both panels, we suppress the additive mean image $\boldsymbol{\mu}$, understood to be included as defined in Eqs.~\ref{eq:image_reconstruction} and~\ref{eq:image_in_PCA_basis_after_discarding}.}
\label{fig:PCA_train_test_NNfit_average_error_plot}
\end{figure*}

In Figs.~\ref{fig:PCA_train_test_NNfit_plot}(c) and (d), we respectively map the neural-ODE-predicted dynamics $\mathbf{z}^\text{(NN)}(t)$ of the experiments in panels (a) and (b) to their corresponding observable phase space dynamics $\mathbf{r}^\text{(NN)}(t)$ as per
\begin{equation} \label{eq:zNN_to_rNN_dynamics_map}
    \mathbf{r}^\text{(NN)}(t) = h^\text{pol-reg-3}_{\mathbf{z}\rightarrow\mathbf{r}}(\mathbf{z}^\text{(NN)}(t)),
\end{equation}
already introduced in Eq.~\ref{eq:polreg_forward_map}. We compare the predictions to the phase space dynamics as directly extracted from the ground truth images, and note the high-quality fit. Yet the noise-induced deviations discussed above are also reflected in this fit, motivating the view that perhaps, the best way to characterize a state here might be as a probability distribution $p(\mathbf{x})$, rather than simply a vector $\mathbf{x}$, an approach we consider further in Supplementary Section~\ref{subsec:generative_model_initial_states}. For the moment, our initial state deterministic approach performs strongly enough to simulate the desired transport dynamics and generalize well. This is emphasized by the results in Figs.~\ref{fig:PCA_train_test_NNfit_plot}(e) and (f), in which the time evolution of the relative error 
\begin{equation} \label{eq:relative_error}
    \epsilon_\text{rel}\left(\mathbf{x}_\text{target}(t),\mathbf{y}(t)\right) = \frac{\sum_p\big|\mathrm{x}_{\text{target},p}(t)-\mathrm{y}_p(t)\big|}{\sum_p \mathrm{y}_p(t)}
\end{equation}
between the true PCA-based reconstruction of the experiments in panels (a) and (b), $\mathbf{y}(t)\equiv\boldsymbol{\mu}+\mathbf{V'}\left(\mathbf{V'}\right)^\mathrm{T} (\mathbf{x}(t)-\boldsymbol{\mu})=\boldsymbol{\mu}+\sum_{k=1}^{N_\text{PCA}} c_k(t) \mathbf{v}_k$ (depicted as $c_k(t) \mathbf{v}_k$ in the figure with Einstein summation assumed and the additive mean suppressed for notational simplicity), and two target states is depicted. For the first target state, we choose the true PCA-based reconstruction of the initial state $\mathbf{x}_\text{target}(t)=\boldsymbol{\mu}+\sum_{k=1}^{N_\text{PCA}}c_k (t=0)\mathbf{v}_k$, while we choose the second target state to be the neural ODE prediction for the PCA-based reconstruction $\mathbf{x}_\text{target}(t)=\boldsymbol{\mu}+\sum_{k=1}^{N_\text{PCA}}c_k^\text{(NN)} (t)\mathbf{v}_k$. The point of the former is to act as reference dynamics for the latter, to emphasize how strongly our simulator performs in predicting correct dynamics compared to a scenario in which the time evolution is frozen at the initial state. In Fig.~\ref{fig:PCA_train_test_NNfit_average_error_plot}, we repeat the relative error dynamics calculation of Figs.~\ref{fig:PCA_train_test_NNfit_plot}(e) and (f), but this time averaged over all experiments in the training and test sets. The results showcase the high-quality generalization performance of our digital simulator. We note that in the case of an experiment with a very narrow channel restricting transport, forecasting a time evolution that remains frozen at the initial state is not a bad prediction in itself, an effect reflected in the occasional overlap of the shaded areas (error bars) in Fig.~\ref{fig:PCA_train_test_NNfit_average_error_plot}.

\begin{figure*}
\includegraphics[scale=0.58]{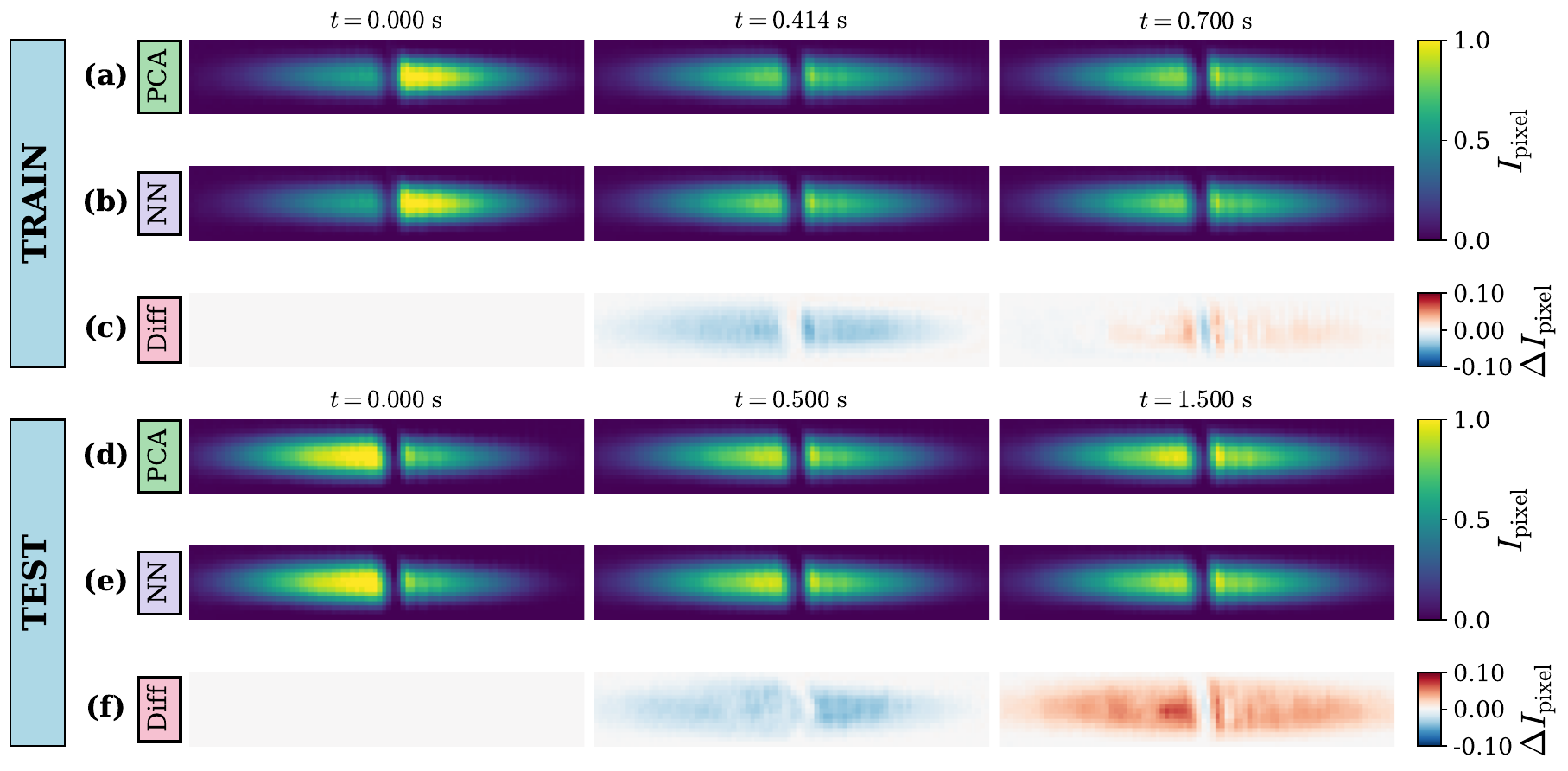}
\vspace{0pt}
\caption{\textbf{Comparison of experimental images and neural ODE predictions.} The figure shows the PCA-based reconstruction $\boldsymbol{\mu}+\mathbf{V'}\left(\mathbf{V'}\right)^\mathrm{T} (\mathbf{x}(t)-\boldsymbol{\mu}) = \boldsymbol{\mu}+ \sum_{k=1}^{N_\text{PCA}} c_k\mathbf{v}_k$ of \textbf{(a)} the training set experiment of Fig.~\ref{fig:PCA_train_test_NNfit_plot}(a) and \textbf{(d)} the test set experiment of Fig.~\ref{fig:PCA_train_test_NNfit_plot}(b). The corresponding neural ODE predictions $\boldsymbol{\mu}+\sum_{k=1}^{N_\text{PCA}} c_k^\text{(NN)}(t)\mathbf{v}_k$ for those reconstructions are shown in panels \textbf{(b)} and \textbf{(e)}, and the pixel intensity difference vectors $\Delta \boldsymbol{I}_\text{pixel}$ between the true and predicted reconstructions are shown in panels \textbf{(c)} and \textbf{(f)}. As described in Supplementary Section~\ref{subsec:results_generalization_appendix}, the fluctuation of the sign of $\{\Delta I_\text{pixel}\}$ between the intermediate and final times is indicative of the observed fluctuations in global particle number from one time point to the next, caused by the need to conduct a separate transport run to collect each individual data point.}
\label{fig:PCA_train_test_NNfit_images}
\end{figure*}

Next, we focus on further visualizing the results of Fig.~\ref{fig:PCA_train_test_NNfit_plot}. In Figs.~\ref{fig:PCA_train_test_NNfit_images}(a) and (b), the image dynamics corresponding to the true PCA-space reconstruction of the training set experiment in Fig.~\ref{fig:PCA_train_test_NNfit_plot}(a) as well as the NN prediction for the reconstruction $\boldsymbol{\mu}+\sum_{k=1}^{N_\text{PCA}} c_k^\text{(NN)}(t)\mathbf{v}_k$ are respectively shown, alongside their difference $\Delta \boldsymbol{I}_\text{pixel}$ in Fig.~\ref{fig:PCA_train_test_NNfit_images}(c). The equivalent images describing the dynamics of the test set experiment of  Fig.~\ref{fig:PCA_train_test_NNfit_plot}(b) are shown in Figs.~\ref{fig:PCA_train_test_NNfit_images}(d), (e) and (f). The pixel intensity differences $\{\Delta I_\text{pixel}\}$ are interesting here for one key reason. For both experiments, the intermediate time images show exclusively negative intensity differences in the areas that matter, while the final time images show almost entirely positive differences, which reflects the noisy fluctuations of the true $c_2$ values and thus the global fermion number $N$ from one time to the next, as observed in the results of Figs.~\ref{fig:PCA_train_test_NNfit_plot}(a) and (b). This is yet another demonstration of the flicker in pixel intensity previously discussed in Supplementary Section~\ref{subsec:PCA_compression}. 

\begin{figure*}
\includegraphics[scale=0.68]{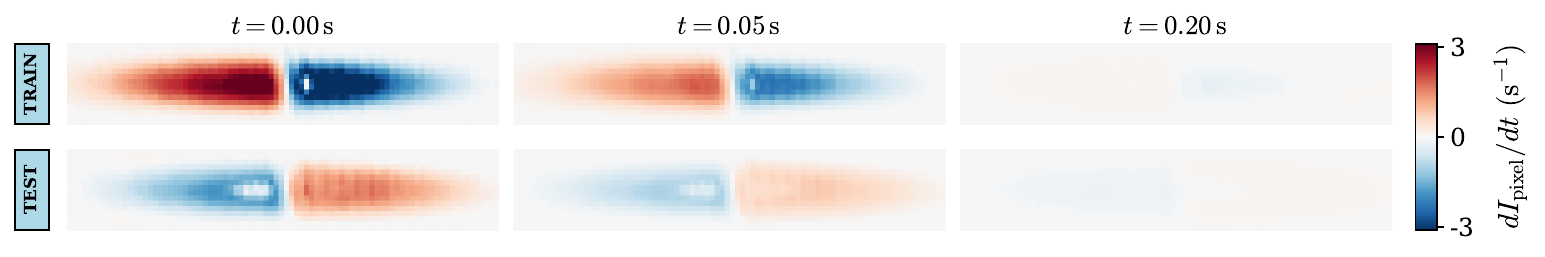}
\vspace{0pt}
\caption{\textbf{Image-space velocities predicted by the digital twin.} The predicted image gradients $\mathrm{d}\mathbf{x}^\text{(NN)}/\mathrm{d}t$ are shown for the training (top) and test (bottom) experiments considered in Fig.~\ref{fig:PCA_train_test_NNfit_images}, evaluated at different evolution times. Red (blue) indicates increasing (decreasing) pixel intensity, with the magnitude of the gradients decreasing over time.}
\label{fig:velocities}
\end{figure*}

We can also directly visualize the image-space dynamics learned by the neural ODE. In Fig.~\ref{fig:velocities}, we show the predicted image gradients $\mathrm{d}\mathbf{x}^\text{(NN)}/\mathrm{d}t$ for the same training and test experiments considered in Fig.~\ref{fig:PCA_train_test_NNfit_images}, but at different times to enhance visibility. These are obtained by applying the chain rule to the neural ODE predictions in PCA space, $\mathrm{d}\mathbf{x}^\text{(NN)}/\mathrm{d}t = (\mathrm{d}\mathbf{x}/\mathrm{d}\mathbf{z})(\mathrm{d}\mathbf{z}^\text{(NN)}/\mathrm{d}t)$, where the Jacobian $\mathrm{d}\mathbf{x}/\mathrm{d}\mathbf{z}$ is given directly by the inverse PCA transformation. The resulting images reveal the spatial structure of the predicted intensity changes, as well as their rapid decrease in magnitude over time.

\begin{figure*}
\includegraphics[scale=0.41]{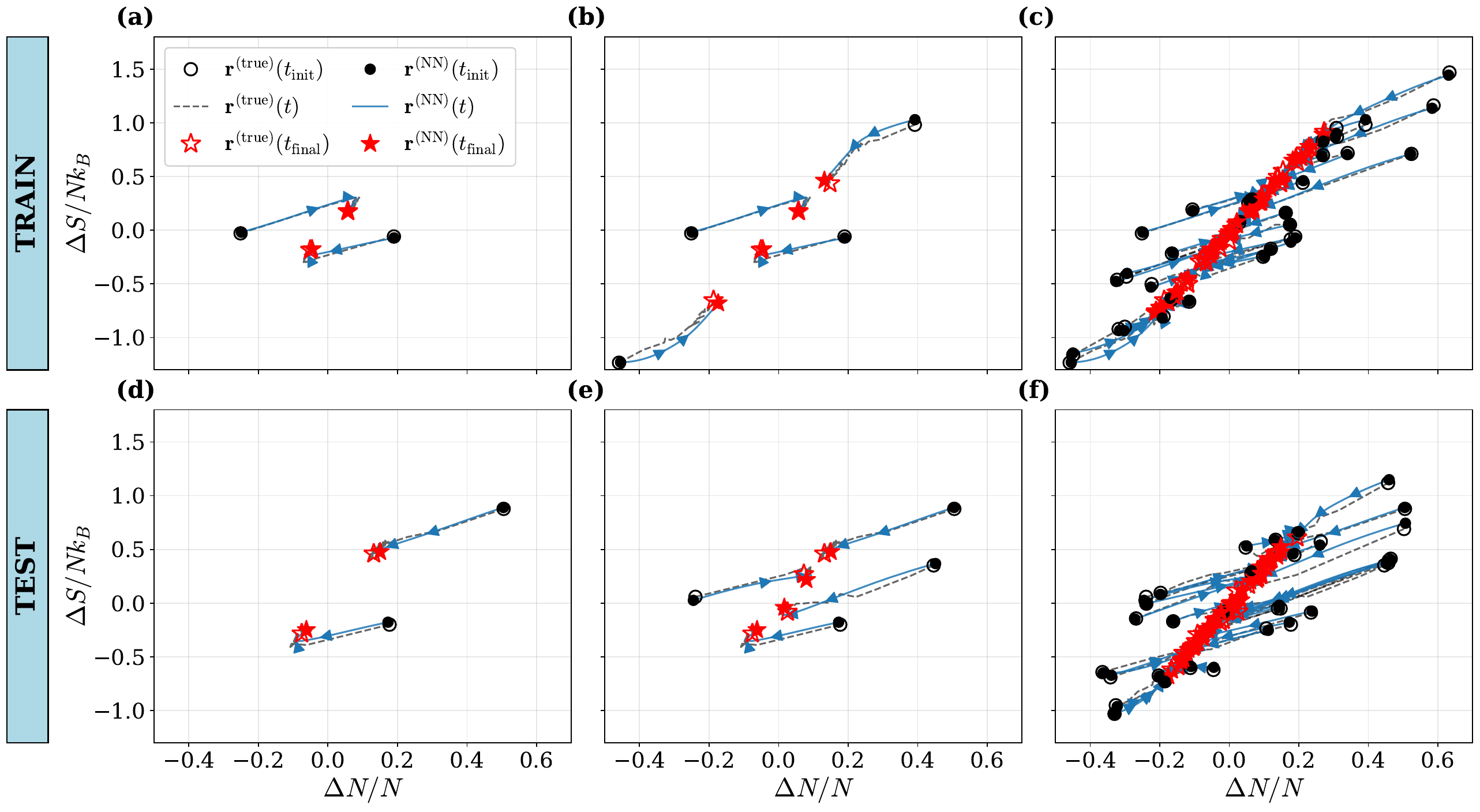}
\vspace{0pt}
\caption{\textbf{Generalization of the digital twin to unseen transport experiments.} Shown are predictions $\{\mathbf{r}^\text{(NN)}(t)\}$ of our digital simulator for the phase space experimental trajectories $\{\mathbf{r}(t)\}$ of $\textbf{(a)}$ 2, $\textbf{(b)}$ 4  and $\textbf{(c)}$ 32 randomly chosen experiments from the training set, with panel $\textbf{(b)}$ containing the curves of panel $\textbf{(a)}$ and an additional pair of experiments, and $\textbf{(c)}$ containing the curves of panel $\textbf{(b)}$ and an additional 28 experiments. This gradual progression is done to ease the reader into the plot and allow forensic examination of one curve at a time. Panels $\textbf{(d)}$, $\textbf{(e)}$ and $\textbf{(f)}$ are the analogous plots for the test set, with 32 unique experiments shown in $\textbf{(f)}$. The initial states are indicated by circles (open and filled for true and corresponding predicted trajectories respectively), the dynamics are indicated by lines (dashed black for the true dynamics, and solid blue with blue arrows for the neural ODE predictions) and the final states by stars (open and filled, for true and NN-predicted respectively). No width information is shown yet, but the digital simulator clearly learns if and when to bend curves and to what extent to do so. The red stars form a line of non-equilibrium steady states, as discussed in Supplementary Section~\ref{subsec:results_generalization_appendix}. The time evolution for all experiments is in the range $t_\text{final}\sim 0.7$--$1.5$ s with most total times going to $1.0$ s or beyond. In general, $t_\text{init}=0$ for most experiments, but we have a very small number of experiments in the full dataset with $t=0$ data missing, and those start at some $t_\text{init}$ close to but not quite zero. We note that our use of the superscript for the true curves $\mathbf{r}^\text{(true)}(t)$ in the legend, in contrast to how we have been referring to these trajectories in the article (i.e. $\mathbf{r}(t)$), is done to visually emphasize the difference between the results of the analog and digital simulators.}
\label{fig:phase_diagrams_train_test}
\end{figure*}

\begin{figure*}
\includegraphics[scale=0.52]{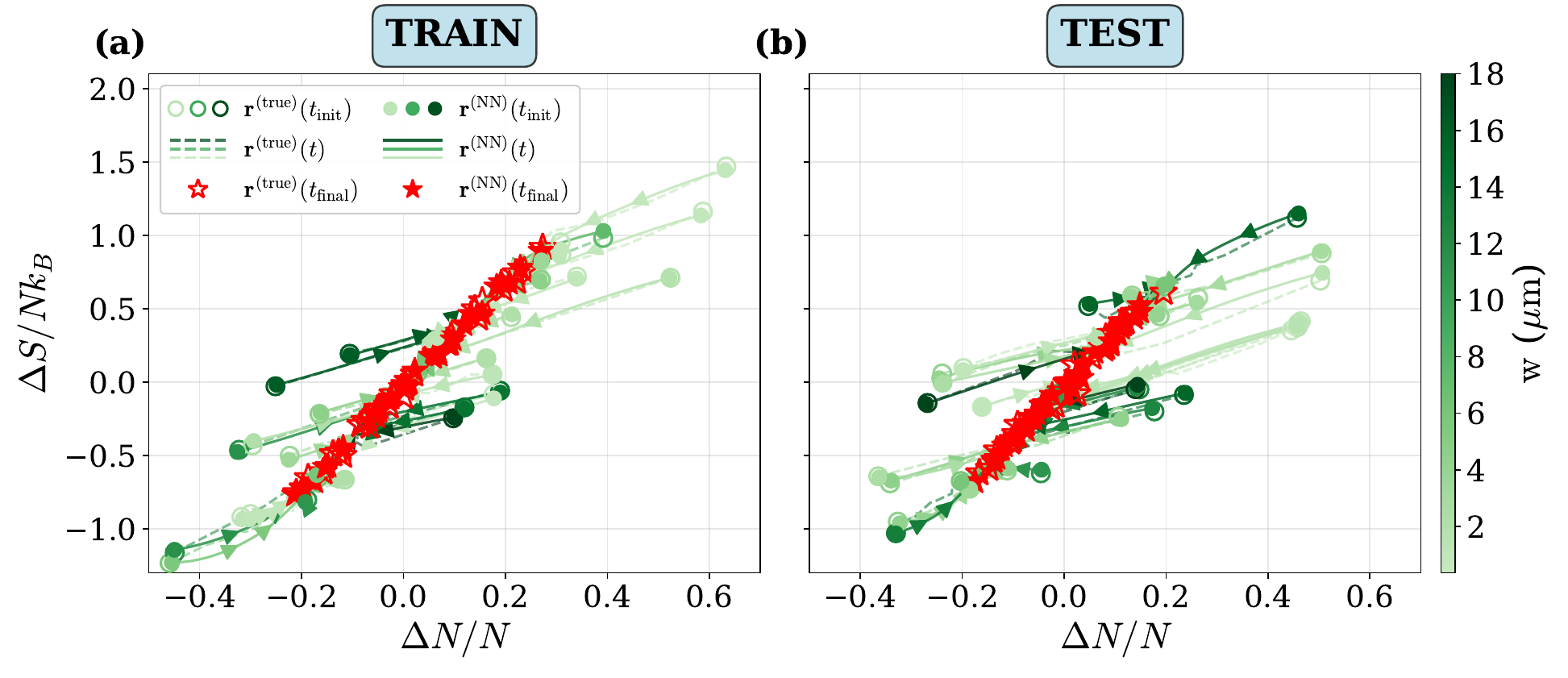}
\vspace{0pt}
\caption{\textbf{Predicted transport dynamics across varying channel widths.} The phase space trajectories from Figs.~\ref{fig:phase_diagrams_train_test}(c) and (f)
are reproduced here, with channel width represented
by a continuous colormap. Clearly, the digital simulator generalizes well to experiments with varying channel widths.}
\label{fig:phase_diagrams_train_test_with_width}
\end{figure*}

The single experiment results for $\mathbf{r}^\text{(NN)}(t)$ of Fig.~\ref{fig:PCA_train_test_NNfit_plot}(c) and \textbf{(d)} bode well for our simulator, so next, we zoom out and present results for the predicted dynamics of a larger number of experiments concurrently in full $\left(\Delta N/N, \Delta S/Nk_B\right)$ observable phase space. We start by showcasing the true and predicted dynamics for two training set experiments and two test set experiments in Figs.~\ref{fig:phase_diagrams_train_test}(a) and (d) respectively. From these first curves, it is already clear that the simulator learns if and when the trajectories bend back toward the origin, as well as how far they might go towards full thermodynamic equilibrium. For both train and test, we add the next two experiments in the middle panels (b) and (e), for a total of four per set. Finally, in panels (c) and (f), we add an additional 28 randomly chosen experiments each, for a total of 32 train and 32 test experimental curves. We choose to introduce experiments gradually to allow the reader to examine individual curves in detail before the relative information dump of the right-most panels.

In actuality the extent to which the dynamics reverse direction in the allotted long time evolution of our experiments ($t \sim 0.7$--$1.5$ s) is dependent on the channel width, which serves to control the transport physics. Initially, we choose to keep the information in Fig.~\ref{fig:phase_diagrams_train_test} width-agnostic, to emphasize pure fit in state space first. Instead, we consider width in Fig.~\ref{fig:phase_diagrams_train_test_with_width}, where we reproduce Figs.~\ref{fig:phase_diagrams_train_test}(c) and (f) but with channel width taken into account for each experiment in the form of a continuous colormap. Overall, the results from Figs.~\ref{fig:phase_diagrams_train_test} and~\ref{fig:phase_diagrams_train_test_with_width} once again confirm the generalization power of our simulator. The final states after long-time dynamics are the open and filled red stars, and together they form a line of non-equilibrium steady states which cuts through the origin and matches the prediction of the phenomenological model proposed in \cite{fabritius_mohan_entropy_2024}.

\subsection{Synthetic Experiments}
\label{subsec:results_synthetic_experiments_appendix}

\subsubsection{Initial State Modeling: the Deterministic Approach}
\label{subsubsec:results_synthetic_experiments_init_state_appendix}

To better understand the non-equilibrium steady states discussed above and probe the channel physics in greater detail, we seek to perform a series of systematically designed, long-time synthetic experiments, all starting from the same target initial states, but with gradually varying widths. We ask to what extent and how well the digital twin learns the physics of varying width, restricting flow and producing longer-lasting non-equilibrium steady states at lower widths and allowing flow towards full thermodynamic equilibrium at larger widths. For this task, we must design a method for initial state generation in the latent space in which the digital simulator lives and in which it produces dynamics.

\begin{figure*}
\includegraphics[scale=0.50]{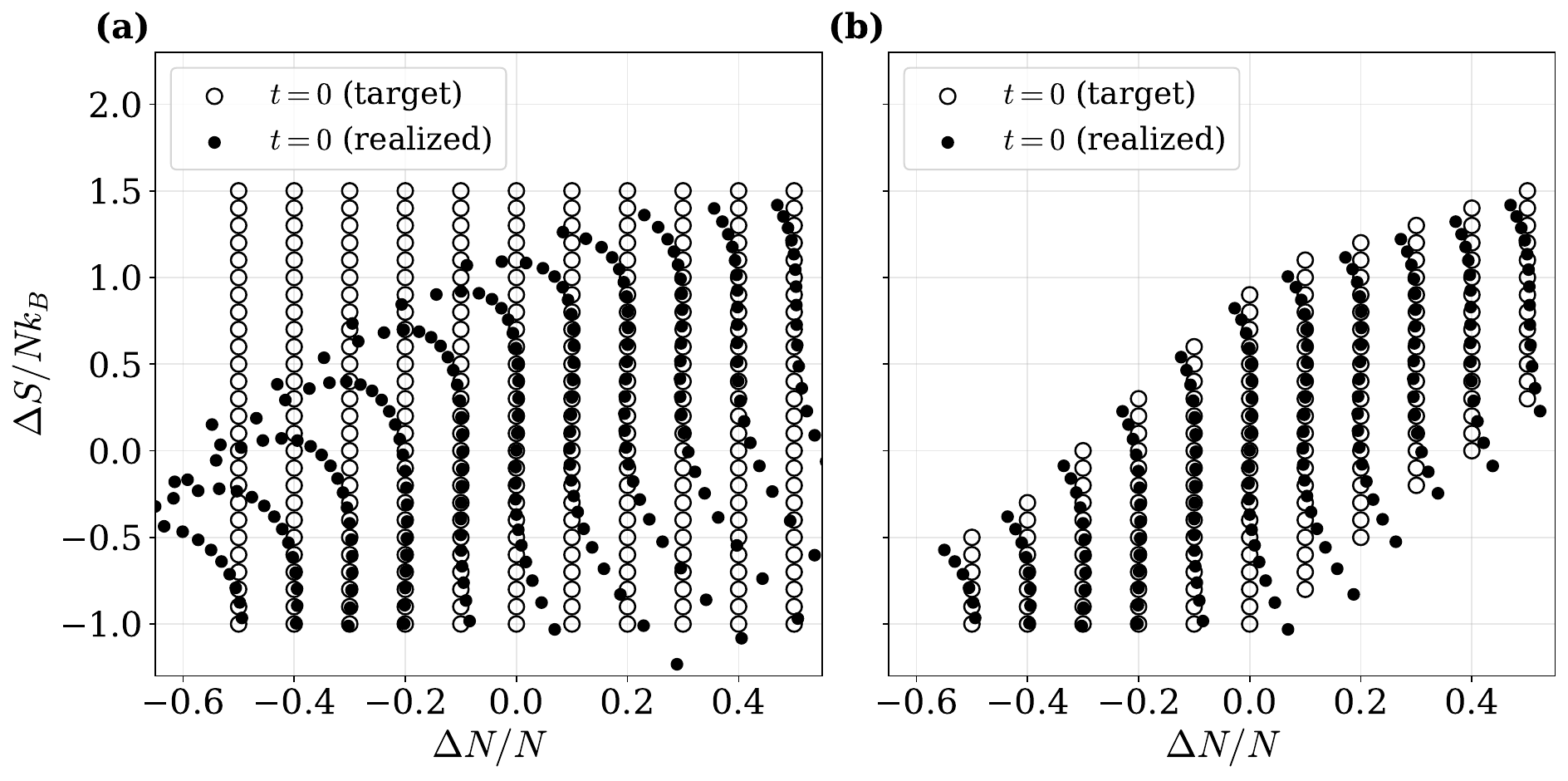}
\vspace{0pt}
\caption{\textbf{Consistency of target and realized initial states.} \textbf{(a)} Candidate target observable phase space vectors for the initial states $\{\mathbf{r}_\text{target}(t=0)\}$ plotted against the vectors realized by successive application of the inverse and forward polynomial regression maps as per Eq.~\ref{eq:forward_inverse_map_successive_application}. In general, $h^\text{pol-reg-3}_{\mathbf{z}\rightarrow\mathbf{r}} \circ h^\text{pol-reg-3}_{\mathbf{r}\rightarrow\mathbf{z}} \neq \operatorname{id}_{\mathbb{R}^{2}}$, but in the region where we have the most data available, we expect $h^\text{pol-reg-3}_{\mathbf{z}\rightarrow\mathbf{r}} \circ h^\text{pol-reg-3}_{\mathbf{r}\rightarrow\mathbf{z}} \approx \operatorname{id}_{\mathbb{R}^{2}}$, and this is what we observe. \textbf{(b)} Depiction of all $\left(\mathbf{r}_\text{target},\mathbf{r}_\text{realized}\right)$ pairs from (a) that satisfy $|\mathbf{r}_\text{target} - \mathbf{r}_\text{realized}| \leq 0.1$.}
\label{fig:target_realized_initial_states_polynomial_regression}
\end{figure*}

The first method we propose goes as follows. As seen in Fig.~\ref{fig:target_realized_initial_states_polynomial_regression}(a), we start by selecting a large number of target initial states $\{\mathbf{r}_\text{target}(t_0)\}$ on a regular phase space grid defined by
\begin{equation} \label{eq:phase_space_grid_for_synthetic_experiments}
\begin{split}
    \Delta N / N & \in[-0.5,0.5] \\
    \Delta S / Nk_B &\in[-1.0,1.5]
\end{split}  
\end{equation}
We use the inverse polynomial regression map of Eq.~\ref{eq:polreg_inverse_map} to map these states to latent space as per
\begin{equation} \label{eq:polreg_inverse_map_initial_states}
   \bigg\{\mathbf{z}(t_0)  = h^\text{pol-reg-3}_{\mathbf{r}\rightarrow\mathbf{z}}\big(\mathbf{r}_\text{target}(t_0)\big)\bigg\},
\end{equation}
Since the forward and inverse maps $h^\text{pol-reg-3}_{\mathbf{z}\rightarrow\mathbf{r}}$ and $h^\text{pol-reg-3}_{\mathbf{r}\rightarrow\mathbf{z}}$ are not, in general, exact inverses of one another, their composition does not generally reduce to the identity map. In particular,
\begin{equation}
    h^\text{pol-reg-3}_{\mathbf{z}\rightarrow\mathbf{r}} \circ h^\text{pol-reg-3}_{\mathbf{r}\rightarrow\mathbf{z}} \neq \operatorname{id}_{\mathbb{R}^{2}}. \nonumber
\end{equation}
In the regions of phase space where we have the most data, however, we expect $h^\text{pol-reg-3}_{\mathbf{z}\rightarrow\mathbf{r}} \circ h^\text{pol-reg-3}_{\mathbf{r}\rightarrow\mathbf{z}} \approx \operatorname{id}_{\mathbb{R}^{2}}$. We test this explicitly in Fig.~\ref{fig:target_realized_initial_states_polynomial_regression}(a). First, we plot the grid of $\mathbf{r}_\text{target}$ vectors, and then we calculate and plot the corresponding $\mathbf{r}_\text{realized}$ vectors as per
\begin{equation} \label{eq:forward_inverse_map_successive_application}
    \bigg\{\mathbf{r}_\text{realized}(t_0) = h^{\text{pol-reg-3}}_{\mathbf{z}\rightarrow\mathbf{r}}
\bigg(h^{\text{pol-reg-3}}_{\mathbf{r}\rightarrow\mathbf{z}} \big(\mathbf{r}_\text{target}(t_0)\big)
\bigg)\bigg\}.
\end{equation}
We notice very close overlap between target and realized states in a central, diagonal region, and poor overlap beyond it. In Fig.~\ref{fig:target_realized_initial_states_polynomial_regression}(b), we attempt to distinguish between these pseudo-regions, keeping only those $\left(\mathbf{r}_\text{target},\mathbf{r}_\text{realized}\right)$ pairs from our grid that satisfy
\begin{equation} \label{eq:target_realized_initial_state_distance_criterion}
    |\mathbf{r}_\text{target} - \mathbf{r}_\text{realized}| \leq 0.1.
\end{equation}
This is the region from which we sample initial states for the set of 500 synthetic experiments in Fig.~\ref{fig:synthetic_experiments_nExp500} in the main text, the details of which we elucidate in what follows in Section~\ref{subsubsec:results_synthetic_experiments_plots_appendix}. It matches what we observe in Fig.~\ref{fig:phase_diagram_all_exp}, where the full dataset of trajectories, plotted simultaneously, appears to occupy a similar space. We also use Eq.~\ref{eq:target_realized_initial_state_distance_criterion} to inform our choice of target initial states for the systematic experiments that test the simulator's understanding of the effect of varying the channel width, to be presented in the next section.

Of course, if we were instead using linear regression, we could construct an exact right inverse of the forward map, provided that the latter has full row rank. The problem, with a linear map, however, as compared to its polynomial counterpart, is that it is more likely to make erroneous predictions in phase space once the latent space dynamics are produced. In the end, this is the reason we select polynomial regression ahead of the linear option.

More importantly, there is the added complication that the actual physical map between the observables and latent-space vectors is itself not one-to-one. For example, a given $\mathbf{r}=(\Delta N / N, \Delta S / Nk_B)$ vector can have a number of different image representations by virtue of simply changing the global fermion number $N$, not to mention the random pixel-to-pixel noise that can distinguish a set of images while preserving the global imbalance variables. Nevertheless, within the region of phase space where the experimental data are most densely sampled, we expect the inverse regression map to produce latent vectors consistent with the experimentally observed states, allowing us to initialize physically meaningful synthetic experiments. The approach laid out in this section, however, remains entirely deterministic, given that it associates only a single latent representation with each target observable vector. In Supplementary Section~\ref{subsec:generative_model_initial_states}, we explore an alternative approach to initial state generation, based on conditional generative modeling, which allows us to sample different experimental snapshots corresponding to the same observables.

\subsubsection{Experiments}
\label{subsubsec:results_synthetic_experiments_plots_appendix}

\begin{figure*}
\includegraphics[scale=0.49]{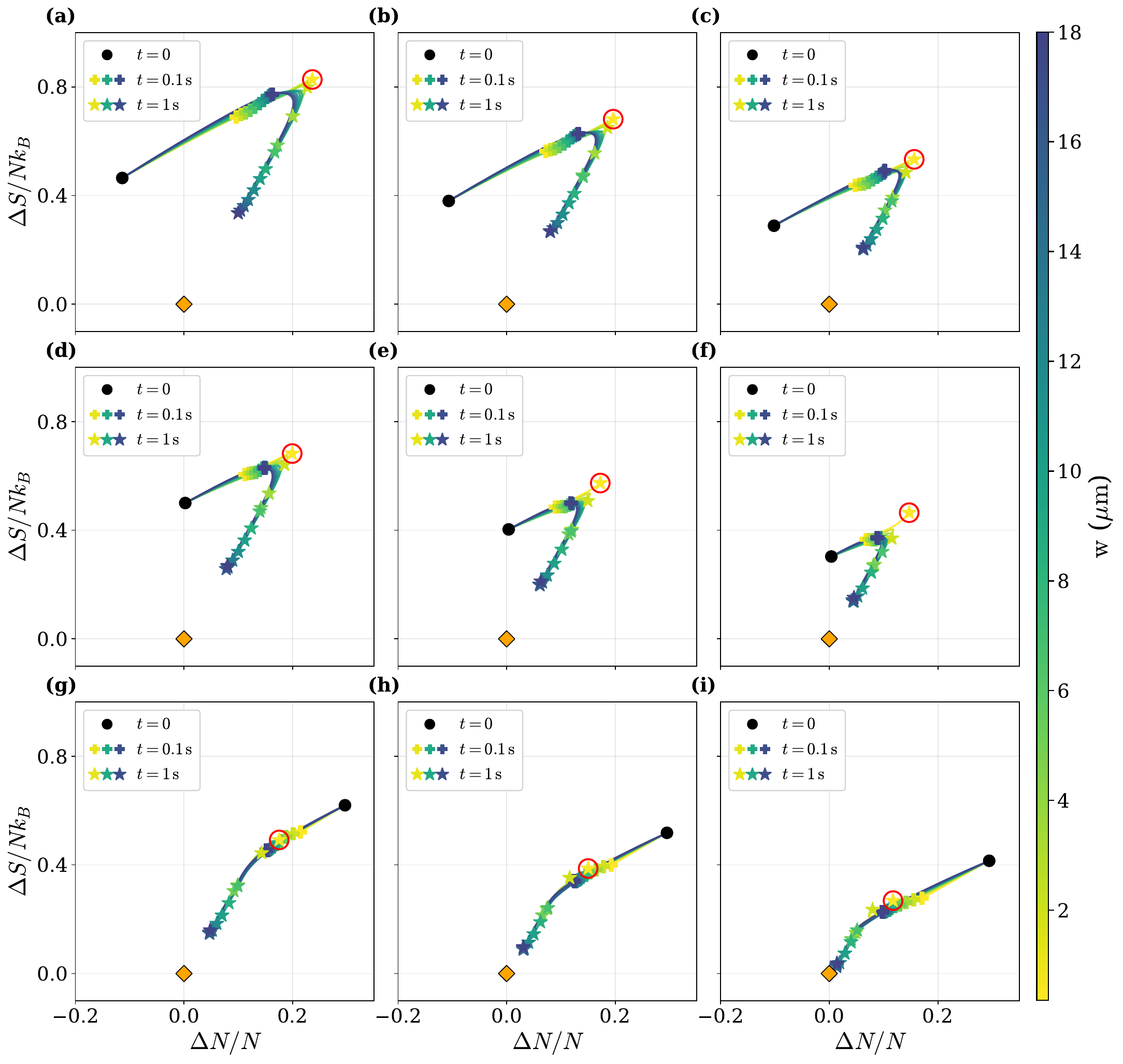}
\vspace{0pt}
\caption{\textbf{Systematic exploration of channel-width-dependent transport.} In each panel, a target initial state $\mathbf{r}_\text{target}(t=0)$ is selected, and
12 synthetic experiments of one-second duration are conducted with channel widths varying progressively from $\mathrm{w}_\text{min}=0.36\,\mu\mathrm{m}$ to $\mathrm{w}_\text{max}=18\,\mu\mathrm{m}$, following the procedure described in Supplementary Section~\ref{subsubsec:results_synthetic_experiments_plots_appendix}. In the top row, the target initial states $\{\mathbf{r}_\text{target}(t=0)\}$ have $\Delta N / N =-0.1$ and  $\Delta S/Nk_B= \textbf{(a)} \text{ }0.5$, \textbf{(b)} $0.4$ and \textbf{(c)} $0.3$. The middle row (panels \textbf{(d)}, \textbf{(e)} and \textbf{(f)}) examines the same entropic imbalances at $\Delta N / N = 0.0$. The bottom row sees $\Delta N / N$ set to $0.3$ while $\Delta S/Nk_B=\textbf{(g)} \text{ }0.6$, \textbf{(h)} $0.5$ and \textbf{(i)} $0.4$. For each experiment, the state at an intermediate time of $0.1$ s is highlighted with a plus symbol for effect, while the final state is depicted as a star. The orange diamond at the origin highlights the position of the fully equilibrated state, while the open red circle underlines the non-equilibrium steady state produced by the time evolution that corresponds to the $\mathrm{w}=\mathrm{w}_\text{min}$ experiment. The realized initial state $\mathbf{r}_\text{realized}(t=0)$ is indicated by the filled black circle. Based on the results, it is clear that the digital twin has learned that particle and entropy transport depend strongly on the channel width.}
\label{fig:synthetic_experiments_3x3}
\end{figure*}

In the context of the deterministic paradigm, we can now explain the mechanics of Fig.~\ref{fig:synthetic_experiments_nExp500} in further detail. We start by sampling random target initial states from a uniform distribution spanning the grid of Eq.~\ref{eq:phase_space_grid_for_synthetic_experiments}, as per
\begin{equation} \label{eq:sampling_rtarget_uniform_dist}
    \mathbf{r}_\text{target}(t_0)= \left(\Delta N/N, \Delta S/Nk_B\right)_\text{target} \sim \mathcal{U}\big([-0.5,0.5] \times [-1.0,1.5]\big).
\end{equation}
Next, we compute the corresponding realized vectors $\{\mathbf{r}_\text{realized}\}$, and we check if the sampled states satisfy Eq.~\ref{eq:target_realized_initial_state_distance_criterion}. Those that do are then added to the pool of randomly chosen target initial states from which synthetic experiments will be performed. We repeat this process until we have 500 accepted states in our pool, to which we assign a random width $\mathrm{w}$ sampled uniformly from $\mathcal{U}\big([0.36\text{ }\mu \mathrm{m},18\,\mu \mathrm{m}]\big)$. From there, we map those states to latent space using Eq.~\ref{eq:polreg_inverse_map_initial_states}, and forward integrate our optimized neural ODE to a time $t=1$ s as per the prescription of Supplementary Section~\ref{appendix:neural_ODE} to yield the set $\{\mathbf{z}^\text{(NN)}_\text{realized}(t)\}$. Finally, we return to phase space dynamics using the forward map in Eq.~\ref{eq:zNN_to_rNN_dynamics_map}, generating the full set of $\{\mathbf{r}^\text{(NN)}_\text{realized}(t)\}$ for our chosen, synthetic initial states.

Next, we focus on the channel width. Extending the analysis of Fig.~\ref{fig:varying_width_main_body}, in Fig.~\ref{fig:synthetic_experiments_3x3} we showcase the results of synthetic experiments performed systematically as follows. Each panel depicts 12 separate synthetic experiments starting from the same exact target initial state but with gradually varying widths between $\mathrm{w}_\text{min}=0.36\, \mu \mathrm{m}$ and $\mathrm{w}_\text{max}=18\, \mu \mathrm{m}$, which define the range present in our original dataset. Different target initial states are selected from one panel to the next, with the set $\{\mathbf{r}_\text{realized}(t=0)\}$ only slightly deviating from those targets, since they are chosen in such a way to satisfy Eq.~\ref{eq:target_realized_initial_state_distance_criterion}. Once the initial states are selected, the generation of trajectories occurs exactly as described above in Fig.~\ref{fig:synthetic_experiments_nExp500}, with the time evolution lasting $1$ s. The results are clear: at narrower widths, flow is restricted and the expected long-time non-equilibrium steady states emerge. At larger widths, the approach to full thermodynamic equilibrium becomes evident. The digital twin appears to have learned the physics of varying width, a key feature of the counterintuitive superfluid-enhanced entropy transport observed in systems of strongly correlated unitary fermions in Ref.~\cite{fabritius_mohan_entropy_2024}. While these results simply match observations, what makes them unique is that they are computed using a differential equation learned on a representation of the actual images, the ground truth data in our experiments.

We note that we remain open to the possibility that in the context of the current paradigm with a fixed initial state (matching the exact $t=0$ experimentally measured data point) and a deterministic time evolution via a neural ODE, a more optimal choice of loss function than our WSSE in Eq.~\ref{eq:SSE_loss_function} could yield incremental improvements to our predictions, or possibly more. Weighting the terms as we do to ensure that all latent dimensions contribute equally to the loss seems to produce results that better match our physical expectations at the extremes of the width range we explore, at least in terms of shape and curvature of the trajectories in phase space. However, doing this could also be de-emphasizing the importance of the first PCA component to the optimization. As we know from Fig.~\ref{fig:PCAcomponents_correlations}, $c_1$, corresponding to $\mathbf{v}_1$, is strongly correlated to the particle and entropy imbalances that are crucial to the transport. In our internal tests, depending on the complexity of the MLP, an unweighted loss function sometimes produces a one-second phase space time evolution for large enough widths that gets closer to the origin (thermodynamic equilibrium) than in the weighted case. The additional transport that seems to occur in the unweighted case does not appear significant ($\sim 10$--$15\%$ increase in curve length at larger widths), but that is not to say that it is not physically correct. In the future, a hybrid loss function is an option we could consider $-$ one that weights some of the latent dimensions, but not others, in order to capture the perceived benefits of both approaches $-$ while other loss functions entirely could also be trialed.

\subsection{From Deterministic to Generative Initial-State Modeling}
\label{subsec:generative_model_initial_states}

Our deterministic approach can be summarized as follows: a target set of initial observables uniquely specifies an initial latent representation through inverse polynomial regression, which is subsequently evolved in time by the trained neural ODE.  In this section, we instead model the (static) distribution of images, and thereby also allow for the generation of snapshots of initial states. More specifically, we model the conditional distribution $p(\mathbf{x} | \mathbf{r})$. This enables us to digitally generate snapshots that match a targeted set of observables $\mathbf{r}$. Therefore, we define a latent continuous normalizing flow (CNF), which we will optimize through flow matching~\cite{lipman2023flow}.

Before we describe the model and learning procedure, we perform additional
pre-processing on the data, based on the observation that $\mathbf{r}$ is strongly connected with the leading PCA components (see Fig.~\ref{fig:PCAcomponents_correlations}). The observables almost completely
determine the first component, partially determine a few others, and leave the remaining components essentially unaffected. For stable and efficient training, we therefore remove the part of the latent vector that is linearly predictable from $\mathbf{r}$ and rescale what remains. Starting from an image $\mathbf{x}$, we first compute the $15$ whitened PCA components (note the additional scaling with $\sqrt{\lambda_k}$)
\begin{align}
    c_k = \tfrac{1}{\sqrt{\lambda_k}}\mathbf{v}_k^\mathrm{T}(\mathbf{x}-\boldsymbol{\mu}),
\end{align}
and fit them by ordinary least squares on the standardized observables
$\mathbf{r}$,
\begin{align}
    \hat{\mathbf{z}}(\mathbf{r}) = \mathbf{A}\mathbf{r} + \mathbf{b},
\end{align}
with $\mathbf{A} \in \mathbb{R}^{15\times 2}$ and $\mathbf{b} \in \mathbb{R}^{15}$. With the residual spreads $\sigma_k^2 = \langle (c_k - \hat{c}_k)^2 \rangle$, the vector modeled by the flow is
\begin{align}
\label{eq:latent_target}
    \mathbf{z} \leftarrow \big(\mathbf{z} - \mathbf{A}\mathbf{r} - \mathbf{b}\big)
                 \oslash \boldsymbol{\sigma} ,
\end{align}
with $\oslash$ denoting element-wise division. The PCA basis, $\mathbf{A}$,
$\mathbf{b}$, $\boldsymbol{\sigma}$ and the standardization of $\mathbf{r}$ are all estimated on the training set only. This preprocessing step is carried out before the generative modeling below. A generated $\mathbf{z}$ is mapped back to an image by inverting Eq.~\ref{eq:latent_target} and the PCA projection. In what follows we leave these steps implicit and assume we can simply sample $(\mathbf{r},\mathbf{z})$ pairs from the data distribution. 

Consider a latent-space sample $\mathbf{z}_0 \sim \mathcal{N}(0, \mathbb{I})$, and a latent space sample $\mathbf{z}_1$ obtained from an image sample $\mathbf{x}_1 \sim p(\mathbf{x} | \mathbf{r})$ from the data distribution. The pixel-level noise visible in the real snapshot lies outside the 15 retained principal components and is therefore not modeled. We will define a neural network that learns to produce data samples $\mathbf{z}_1$ from random samples $\mathbf{z}_0$ as follows. Similar to the neural ODE in Eq.~\ref{eq:neural_ode_general_form}, we now introduce an unphysical time variable $\tau \in [0, 1]$ and a neural network to evolve latent space samples. We therefore define some fictitious dynamics through linear flow~\cite{liu2023flow}
\begin{align}
    \mathbf{z}(\tau; \mathbf{z}_0, \mathbf{z}_1) &= \mathbf{z}_0 (1-\tau) + \mathbf{z}_1 \tau
\end{align}
which yields the constant velocity
\begin{align}
    \mathbf{v}(\tau; \mathbf{z}_0, \mathbf{z}_1) &\equiv \frac{\text{d}\mathbf{z}(\tau)}{\text{d}\tau} = \mathbf{z}_1 - \mathbf{z}_0 
\end{align}
We aim to capture this velocity with the neural network and initial condition
\begin{align}
\label{eq:neural_ode_NN_generative}
\frac{\text{d}\mathbf{z}^\text{(NN)}(\tau)}{\text{d}\tau}&=f_\text{NN}\left(\mathbf{z}^\text{(NN)}(\tau), \mathbf{r}, \tau ;\boldsymbol{\theta}\right), \\ 
\mathbf{z}^\text{(NN)}(\tau = 0) &= \mathbf{z}_0.
\end{align}
Note that the neural velocity field depends on the conditioning observables $\mathbf{r}$, as well as explicitly on the time variable $\tau$.
The flow matching (FM) loss then aims to match the velocity at various times along the trajectory
\begin{align}
    \mathcal{L}_{\text{FM}}(\boldsymbol{\theta}) &= \mathbb{E}_{\tau, \mathbf{z}_0, (\mathbf{r},\mathbf{z}_1)} \left[\norm{f_\text{NN}\left(\mathbf{z}(\tau; \mathbf{z}_0, \mathbf{z}_1), \mathbf{r}, \tau ;\boldsymbol{\theta}\right) - \mathbf{v}(\tau; \mathbf{z}_0, \mathbf{z}_1)}^2\right]
\end{align}

We take $f_\text{NN}$ to be an MLP similar to Eq.~\ref{eq:f_NN_overarching_transformation}, with $64$ hidden units, but four layers (i.e. $N_h=3$ or three hidden layers, and an output layer). Since the input to our neural network now consists of three different sources (that is, latent vectors $\mathbf{z}^\text{(NN)}$, observables $\mathbf{r}$, and time $\tau$, see Eq.~\ref{eq:neural_ode_NN_generative}) that all have different scales, we standardize each before they enter the network. Here, $\mathbf{z}(\tau)$ is already standardized through the processing step defined earlier, and we explicitly standardize $\mathbf{r}$ to unit variance and zero mean. Since $\tau \in \mathcal{U}(0, 1)$ is sampled from a uniform distribution with variance $1/12$, we standardize $\tau$ via the transformation $\tau \to (\tau - \frac{1}{2})\sqrt{12}$. 

\begin{figure}
    \centering
    \includegraphics[width=\linewidth]{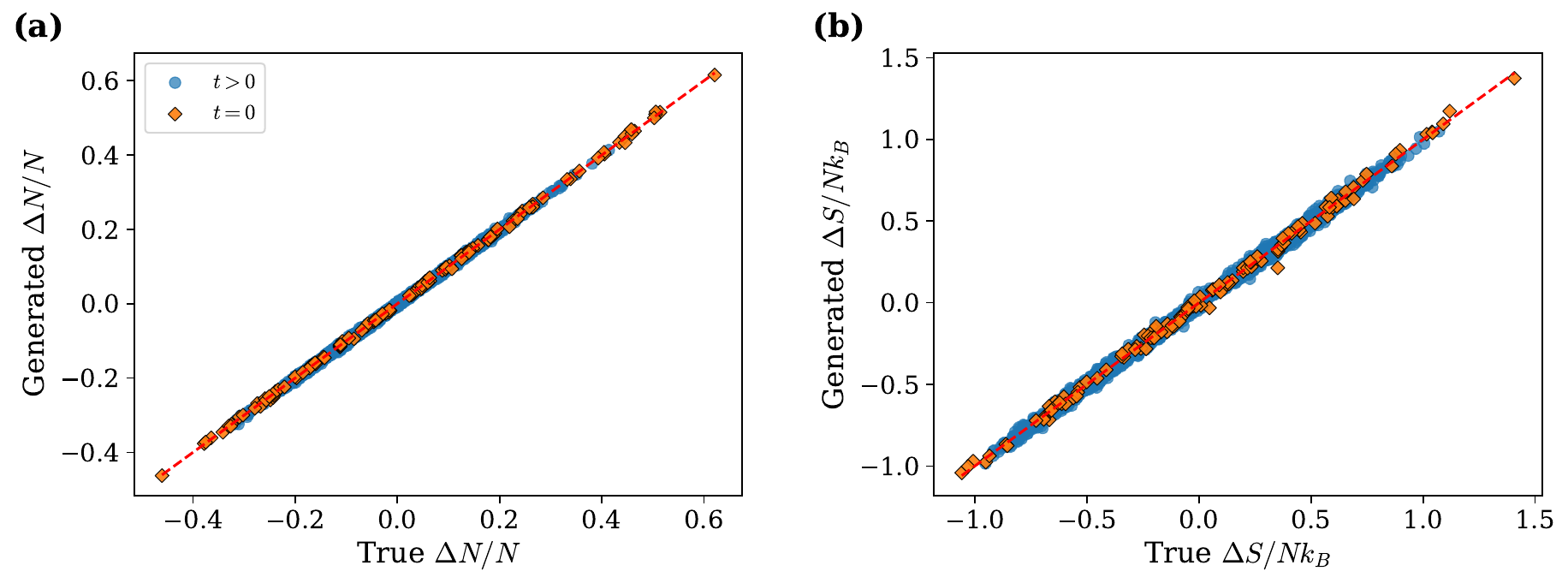}
    \caption{\textbf{Conditioning accuracy of generative model on experimental test runs.} For each of the 2910 test snapshots, one image is generated at the corresponding $\mathbf{r}=(\Delta N/N, \Delta S/Nk_B)$. The observables are then extracted from the image with the observable regression map from Supplementary Section~\ref{subsec:regression_map} (vertical axes) and compared with the conditioned input values (horizontal axes): \textbf{(a)} $\Delta N/N$, \textbf{(b)} $\Delta S/Nk_B$. Data points corresponding to experimentally measured initial states ($t = 0$) are shown as orange diamonds. For more detail on the generative model and surrounding discussion, see Supplementary Section~\ref{subsec:generative_model_initial_states}.}
    \label{fig:gen_pred_vs_true}
\end{figure}

To properly account for the different sources and their interaction in the model, instead of concatenating them as we did with the width in Eq.~\ref{eq:f_NN_overarching_transformation}, we now use feature-wise linear modulation (FiLM)~\cite{perez2018film}. A separate two-layer MLP first embeds the standardized inputs of the conditioning variables
$[\tau, \mathbf{r}] \in \mathbb{R}^{3}$ (where $[\phantom{a,b}]$ denotes concatenation) to
\begin{align}
    \mathbf{e} = f_\text{act} \left(\mathbf{W}_2\, f_\text{act}\left(\mathbf{W}_1
                 [\tau, \mathbf{r}] + \mathbf{b}_1\right)
                 + \mathbf{b}_2 \right) \in \mathbb{R}^{8},
\end{align}
with $\mathbf{W}_1 \in \mathbb{R}^{16 \times 3}$ and $\mathbf{W}_2 \in \mathbb{R}^{8 \times 16}$.
This conditioning information is now injected into the hidden layers of the original MLP that processes the latent vectors $\mathbf{z}$. Therefore, hidden layer $ l$ of the MLP receives input from its own pair of
affine maps of $\mathbf{e}$,
\begin{equation}
\label{eq:film_params}
\begin{split}    
    \boldsymbol{\gamma}^{(l)}(\mathbf{e}) &= \mathbf{W}^{(l)}_\gamma \mathbf{e}
        + \mathbf{b}^{(l)}_\gamma, \\
    \boldsymbol{\beta}^{(l)}(\mathbf{e}) &= \mathbf{W}^{(l)}_\beta \mathbf{e}
        + \mathbf{b}^{(l)}_\beta,
\end{split}
\end{equation}
with $\mathbf{W}^{(l)}_\gamma, \mathbf{W}^{(l)}_\beta \in \mathbb{R}^{64 \times 8}$. The hidden layers of the original MLP are then adjusted via
\begin{align}
\label{eq:film}
    \mathbf{h}^{(l)} = f_\text{act}\left[
        \left(\mathbf{W}^{(l)} \mathbf{h}^{(l-1)} + \mathbf{b}^{(l)}\right)
        \odot \left(1 + \boldsymbol{\gamma}^{(l)}(\mathbf{e})\right)
        + \boldsymbol{\beta}^{(l)}(\mathbf{e})
    \right], \qquad l = 1, 2, 3.
\end{align}
Here, $\odot$ denotes the Hadamard (element-wise) product, through which the conditioning variables modulate the hidden-layer activations. The weight matrices and bias vectors in Eq.~\ref{eq:film_params} are initialized to zero, so at the start of training $\boldsymbol{\gamma} = \boldsymbol{\beta} = \mathbf{0}$ and Eq.~\ref{eq:film}
reduces to an ordinary unconditioned layer: $f_\text{act}\left[\mathbf{W}^{(l)} \mathbf{h}^{(l-1)} + \mathbf{b}^{(l)}\right]$. The parameters of the final layer of the MLP ($l=4$) are also initialized to zero, so that the untrained network predicts $\mathbf{v} = 0$. The total model has $13\,975$ parameters.

\begin{figure}
% data from output/flowpca_run_20260910_135646/figures/
    \centering
    \includegraphics[width=\linewidth]{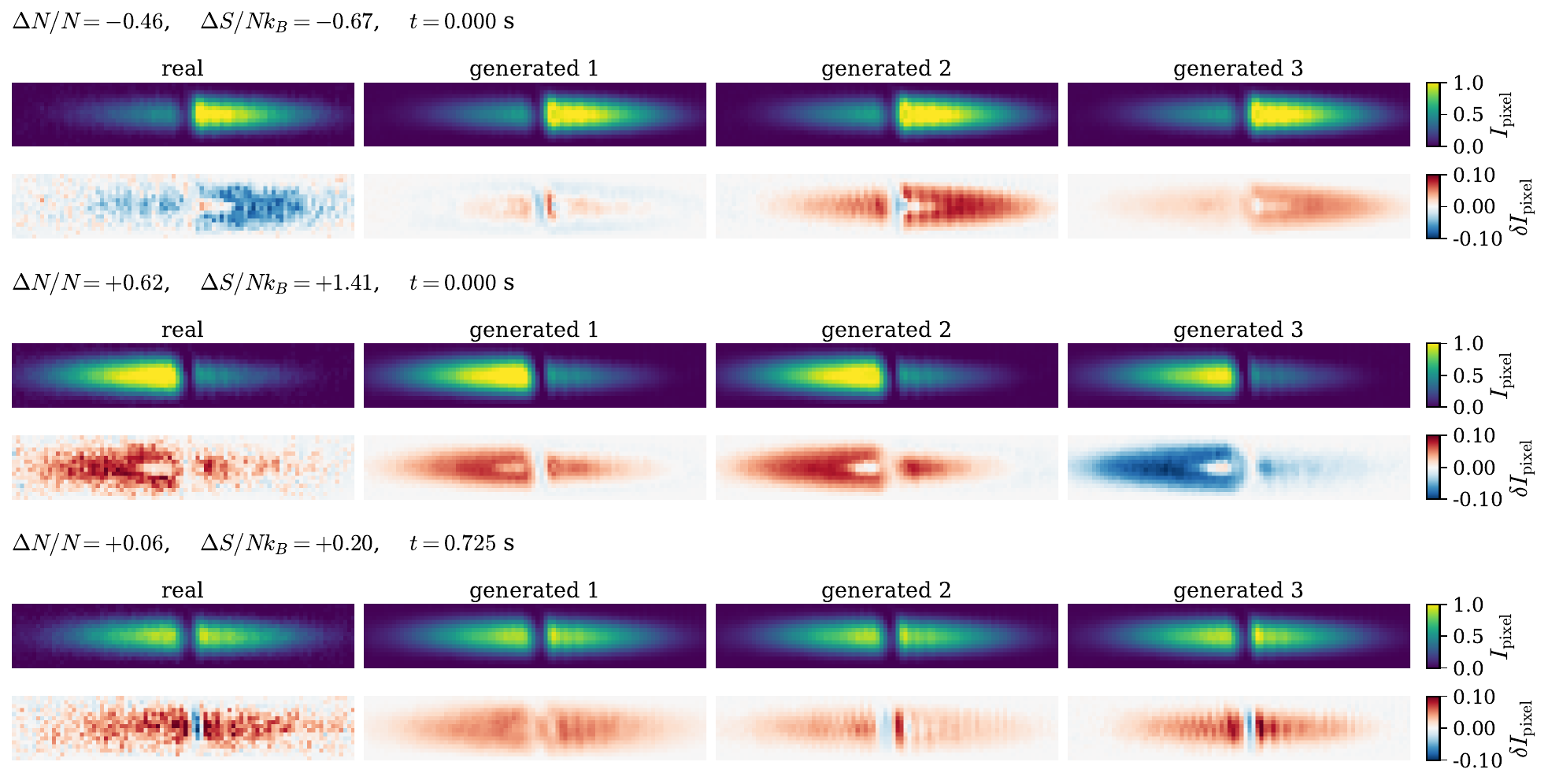}
    \caption{\textbf{Generated snapshots at fixed conditioning.} Three requested $(\Delta N/N, \Delta S/Nk_B)$ conditions from held-out runs are considered: two initial states with opposite imbalances and one later-time state. In each block, the upper row shows the real snapshot followed by three independent samples generated at the same conditioning, and the lower row shows the deviation $\delta I_\text{pixel} = I_\text{pixel} - \langle I_\text{pixel}\rangle_\text{gen}$ of each image from the mean $\langle \cdot \rangle_\text{gen}$ of eight samples generated at that conditioning, of which three are shown. Similar oscillations in particle number, reflected in the reconstructed images, are also discussed in Fig.~\ref{fig:PCA_train_test_NNfit_images}.}\label{fig:gen_samples}
\end{figure}

As pointed out earlier, the dynamics generated by the neural ODE are Markovian: the velocity field in Eq.~\ref{eq:neural_ode_general_form} depends on the current state only. An experimental snapshot taken at any time is therefore a valid initial condition, and the generative model does not need to be restricted to $t = 0$ frames. We therefore use snapshots at all times. We further split the data for training: $10\,937$ snapshots from $564$ runs for training, and $2\,910$ snapshots from the remaining $141$ runs as a held-out test set. The model is trained with Adam for $3000$ epochs (batch size $128$, learning rate cosine-annealed from $10^{-3}$ to $10^{-5}$). 

After training, new samples can be generated by integrating Eq.~\ref{eq:neural_ode_NN_generative} from $\tau = 0$ to $1$. For this, we use a fixed-step, second-order Runge-Kutta (midpoint) solver with 32 steps. By first sampling observables from the empirical initial-state distribution \(p(r(t=0))\), and subsequently generating experimental snapshots conditioned on those observables, the model also provides a way to sample candidate initial states through the distribution $p(\mathbf{x}(t=0))$.

The results are shown in Figs.~\ref{fig:gen_pred_vs_true} and~\ref{fig:gen_samples}, both evaluated on the $141$ held-out test runs. In Fig.~\ref{fig:gen_pred_vs_true}, we validate the generative model by producing images from $p(\mathbf{x}|\mathbf{r})$ and comparing the input $\mathbf{r}$ with the one extracted from the generated image $\mathbf{x}$ through the regression maps in Section~\ref{subsec:regression_map}. 
We find Pearson correlations of $0.9997$ and $0.9991$ for the particle and entropy imbalances respectively, comparable to those obtained
by applying the same read-out to the real images ($0.9997$ and $0.9992$; see Fig.~\ref{fig:regression_plots}). This
validates the procedure.
To establish that the generated distribution at a given $\mathbf{r}$ is
correct, we depict various generated images at a given $\mathbf{r}$ in Fig.~\ref{fig:gen_samples}. The generated images reproduce the imbalances dictated by $\mathbf{r}$ while differing from one another on other fronts. We observe shot-to-shot fluctuations, such as in the total atom number, of an amplitude comparable to the real data. 

All in all, the conditional generative model offers an alternative approach to initializing synthetic transport experiments. Rather than assigning a single latent representation to each target observable state $\mathbf{r}$, we can sample different initial states consistent with the same particle and entropy imbalances, and subsequently evolve them in physical time using the trained neural ODE. This would allow us to explore ensembles of synthetic transport trajectories starting from the same target observables, a possibility that we leave for future work.

\section{Interactive Digital Twin}
\label{appendix:interactive_digital_twin}

\begin{figure*}
    \centering
    \includegraphics[width=\textwidth, trim={0 0 1.2cm 0}, clip]{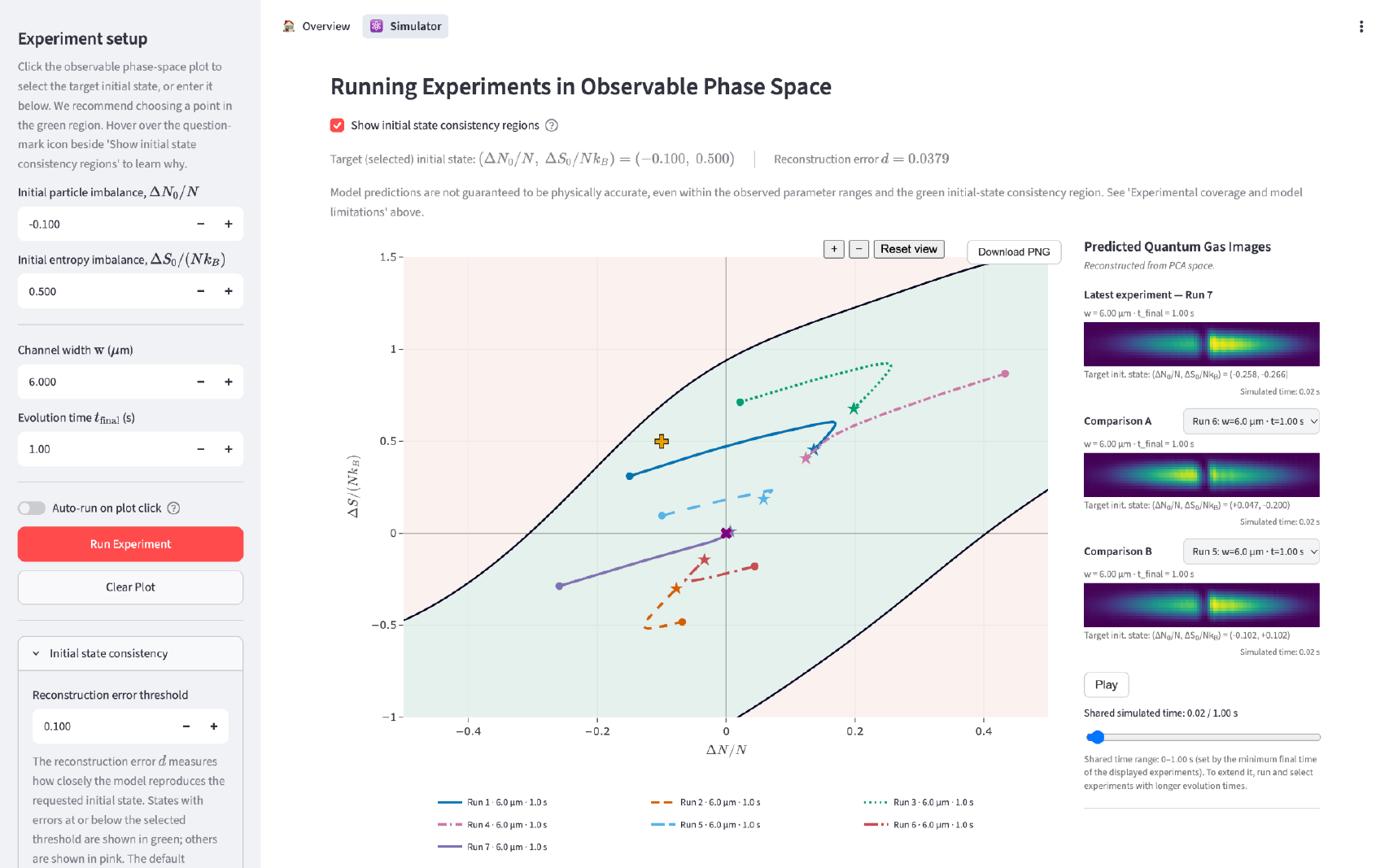}
    \caption{\textbf{Interactive digital twin of the fermionic quantum gas simulator.} Screenshot of the web-based interface after performing seven synthetic transport experiments with different initial states, at fixed channel width $\mathrm{w}=6\,\mu\mathrm{m}$ and final evolution time $t_\text{final}=1$ s. The experimental parameters are selected in the left panel, while the resulting observable phase space trajectories and predicted images are displayed in the central and right panels, respectively. The green region indicates initial states satisfying the reconstruction-consistency criterion of Eq.~\ref{eq:target_realized_initial_state_distance_criterion}, as described in the text.}
    \label{fig:interactive_digital_twin}
\end{figure*}

To make our digital twin accessible to other researchers, we provide an interactive web-based interface at \url{https://digitaltwin.phys.ethz.ch}. Upon entering the website, users are presented with an Overview page introducing the experimental setup and the digital twin, from which they can access the interactive Simulator page shown in Fig.~\ref{fig:interactive_digital_twin}. As illustrated, users can perform their own synthetic transport experiments by selecting initial particle and entropy imbalances, a channel width $\mathrm{w}$, and a final evolution time $t_\text{final}$. The initial state can be chosen directly in observable phase space or specified manually. The trained neural ODE then predicts the ensuing dynamics, producing trajectories in the $(\Delta N/N,\Delta S/Nk_B)$ phase space alongside the corresponding reconstructed experimental images. Multiple experiments can be performed and compared within the same interface.

To guide the choice of initial conditions, the interface displays the regions of observable phase space satisfying the consistency criterion of Eq.~\ref{eq:target_realized_initial_state_distance_criterion}, discussed in Supplementary Section~\ref{subsubsec:results_synthetic_experiments_init_state_appendix}. These regions are highlighted in green in Fig.~\ref{fig:interactive_digital_twin}, while the remaining regions are shown in pink. Satisfying this initial-state reconstruction criterion does not, by itself, guarantee the accuracy of the subsequent predicted dynamics. The interface also identifies when the selected channel width or evolution time extends beyond the experimentally observed ranges, warning users that such extrapolations should be interpreted with caution. Nevertheless, the interface allows users to explore these regimes freely, while emphasizing that the predicted dynamics are not guaranteed to be physically accurate, even within the experimentally observed ranges.

\end{document}